\PassOptionsToPackage{dvipsnames}{xcolor}
\documentclass[%
aps,
prx,
reprint,
superscriptaddress, 
footinbib,
amsmath,
amssymb
]{revtex4-2}
\usepackage{
    physics,
    graphicx,
    multirow,
    tabularx,
    mathtools, 
    placeins, 
    nicefrac, 
    hyperref, 
    threeparttable, 
    enumitem,
    makecell,
    stmaryrd,
    booktabs,
    array
}
\usepackage[print-unity-mantissa=false]{siunitx}
\AtBeginDocument{\RenewCommandCopy\qty\SI} 
\usepackage{dsfont}
\usepackage[T1]{fontenc}
\usepackage[compat=0.3]{yquant}
\usepackage{quantikz}
\useyquantlanguage{groups}
\usepackage{pgfplots}
\pgfplotsset{compat=1.17}                          
\usepgfplotslibrary{groupplots,fillbetween}
\usetikzlibrary{calc,decorations.pathmorphing}

\usepackage{mathtools}
\usepackage{dsfont}

\usepackage[capitalize]{cleveref}
\crefname{section}{Sec.}{Secs.}
\Crefname{section}{Section}{Sections}
\AddToHook{cmd/appendix/before}{
	\crefalias{section}{appendix}
	\crefalias{subsection}{appendix}
	\crefalias{subsubsection}{appendix}
}

\usepackage[dvipsnames]{xcolor}
\hypersetup{
    colorlinks,
    linkcolor={blue!50!black},
    citecolor={blue!50!black},
    urlcolor={blue!80!black}
}

\usepackage[caption=false]{subfig} 
\usepackage{amsthm}

\newcommand{\CZ}{\text{\textsc{cz}}}
\newcommand{\CNOT}{\text{\textsc{cnot}}}
\newcommand{\CCZ}{\text{\textsc{ccz}}}

\newcommand{\expogap}{0mu} 
\newcommand{\expo}[2]{\ensuremath{#1\mkern\expogap{\times}\mkern\expogap\relax 10^{#2}}} 
\providecommand{\nt}[1]{\parbox[t]{5.9cm}{\raggedright #1\strut}}
\allowdisplaybreaks

\begin{document}

\newcommand{\qmaddress}{\affiliation{Quantum Motion, 9 Sterling Way, London N7 9HJ, United Kingdom}}
\newcommand{\qmaddressaus}{\affiliation{Quantum Motion, 4 Cornwallis St, Eveleigh NSW 2015, Australia}}
\newcommand{\oxddress}{\affiliation{Department of Materials, University of Oxford, Parks Road, Oxford OX1 3PH, United Kingdom}}
\newcommand{\oxddressmaths}{\affiliation{Mathematical Institute, University of Oxford, Woodstock Road, Oxford OX2 6GG, United Kingdom}}
\newcommand{\oxddresseng}{\affiliation{Department of Engineering Science, University of Oxford, Parks Road, Oxford OX1 3PJ, United Kingdom}}
\newcommand{\uclddress}{\affiliation{Department of Physics and Astronomy, University College London, Gower St, London WC1E 6BT, United Kingdom}}
\newcommand{\melbourneaddress}{\affiliation{School of Physics, The University of Melbourne, Parkville, VIC 3010, Australia}}
\newcommand{\imperialaddress}{\affiliation{Department of Computing, Imperial College London, 180 Queen's Gate, London SW7 2AZ, United Kingdom}}
\newcommand{\osakaaddress}{\affiliation{Center for Quantum Information and Quantum Biology, The University of Osaka, 1-2 Machikaneyama, Toyonaka 560-0043, Japan}}

\newcommand{\comHamza}[1]{{\color{brown} #1}}

\author{Zhenyu Cai}
\qmaddress
\imperialaddress

\author{Tim Chan}
\qmaddress
\oxddress

\author{Hamza Jnane}
\qmaddress

\author{Richard Meister}
\qmaddress

\author{Shaun Pexton}
\qmaddress

\author{Adam Siegel}
\qmaddress

\author{Armands Strikis}
\qmaddress
\oxddressmaths

\author{Zhu Sun}
\qmaddress
\oxddress
\oxddressmaths

\author{Thomas R. Bromley}
\email{thomas@quantummotion.tech}
\qmaddress

\author{Simon C. Benjamin}
\qmaddress
\oxddress

\date{\today}

\title{Towards utility-scale quantum computing using `LoPi' spin shuttling latticeworks}

\begin{abstract}    
    High-speed, high-fidelity spin qubit shuttling has been demonstrated in silicon devices. We explore the implications for full-scale QEC in a Looped Pipeline (LoPi) architecture. Using silicon-specific noise models we confirm that surface codes with strong logical error suppression ($\Lambda\sim 10$) are supported by current or near-current component fidelities. We model several scenarios; notably when shuttling and gate noise are biased towards phase, permissible two-qubit gate error rates can reach  $0.3\%$. Moreover, LoPi enables transversal operations between logical patches and we find that this benefits logical connectivity in memory, compute, and magic state generation. As an example we show that the common quantum addition subroutine becomes significantly more efficient, matching or exceeding the wall-clock speeds for superconducting systems. Allowing for practical issues such as coherent noise and $1\%$ component dropout, we estimate that full utility-scale applications (e.g. FeMoco, RSA) are supported by a QPU occupying only a few square millimetres of chip surface. 
\end{abstract}

\maketitle

\section{Introduction}

Practical fault-tolerant quantum computing is a goal pursued using a variety of different physical platforms. Silicon-based quantum processor units (QPUs) offer the promise of `best of all worlds' given their extreme qubit density and manufacturability combined with demonstrated fast high-fidelity operations~\cite{gonzalez_zalba_scaling_2021, zwerver_qubits_made_2022, George2025, swift_nonlinear_2026, steinacker_industry-compatible_2025, hrl_digital_2026, hrl_benchmarking_2026} and, most recently, high connectivity through shuttling~\cite{desmet2024highfidelitysinglespinshuttlingsilicon, undseth2026weightfour}. 

\begin{figure}[!tp]
    \centering
    \includegraphics[width=0.9\columnwidth]{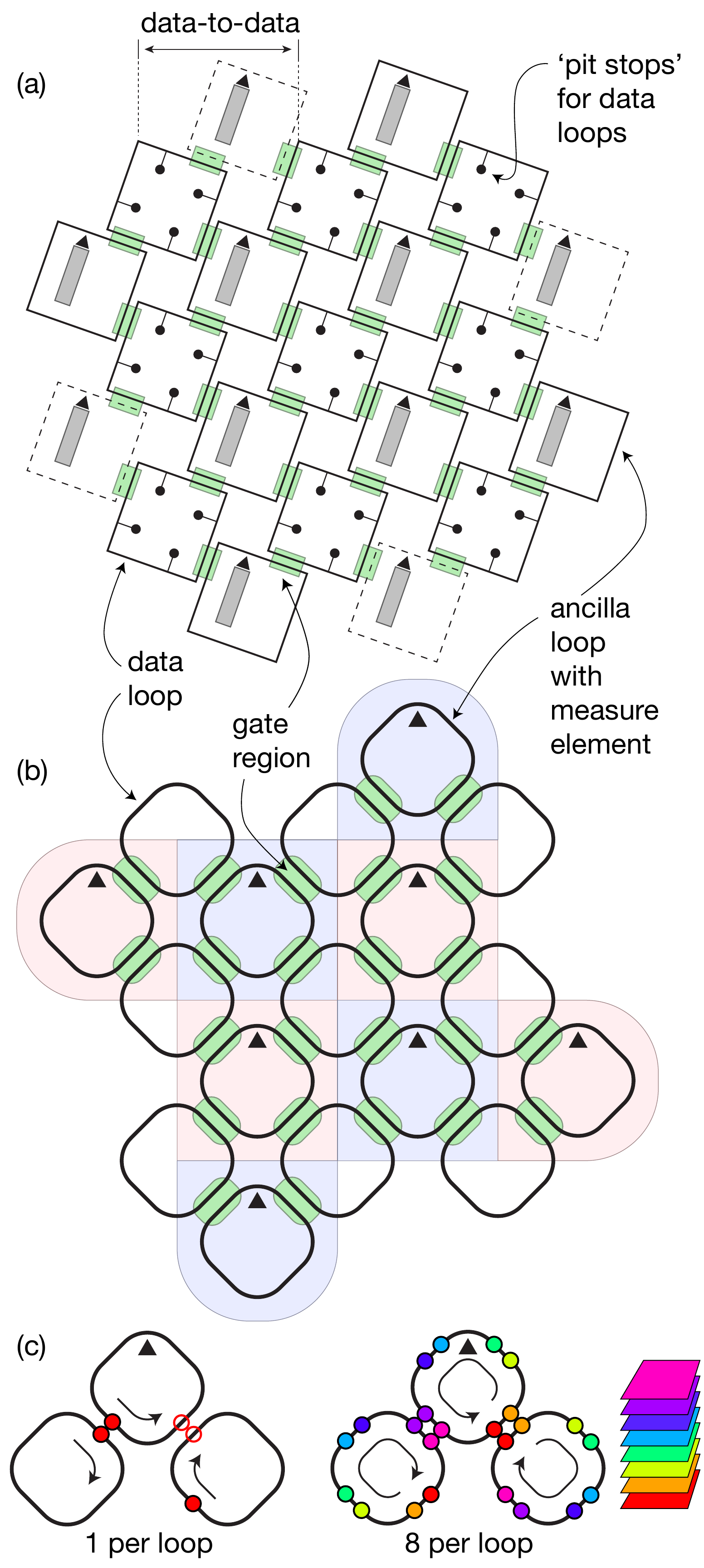}
    \caption{An illustration of the basic Looped Pipeline (LoPi) architecture~\cite{Cai_2023}. Panel (a) shows a schematic closer to the likely layout in a device, while panel (b) shows a simplified view and superimposes the stabiliser pattern for the $d=3$ surface code. In both panels (a) and (b), the squares are the loops along which spins are shuttled. At key points around the loop, spin qubits can be measured/prepared or parked in a pit stop (omitted from (b)). There are interaction points where spin qubits in two adjacent loops can undergo \textsc{cz} or \textsc{cnot}. As illustrated in (c), a given loop may contain only one spin qubit in which case the architecture corresponds to the canonical surface code; alternatively multiple spins may exist in a single loop, facilitating multiple layers of logical qubits in a `virtual $z$' stack. See main text and Ref.~\cite{Cai_2023} for more details.}
    \label{fig:basicLoops}
\end{figure}

This exciting feature set has led to the design of various shuttling-based architectures~\cite{li_crossbar_2018, Cai_2023,xue_qubus_2024, adam_two_by_N_2024, siegel_snakes_2025,  jnane_global_2025, jnane_probe_2026}. In this paper we present a detailed study of one class of architecture first introduced in \cite{Cai_2023}: the Looped Pipeline (LoPi, which we pronounce `low pie', see \cref{fig:basicLoops}). On one level this is simply a grid-like latticework of shuttling paths with integrated interaction and measurement points, similar to many other schemes; all such designs support stabiliser cycles by moving data qubits, ancillas, or both. However LoPi's novelty is that it supports multiple code instances in the same two-dimensional patch, by employing loops which are in effect a `curled up' $z$-direction. Intuitively this is an attractive capability, and prior works have identified consequences such as folding of codes~\cite{sun2026foldedsurfacecodearchitecture}. The present paper provides a fuller analysis and new methods with the approach, demonstrating that the canonical surface code can be significantly enhanced. 

By presenting a detailed description of the capabilities and costs of a surface-code based silicon architecture, we aim at two goals: First, to determine the quality and quantity of components that would enable the first really impactful `utility-scale' applications on silicon. We conclude that a latticework occupying only a few square millimetres of silicon chip surface can achieve this, and moreover that the performance required from components is consistent with existing demonstrations or requires an  improvement that is foreseeable given current trends. 

Our second aim is to provide a well-justified baseline against which designs supporting quantum low-density parity-check codes (qLDPC) on semiconductor devices can be measured. Recent studies have explored methods for supporting high-rate~\cite{andersen2025small, chadwick2026cablecar, incertimedici2026routing} and ultra-high-rate codes~\cite{siegel2026nest} on silicon. These approaches hold the promise of vastly greater logical qubit counts for the same number of physical qubits; given the already high physical counts possible in silicon this may lead to the feasibility of a million logical qubits in a single chip. However, generally the shuttling fidelity and speed requirements are more demanding, and aspects such as the achievable compute speed are still being explored. The relatively modest LoPi scheme of this paper provides a baseline for comparison. Importantly, LoPi's architecture is an immediate precursor to the designs that would support ultra-high-rate codes~\cite{siegel2026nest}; one can therefore think in terms of early fault tolerance with the approach presented here, followed by refinements enabling qLDPC.

This paper is written as a compact description of our research aimed at readability for a wide audience. Detailed appendices then expand on each aspect. In \cref{sec:silicon_qc} we begin with a summary of the gate, measurement and shuttling processes in silicon spin devices, and then in \cref{sec:modellingLER} we proceed to a study of achievable logical error rates (LERs). Our LER calculations are specific to the LoPi architecture, but can also be seen as a broad indication of performance requirements for any spin shuttling-based surface code design. Notably, we find that Z-noise bias consistent with silicon gates and shuttling can  make the XZZX code~\cite{bonilla_ataides_xzzx_2021} an attractive alternative to the canonical CSS surface code, given that one has a sufficiently strong decoder. We also describe routes to tolerating physical damage, i.e.\ component dropouts. In \cref{sec:enhanced_SC} we describe the enhancements to the surface code's logical operations that are made possible by LoPi:
    transversal gates and their consequence for magic generation within the `virtual $z$-direction',
    and an effectively transversal `bridge' construction for long-range logical connectivity.
In \cref{sec:compile} we demonstrate how these features enhance quantum addition -- a crucial subroutine in many quantum algorithms. We indicate the impact that might result for utility-scale tasks, summarising our results in \cref{sec:conclusions}.

\section{Silicon-spin quantum computing} \label{sec:silicon_qc}

High-fidelity operations have been reported by numerous teams working with silicon spin devices. These include single-qubit gate fidelities beyond 99.99\% \cite{wu_five_nines_2025}, two-qubit gate fidelities of 99.5\% and above \cite{mills_2022, noiri_2022,xue_2022}, and readout fidelities exceeding $99 \%$  \cite{constance_readout_2025, steinacker_industry-compatible_2025, takeda_rapid_2024}. Furthermore, recent work in Si/SiGe heterostructures \cite{desmet2024highfidelitysinglespinshuttlingsilicon} has demonstrated coherent spin shuttling in a moving quantum dot, displacing an electron over an effective distance of \qty{10}{\micro m} in under \qty{200}{ns} with an average fidelity of $99.5\%$. Shuttling is widely considered essential for the development of future fault-tolerant quantum architectures based on spin qubits \cite{xue_qubus_2024, adam_two_by_N_2024, siegel_snakes_2025, li_crossbar_2018, Cai_2023, jnane_global_2025, jnane_probe_2026}. Indeed a recent experimental paper reported a stabiliser measurement made by shuttling an ancilla past 4 data qubits~\cite{undseth2026weightfour}.
In this work, we consider Loss--DiVincenzo qubits~\cite{lossQuantumComputationQuantum1998}, i.e.\ qubits encoded in the spin of a single electron confined in a gate-defined silicon quantum dot. The LoPi architecture is compatible with multi-spin qubit realisations, including dual spin~\cite{siegel2026erasure} and exchange-only methods~\cite{hrl_digital_2026}, but we leave the exploration of these possibilities to a future work. 

A static magnetic field lifts the spin degeneracy, and the resulting Zeeman splitting sets the qubit frequency. Single-qubit gates are implemented by applying an oscillating magnetic field transverse to the static one (or an oscillating electric field in the presence of a magnetic field gradient). When driven on resonance, the qubit undergoes Rabi oscillations, rotating around an axis in the $xy$-plane of the Bloch sphere. Rotations around the $z$-axis can be compiled into subsequent gates (and are sometimes called virtual gates), and so occur without a pulse and without error~\cite{virtual_z_gates}. Further details on single-qubit gates are given in \cref{appendix:single-qubit}.

Two-qubit gates are naturally implemented using the exchange interaction between electrons in neighbouring dots~\cite{burkard_2023}. The exchange interaction itself is controlled by the strength of the barrier potential between two adjacent quantum dots each bearing a spin qubit: when the barrier is lowered, the qubits begin to interact. The native gate depends on the strength of the exchange coupling relative to the Zeeman energy difference between the two qubits. When exchange dominates, \textsc{swap} and $\sqrt{\text{\textsc{swap}}}$ gates can be implemented. Here, we consider the regime in which an active exchange interaction is set to a level below but comparable to the Zeeman difference: a \textsc{cz} gate is then obtained from a bare exchange pulse~\cite{meunier_cz, Burkard_cz, petit_design_2022}, and a conditional rotation (\textsc{crot}, including \textsc{cnot}) is obtained by additionally applying a drive~\cite{Zajac_2018, Russ_2018}. Further details on two-qubit gates are given in \cref{appendix:two-qubit}. We consider two scenarios: a device where only \textsc{cz} is available (the operation driven purely by exchange) and an alternative where both \textsc{cz} and \textsc{cnot} are available as native operations.

Connectivity can be improved by moving electrons, or by swapping qubit states between static electrons. Here, we assume conveyor-belt shuttling~\cite{Seidler_2022, desmet2024highfidelitysinglespinshuttlingsilicon, binder_shuttling_2025}. Unlike the bucket-brigade mode \cite{Yoneda_2021}, where the electron hops between dots through local changes in their detuning, the conveyor-belt mode moves the trapping potential itself. Only three input voltages are required (although four or more may be used) to create a travelling wave of any length, whose minima carry the electrons at speeds typically ranging from 10 to \qty{50}{m/s}~\cite{Langrock_2023, desmet2024highfidelitysinglespinshuttlingsilicon}. Because the number of control signals does not grow with the length of the track, this mode is particularly well suited to scalable architectures.

Reading the state of a qubit can be performed using Pauli spin blockade: the Pauli exclusion principle allows the tunnelling of an electron onto a neighbouring dot only if the two spins form a singlet. This converts the two-spin state into a charge movement picked up by a charge sensor \cite{burkard_2023}. While fast readout has already been demonstrated, with a measurement infidelity below $0.1\%$ for \qty{2}{\micro s} of integration and below $1\%$ for \qty{0.5}{\micro s}~\cite{takeda_rapid_2024}, recent work indicates that one can leverage the kinetic inductance of titanium nitride (already present in commercial 22-nm CMOS processes) to bring spin readout well below a microsecond \cite{swift_nonlinear_2026}. Note that in the illustrations in this paper, we typically show one measurement point per loop; in practice more can be added for parallel measurement.

The dominant noise sources for spin qubits in silicon are charge noise and nuclear spin noise. Since nuclear noise can be mitigated by isotopic purification, i.e.\ by removing the spin-bearing $^{29}$Si isotopes \cite{stano_review_perfs_2022} (and further purification would lift the main limitation of current foundry devices~\cite{steinacker_industry-compatible_2025}), we focus here on charge noise. Charge noise is associated with fluctuating two-level systems (TLSs) in the environment, which cause fluctuations of both the qubit frequencies and the exchange coupling \cite{sheahta_modelling_2023, jnane_ab_initio_2024, kepa_2023}. It is traditionally modelled as an ensemble of weakly coupled fluctuators, which produces a $1/f$ spectrum. However, recent experiments have shown that a few strongly coupled TLSs can dominate and could also give rise to spectra that depart from $1/f$ \cite{rojas_charge_noise_2026}. Our noise model is detailed in \cref{sec:noise_models}.

\section{Modelling Logical Error Rates}
\label{sec:modellingLER}
In this section we numerically evaluate the performance of our architecture versus the noise types we anticipate in a silicon device. We describe our models for operations including gates, shuttling, idling and measurements. Our numerics will determine the LER achieved during $d$ rounds of stabiliser cycles on a distance-$d$ code, i.e.\ a memory-like logical cycle. Later sections discuss the implications for logic. We model only a single logical layer, i.e.\ one spin per loop in \cref{fig:basicLoops}, because when multiple spins are present they do not interact within the loop except for transversal gates -- these are described later in \cref{sec:lpip}.

Our aim is to identify a set of noise levels for each gate set that results in a rapid reduction of the LER with $d$; we target $\Lambda=10$ as this is often used in resource estimation studies.
Here $\Lambda$ is the rate at which logical errors are suppressed as $d$ increases: for every increase of 2 (from $d=9$ to $d=11$ for example) the LER will fall by approximately $\Lambda$.
In the corresponding \cref{subsect:LERsensitivity} we discuss the sensitivity of the LER to each gate's infidelity. We then explore variants where we reduce the fidelity of the shuttling to levels comparable with already-reported experiments, finding that quantum error correction (QEC) is still very possible (see \cref{tab:ler_variants}).
\begin{table}[t]
    \centering
    \small
    \setlength{\tabcolsep}{4pt}
    \begin{tabular}{rrrrr}
        \toprule
        Code & 2Q error & Shuttle error & \multicolumn{1}{c}{$\Lambda$} & $d$ for $10^{-13}$ \\
        \midrule
        CSS & \expo{1.5}{-3} & \expo{3}{-4} & $10.2 \pm 0.3$ & \num{\approx 23} \\
        XZZX & \expo{3}{-3} & \expo{3}{-4} & $10.5 \pm 0.2$ & \num{\approx 23} \\
        \midrule
        XZZX & \expo{3}{-3} & $10^{-3}$ & $5.9 \pm 0.2$ & \num{\approx 30} \\
        XZZX & $10^{-3}$ & $10^{-3}$ & $10.1 \pm 0.3$ & \num{\approx 24} \\
        \bottomrule
    \end{tabular}
    \caption{The two models of \cref{fig:ler_switching} (first two rows, noise sets of \cref{tab:ler_noise_set}) and two variants of the XZZX model in which the shuttling error is raised to $10^{-3}$ per edge: one with the two-qubit gates unchanged, and one with both two-qubit gates improved to $0.1\%$ infidelity (the Pauli channels of \cref{tab:pauli_channels} scaled uniformly). For the XZZX rows the two-qubit error applies to both the \textsc{cz} and the \textsc{cnot}. All other parameters are those of \cref{tab:ler_noise_set}. $\Lambda$ is fitted to the $Z$-memory logical error rate over $d = 5$ to 11; the last column is the distance at which the fitted line reaches a logical error of $10^{-13}$ per memory experiment.}
    \label{tab:ler_variants}
\end{table}

\begin{figure*}[t]
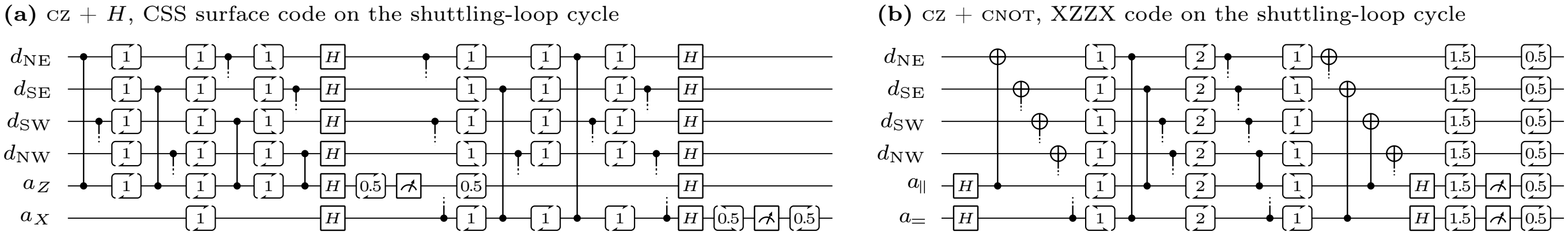

  \centering
   \input{figures/lps-symbols.tex}
  \lpsFit{figures/circuit_css.tikz,figures/circuit_xzzx.tikz}
  \begin{tabular}[t]{@{}l@{}}
    {\scriptsize\textbf{(a)} \textsc{cz} + $H$, CSS surface code on the shuttling-loop cycle}\\[1ex]
    \input{figures/circuit_css.tikz}
  \end{tabular}\hfill
  \begin{tabular}[t]{@{}l@{}}
    {\scriptsize\textbf{(b)} \textsc{cz} + \textsc{cnot}, XZZX code on the shuttling-loop cycle}\\[1ex]
    \input{figures/circuit_xzzx.tikz}
  \end{tabular}
    \caption{The stabiliser-extraction circuits, one plaquette each, for (a) the CSS surface code and (b) the XZZX code. Boxes \lpsShuttleCW{k} indicate a shuttling operation by $k$ edges in the arrow direction. A two-qubit gate drawn without a partner \lpsFadeH{} means the other qubit is not part of the shown set. The two ancillas $a_{\lpsCols}$ and $a_{\lpsRows}$ belong to different plaquette classes with distinct gate orders. The Hadamards are in practice implemented as $Y(\pi/2)$ as explained in the main text. In (a) all qubits receive the Hadamard unconditionally, while in (b) it is used only to prepare the basis of the ancilla; for the latter, no single-qubit gate at all would be required if the preparation/measurement were in the $X$-basis. This figure is reproduced in \cref{subsect:LERsgateSeq} (\cref{fig:circuitsAppendix}) with a narrative that specifies the qubit motion around the loops. \Cref{fig:loop_cycle} also shows the full timing schedule of scheme (a) applied for the entire qubit set for the $d=3$ surface code.}
    \label{fig:circuitsMain}
\end{figure*}

\subsection{\label{sec:2Qgates} Gate sets with differing two-qubit gates}
We consider two variants. In the first scenario, we have only \textsc{cz} available. In this case we  use high-fidelity single-qubit Hadamard gates (or equivalently, $Y(\pi/2)$ rotations) to switch between the Z- and X-type stabilisers. The use of such single-qubit gates means that any Z-noise bias in the two-qubit gates, shuttling, etc.\ will be `churned' into a mix of X and Z -- consequently codes that exploit bias are unlikely to be very effective, and we opt for the canonical CSS surface code i.e.\ whose stabiliser generators are pure X or pure Z. We opt for non-interlaced Z and X stabilisers, see \cref{fig:circuitsMain}(a).

In the second variant that we consider, we suppose that both 
\textsc{cz} and \textsc{cnot} are available natively. In this case no single-qubit gate need act on the data qubits, and consequently any Z-noise bias can persist in the device. In this model we assume the ancillas still require a $Y(\pi/2)$ pulse for their preparation and readout, but such gates are confined to the ancilla loops. Note that certain hardware variants may negate even this limited use of single-qubit gates, for example when each ancilla is a spin pair (see e.g.~\cite{gutierrez_comparison_2025}). For this scenario noise bias can remain, and we adopt the XZZX surface code~\cite{bonilla_ataides_xzzx_2021}, a variant where all stabilisers are sensitive to Z noise and a suitable decoder can benefit from this information.

For both gate models we find a set of noise parameters which, under our decoder switching paradigm, achieve $\Lambda\sim 10$.
The target value of $\Lambda=10$ is chosen to match the assumptions frequently made in the literature and corresponds to a depolarising error model with infidelity $10^{-3}$ on all operations. As we will show, even after accounting for shuttling and idling noise we can tolerate quite high noise in each two-qubit gate ($0.3\%$ for both gates of the \textsc{cz} + \textsc{cnot} set) when other operations are suitably high-fidelity; this is a consequence of the noise structure we assign to our silicon spin gates. 

\subsection{\label{sec:noiseModels} Noise models}

Silicon gates are inherently different to the depolarising channel often assumed in generic QEC studies. Depending on the details of the environment and control imperfections, different levels of bias may be seen. In the models we use the bias is quite pronounced. This is particularly significant for the XZZX code which exploits such bias. There, our results can be read as indicating a bound: it is unlikely that infidelity much above the numbers we find can be tolerated, since we are already introducing and exploiting significant bias.

We model every operation of the stabiliser cycle at the pulse level and derive its error channel from the physical noise. The qubits are single spins in neighbouring dots with a Zeeman difference $\Delta E_z / 2 \pi = \qty{5}{MHz}$ and a barrier-dependent exchange coupling $J$. Quasi-static frequency noise with $T_2^* = \qty{30}{\micro s}$ acts on every spin, during gates and while idling; the exchange is subject to quasi-static noise and to a shot-to-shot error in the area of the exchange pulse. The \textsc{cz} is a sudden exchange pulse of \qty{0.173}{\micro s} at $J' = \Delta E_z/\sqrt{3}$, for which the schedule allots a \qty{0.25}{\micro s} slot. As explained in \cref{sec:noise_models}, with our noise terms the \textsc{cz} error rate is \expo{1.5}{-3} in the \textsc{cz} + H set. Moreover the noise composition proves to be strongly Z-biased; see \cref{tab:pauli_channels} in the Appendix.

For the XZZX bias-adapted code, we employ both native \textsc{cz} and native \textsc{cnot}. To test the code's capabilities versus the CSS we decide to make the infidelity in its two forms of two-qubit gate equal, and more severe than in the CSS case. The \textsc{cz} infidelity is raised to \expo{3.0}{-3} by increasing its pulse-area error to $5.0\%$ rms, an error from which the \textsc{cnot} is assumed to be exempt. The \textsc{cnot} is realised as a conditional rotation (\textsc{crot}): a shaped resonant $\pi$ pulse on the target spin while the exchange is on, occupying a \qty{1.45}{\micro s} layer including the exchange ramps, with a total infidelity of \expo{3.1}{-3}. Both two-qubit gates of this set then have $0.3\%$ error rates by construction: relative to a single set of device parameters, the \textsc{cz} is implemented less well and the \textsc{cnot} better. The noise decomposition into Pauli strings is given in the Appendix (\cref{tab:pauli_channels}). Note that, by enforcing the same error rate in both \textsc{cz} and \textsc{cnot}, the \textsc{cz} in this XZZX code scenario is made worse than the \textsc{cz} in the CSS code. Other errors, in single-qubit gates, shuttling and measurement, remain the same in both models.

Shuttling noise is initially modelled as a dephasing error of \expo{3}{-4} per edge travelled; assuming a \qty{10}{\micro m} full loop (\qty{2.5}{\micro m} edges) this is about $6 \times$ lower than the 2024 result of De Smet et al.~\cite{desmet2024highfidelitysinglespinshuttlingsilicon}. In \cref{tab:ler_variants} we also consider variants with per-edge errors at \num{1e-3}, within a factor of 2 of those 2024 experiments. Ancilla readout is a classical flip of the outcome with probability $10^{-3}$ in a \qty{0.5}{\micro s} window, and a spin that waits a time $t$ between two of its operations suffers a dephasing error $\tfrac{1}{2}(t/T_2^*)^2$.

The $Y(\pi/2)$ pulse is \qty{0.5}{\micro s} long with an error of \expo{5}{-4} (half $X$, half $Z$) on every qubit it touches; this is conservative, since $T_2^*$ alone imposes only \expo{1.1}{-4} on a pulse of that length. In the \textsc{cz} + H set it is a global pulse applied to every qubit, data and ancilla alike; in the \textsc{cz} + \textsc{cnot} set it is applied to the ancilla loops only, and the data receive no single-qubit pulse. Each operation enters the circuit-level (Stim~\cite{gidney2021stim}) simulation as its Pauli-twirled channel averaged over the quasi-static noise distribution. Presently we discuss the impact and mitigation of correlated and coherent noise.

No separate reset or preparation error is applied, because an ancilla is prepared by its previous readout and the pulse that follows it (leading to correlations that the decoder must be aware of). The resulting total round times are \qty{4.2}{\micro s} for \textsc{cz} + H (CSS code) and \qty{5.5}{\micro s} for \textsc{cz} + \textsc{cnot} (XZZX code); \cref{tab:ler_noise_set} summarises the parameters.

\begin{table}[t]
    \centering
    \small
    \begin{tabular}{l|rr rr}
        \toprule
        Operation & \multicolumn{2}{c}{CSS code} & \multicolumn{2}{c}{XZZX code} \\
        & \multicolumn{1}{c}{Error} & \multicolumn{1}{c}{Duration}
        & \multicolumn{1}{c}{Error} & \multicolumn{1}{c}{Duration} \\
            \midrule
        \textsc{cz} & \expo{1.5}{-3} & \qty{250}{ns} & \expo{3.0}{-3} & \qty{250}{ns} \\
        \textsc{cnot} & \multicolumn{1}{c}{--} & \multicolumn{1}{c}{--} & \expo{3.1}{-3} & \qty{1450}{ns} \\
        $Y(\pi/2)$ pulse & \expo{5}{-4} & \qty{500}{ns} & \expo{5}{-4} & \qty{500}{ns} \\
        Shuttling/edge & \expo{3}{-4} & \qty{100}{ns} & \expo{3}{-4} & \qty{100}{ns} \\
        Measurement & $10^{-3}$ & \qty{500}{ns} & $10^{-3}$ & \qty{500}{ns} \\
        Idling for $t$ & $\tfrac{1}{2}(t/T_2^*)^2$ & $t$ & $\tfrac{1}{2}(t/T_2^*)^2$ & $t$ \\
        \midrule
        Round period & &\qty{4.2}{\micro s} & &\qty{5.5}{\micro s} \\
        \bottomrule
    \end{tabular}
    \caption{The noise sets corresponding to \cref{fig:ler_switching}. Note the severity of two-qubit gate errors differs between the CSS and XZZX sets. Their  Pauli composition also varies; see \cref{tab:pauli_channels}.  The \textsc{cz} duration is the slot allotted to the gate in the schedule; the exchange pulse itself lasts \qty{173}{ns}. Shuttling and idling errors are dephasing ($Z$); measurement errors are classical flips. Both sets run on the shuttling-loop cycle (\cref{fig:loop_cycle,fig:circuitsMain}), in which the ancillas are read out in $Z$ and not reset, so that no separate preparation error is charged. All errors are Pauli error probabilities, which correspond to process infidelity; see \cref{sec:noise_models} for discussion of fidelity types. Two further variants of the XZZX gate set with higher shuttling error are reported in \cref{tab:ler_variants}.}
    \label{tab:ler_noise_set}
\end{table}

There is strong Z-noise bias in both the gate sets. However, for \textsc{cz} + H (CSS code) the Hadamard gates churn errors between Z and X type every half-round, resulting in near uniform noise. The alternative \textsc{cz} + \textsc{cnot} (XZZX code) preserves noise bias, and the ratio $p_Z / (p_X + p_Y)$ is about 10.

For the CSS rotated surface code its two check types are extracted in sequence. The circuit is summarised in \cref{fig:circuitsMain}(a). In \cref{app:FurtherLER} the circuit is shown in full for a $d=3$ code, and the text explains the detailed correspondence to the motion of spins around their loops. Every qubit, data or ancilla, circulates on its own loop of four edges, and a two-qubit gate is performed when two electrons (a data and an ancilla qubit) occupy adjacent corners of neighbouring loops.  The schedule obeys three rules: nothing is done while a global pulse is applied, no electron moves while any ancilla is being read out, and a \textsc{cz} may be performed during a readout. Rounds are dovetailed to the extent that the first \textsc{cz} slot of each round runs inside the $X$-ancilla readout of the previous one (saving about \qty{0.4}{\micro s}). For the XZZX code with its \textsc{cz} + \textsc{cnot} gate set, we use the same loops with a single pass per round (as shown in \cref{fig:circuitsMain}(b)). The loop positions are described in \cref{app:FurtherLER}.

\begin{figure}[t]
    \centering
    \includegraphics[width=\linewidth]{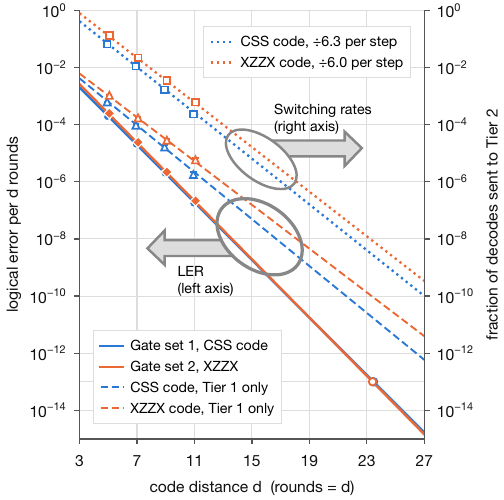}
    \caption{Logical error rates per memory experiment of $d$ rounds ($Z$ memory) versus code distance for our two models using the noise set of \cref{tab:ler_noise_set}. The solid red and blue lines overlap almost exactly. Solid blue is the CSS code implemented with gate set 1, \textsc{cz} + H. Solid red is the XZZX code implemented with gate set 2, \textsc{cz} + \textsc{cnot}. Note that the two-qubit gate infidelity for the latter is twice the former, yet the performance is near-identical. Both approaches use the shuttling-loop cycle of \cref{fig:circuitsMain}. The same two memories decoded by the Tier-1 decoder operating alone would have the higher logical error rates shown by the dashed lines and triangles. To achieve the lower logical error rates, a small
    fraction of decodes are handed to the Tier-2 decoder; the necessary fraction is shown by the dotted lines and squares, corresponding to the right axis. See also the further remarks in \cref{subsect:LERsensitivity}.
    }
    \label{fig:ler_switching}
\end{figure}

\subsection{\label{sec:decoder_LER} Decoding}
The LER achievable with a given system depends on the capabilities of the decoder, i.e.\ the classical compute layer responsible for inferring the corrections that would remedy the physical errors suffered by the device. Generally there is a tradeoff between the decoder's speed (and power efficiency, memory, etc.) versus its accuracy -- the degree to which its corrections approach that of the optimal decoder. A solution offering `best of both worlds' is Toshio et al.'s decoder switching~\cite{toshio2025decoderswitchingbreakingspeedaccuracy}. A fast and lean Tier-1 decoder (termed `weak' in the original paper) is used to decode the syndrome information from the device, but when this system has low confidence in its performance then the same data is sent to a superior Tier-2 decoder (`strong'). We adopt this approach in our simulations
and show that the `switching rate',
i.e.\ the frequency with which recourse to the Tier 2 is needed,
is exponentially suppressed in $d$.

Our Tier-1 decoder is minimum-weight perfect matching (MWPM) with correlation reweighting~\cite{Higgott2025sparseblossom}, which also returns the complementary gap~\cite{Hutter2014,Bombin2024,gidney_yoked_2025} -- the weight difference between the best corrections in the two logical classes -- as its confidence. Every decode whose gap is at or below a threshold is passed to our Tier-2 decoder, Tesseract~\cite{beni2025tesseract}.
The LER points in \cref{fig:ler_switching} were created with the conservative switching condition of a gap of at most 16, in the natural-logarithm units of the matching weights (about 69 decibans), but by analysing the data we subsequently inferred that \num{\le 12} (about 52 decibans) would have sufficed, so those are the switching rates plotted (dotted lines).

\subsection{\label{sec:LER_results} Simulation Results}
\cref{fig:ler_switching} shows the logical error per memory experiment of $d$ rounds for $d = 5$ to 11 for both gate sets, with 200--970 logical failures per point. This required about 1 billion samples at $d = 11$. We plot the $Z$ memory LER; the $X$ memory is equal within errors for \textsc{cz} + H and 10--35\% lower for XZZX; the gap narrows with $d$. Counting both logical error types (the sum of the $Z$- and $X$-memory fits, an upper bound on the probability of any logical error), the total logical error per experiment at $d = 23$ is about \expo{3}{-13} for the CSS code and \expo{4}{-13} for XZZX. The figure also shows that the decoder switching rate falls exponentially with $d$ as predicted in~\cite{toshio2025decoderswitchingbreakingspeedaccuracy}.

One can summarise as follows: To attain $\Lambda=10$, a \textsc{cz} gate type at \expo{1.5}{-3} suffices provided that the Hadamard layer reaches \expo{5}{-4}; alternatively, a device equipped with both \textsc{cz} and \textsc{cnot} primitives achieves the same goal with both two-qubit gates at $0.3\%$ infidelity (\textsc{cz} \expo{3.0}{-3}, \textsc{cnot} \expo{3.1}{-3}). This high tolerance to noise in the two-qubit gates is a result of the biased nature of the noise; this is described in more detail in \cref{app:FurtherLER}.

\cref{tab:ler_variants} sets these two models beside two variants of the XZZX model in which the shuttling error is raised to $10^{-3}$ per edge, within a factor of two of the level reported in 2024 by De Smet et al.~\cite{desmet2024highfidelitysinglespinshuttlingsilicon} if we here assume a \qty{10}{\micro m} full loop (\qty{2.5}{\micro m} edges). With the two-qubit gates unchanged $\Lambda$ falls to about 6, and with both two-qubit gates at $0.1\%$ infidelity it returns to about 10. The cost of dropping to $\Lambda\approx 6$ amounts to a physical qubit overhead of about $(30/23)^2$, i.e.\ a 70\% increase, for target LER $\approx 10^{-13}$.

For both devices, the Tier-2 decoder is a rare-event service whose load falls faster than the syndrome volume grows, and the \textsc{cz} + H circuit needs half the rate of the XZZX one at every distance, its matching problem being the easier of the two. For context, the figure also shows the performance of the Tier 1 alone; one sees that the presence of the Tier 2 is very advantageous. 

\subsection{\label{sec:decoder_coherence} Coherent shuttling noise}
As a spin moves through its loop, we assume the noise it experiences is of dephasing type, i.e. random Pauli-$Z$ errors are applied to the state with some probability. In practice, these errors might be coherent rather than stochastic and a spin in loop $k$ may receive a phase shift $e^{i\phi_k Z}$ every time it traverses the loop. The coherent nature of these errors can make them more damaging than uncorrelated stochastic noise~\cite{Kueng_2016,Marton_2023,Hines_2026}. In our case, after $N$ shuttle cycles the angles add up and apply a total phase shift $e^{iN\phi_k Z}$. The error probability then scales quadratically in $N$ rather than linearly~\cite{Iverson_2020}. Additionally, modelling the impact of these types of errors on an error-correcting code at the circuit level is non-trivial. Efficient tools like Stim~\cite{gidney2021stim} only simulate Clifford circuits with Pauli errors, and a recent method for handling general Markovian noise relies on perturbative expansions in the error strength~\cite{Hines_2026}.

On ancilla qubits, coherent phase noise stays local in space and time, because it commutes through all our two-qubit gates and is turned into a readout error when that ancilla is measured. It can thus build up over at most one extraction round and only spread to data qubits via imperfections in the two-qubit gates, which is a second-order effect. On data qubits, phase noise can be more damaging. One mitigation approach is to randomise the noise process by twirling~\cite{Wallman_2016}, which essentially turns the coherent phase shift described above into a dephasing channel. Both the CSS and XZZX codes we consider here are amenable to a cheap-to-implement variant of twirling, assisted by Hadamard and $\CNOT$ operations, respectively, which twirls whole blocks of the circuit instead of individual gates, similar to the approach in Ref.~\cite{Kern_2005}. Details of these methods are discussed in \cref{subsect:coherentNoise}.

Because exact circuit-level simulation of coherent noise is prohibitive at the code sizes considered here, the calculations in \cref{sec:LER_results} model the shuttling noise as independent Pauli-$Z$ errors with probability \expo{3}{-4} per edge on every move (see \cref{tab:ler_noise_set}). How closely this matches a real device will depend on its calibration and $g$-factor distribution; outside of a single extraction round, the stochastic assumption is well justified by the ancilla measurements and the available twirling scheme, as \cref{subsect:coherentNoise} shows for the CSS code.

\subsection{\label{sec:decoder_logic} From memory to logical operations}
The results of \cref{sec:LER_results} are for a short memory experiment;
logic changes this in three ways.
First,
logical non-Clifford gates, enacted by teleportation, depend on the decoder's reaction time~\cite[\S B.1]{gidney2025factor}.
Second,
transversal \textsc{cnot}s and \textsc{cz}s couple the detector graphs of several patches~\cite{correlated_decoding_2024}.
Third,
decoding long circuits requires windowed decoding~\cite{Dennis2002,Skoric2023,Tan2023},
and hence a decoder confidence score compatible with open temporal boundaries.
Fortunately, these aspects mesh comfortably with the decoder switching paradigm employed here;
the first two points are discussed in \cref{subsec:decoder_switching_during_logic},
and the third has already been studied in Refs.~\cite{Mishima2026,mehta2026practicalcostmagicstate,Birchall2026,Staples2026}.

A practical point should be acknowledged for the gate sets of \cref{sec:2Qgates}.
The \textsc{cz} + H scheme relies on a global $Y(\pi/2)$ pulse, whereas the transversal Hadamard of \cref{sec:logical_ops} acts on one patch and not on its neighbours; a device using that scheme therefore needs the global pulse to be addressable at the granularity of a patch, or the logical Hadamard must be realised by other means.

\subsection{\label{sec:defects} Hard defects, a.k.a. Damage or Dropouts}

Semiconductor fabrication naturally involves a small fraction of defective components. For silicon spin systems with a shuttling-based architecture, defects can be present on shuttling tracks, interaction zones for two-qubit gates, and measurement devices. In addition, it may be that some elements are operative but have such anomalously high noise that one would prefer not to use them (a recent study working with superconducting qubits noted the potential advantage of doing so~\cite{drouet2026defective}). Non-functioning components have variously been called dropouts, hard defects, and damage. 

In \cref{app:defects} we discuss the mitigation methods, arguing that provided defect rates are of the order 2\% or lower than an established solution called `Snakes and Ladders' \cite{lerouxSnakesAndLadders2025} can be directly adapted to the LoPi architecture. The implications for transversal gates are discussed; in short, the Snakes and Ladders approach is completely compatible although there are some guiding principles regarding how logical yoked memory (discussed later) should be orientated. If one assumes that 1\% of all components are hard defects, then surface codes designed at distance $d=27$ will perform as smaller codes, with a mean distance around $22$ (see \cref{fig:one_percent_defect_rate}). Each logical patch's distance is known to the compiler, so that it can prefer the $d\geq 23$ regions for heavy usage with the inferior patches kept as temporary workspace; consequently it is a fair estimate to say that a $d=27$ device with 1\% damage should be at least as capable as a $d=23$ defect-free device.

As noted in the Appendix, if one needs to tolerate higher levels of damage, a way forward has recently been described which uses shuttling to reroute around damage~\cite{eggerickx2026route}.

\begin{figure*}
    \centering    \includegraphics[width=0.9\textwidth]{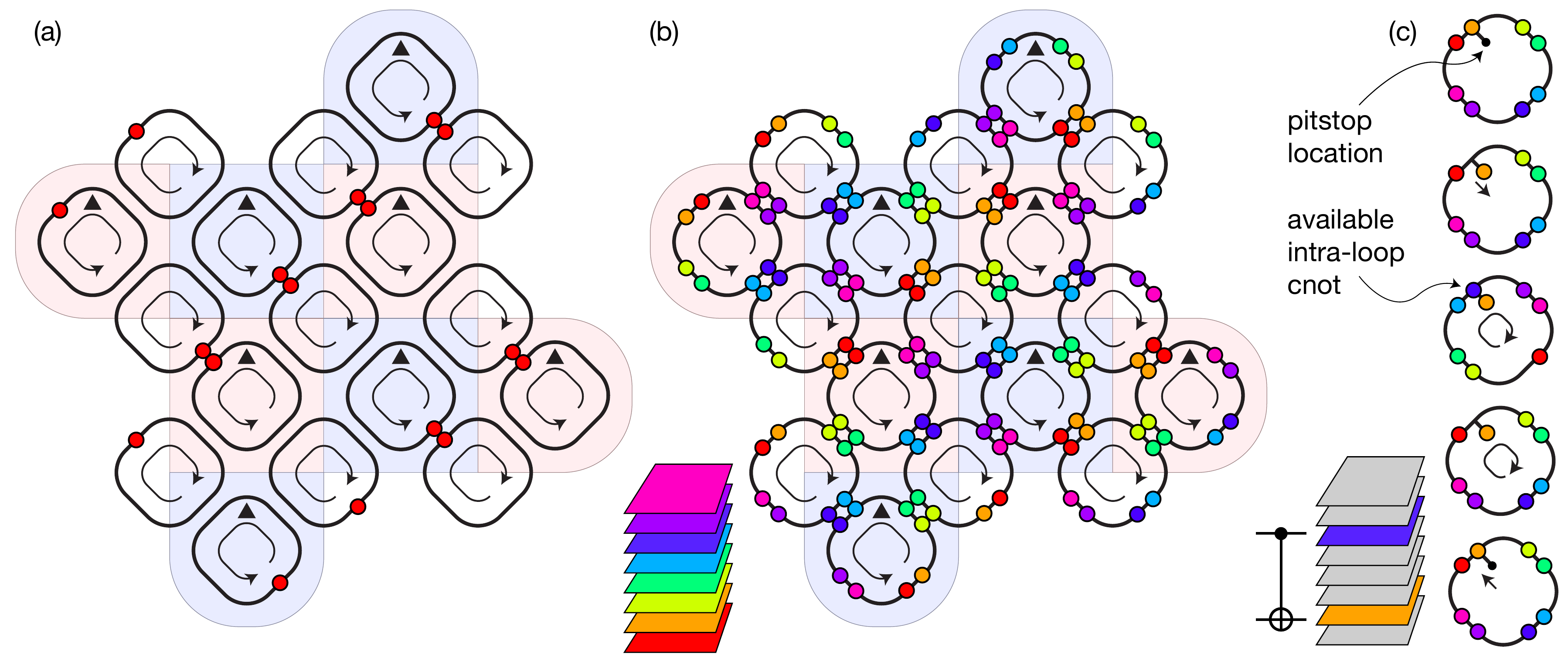}
    \caption{(a) Looped Pipeline architecture as introduced in the earlier \cref{fig:basicLoops}. The correspondence to the $d=3$ surface code is shown by the faintly coloured plaquettes behind the latticework. In (a) there is a single qubit in each loop (those in loops equipped with measurement sites are the ancillas). A single surface code is realised. (b) Illustration with 8 qubits present in each data loop and each ancilla loop; the 8 are in effect different species that do not normally interact within a loop, only with the same species in adjacent loops. Thus one realises a set of independent logical qubits coexisting in the same 2D plane, and the concept of a `virtual $z$-direction' coiled into the loops. The architecture was introduced in~\cite{Cai_2023}. (c) Long-range interactions along the $z$-direction are implemented by parking qubits in a pit stop (multiple pit stops will be present, only the relevant one is shown here). The sequence shown runs top-to-bottom and can be interleaved between two stabiliser cycles. This same process will occur in parallel in every loop which hosts the two involved logical qubits (thus, in all 9 data loops of the simple $d=3$ code shown in panel (b)).}
    \label{fig:LoPiFull}
\end{figure*}

\section{\label{sec:enhanced_SC} Capabilities enabled by LoPi}

So far we have not exploited the observation that each loop of our architecture can host multiple qubits. When this is taken into account, then in `memory mode' there is no immediate difference: each physical qubit interacts with its own type in adjacent loops, but not with other types in the same loop (see \cref{fig:LoPiFull}(b)). However, there are a number of ways that the coexistence of different logical layers in the same 2D space can in fact be exploited, and these are set out in this section. There is also a caveat regarding the independence of errors, which must be borne in mind e.g. when properly orientating yoked memories. 

\subsection{Device building blocks} \label{sec:regions}

As illustrated in \cref{fig:LoPiFull}, LoPi enables an effective 3D lattice, which we use to visualise the different building blocks of the device.
We use the following terminology:
\begin{itemize}
    \item \textit{patch}: a single surface code;
    \item \textit{stack}: a collection of surface codes living on top of each other in the `virtual $z$-direction' of the lattice (surface codes sharing the same loops in the LoPi picture), possibly but not necessarily {\it all} such coexisting layers;
    \item \textit{layer}: a collection of surface codes living in the same $xy$-plane (surface codes not sharing the same loops in the LoPi picture);
    \item \textit{region}: a collection of stacks. Four regions are distinguished: memory, compute, factories, and workspace. 
\end{itemize}

\begin{figure}[t]
    \centering
    \includegraphics[width=\linewidth]{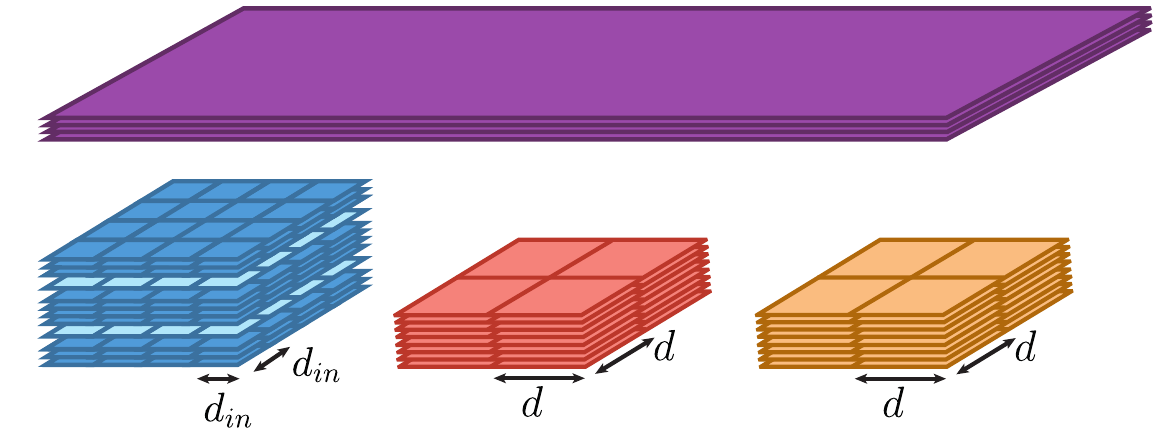}
    \caption{Device regions in the effective 3D lattice enabled by LoPi. The compute (red) and magic state factories (yellow) are composed of distance-$d$ surface codes. Transversal yoked memories (blue) are built upon distance-$d_\text{in}$ surface codes concatenated with a high-rate outer code. Lighter blue layers are workspace for the measurement of the outer code checks. These regions are connected via workspace layers (purple), which host \textit{bridges} enabling logical gate teleportation.}
    \label{fig:arch}
\end{figure}

The four distinct regions are represented in \cref{fig:arch}. Both compute and magic state factory regions are composed of distance-$d$ surface codes, while the memory uses patches of reduced distance $d_\text{in}$, whose error correction power is enhanced by concatenation with an outer code. The workspace hosts \textit{bridge} objects of variable sizes, enabling interaction between different stacks (and regions). Details about the memory, magic and these bridges will be given in the rest of this section.

\subsection{Transversal gates in LoPi} \label{sec:lpip}

One of the main strengths of LoPi is that it enables the implementation of transversal gates: \textsc{cnot}s between same-stack qubits, and Hadamard and $S$ gates via the folded surface code.
In a fault-tolerant algorithm,
consecutive logical Clifford operations need only be spaced apart by $\Theta(1)$ stabiliser measurement rounds:
fewer than the $\Theta(d)$ rounds needed if lattice surgery were used~\cite{zhou_low-overhead_2025}.

\subsubsection{CNOTs}

Perhaps the most obvious way that it is helpful to have multiple logical qubits coexisting in the same stack, is that it becomes possible to execute transversal logical \textsc{cnot} operations. Doing so requires only a small modification to the hardware and operations that are already present in order to support normal stabiliser operations (as described in the prior section). Specifically, we require a means to allow two qubits in the same loop to interact. The simplest way to do so is illustrated in \cref{fig:LoPiFull}(c) and involves the use of a pit stop location. Each data loop will have several such pit stops available. 

When computing with the Looped Pipeline, we will extensively make use of these transversal gates. Every added layer of transversal \textsc{cnot} effectively injects noise onto the surface code patches. This may be mitigated by spacing out the transversal layers with $r_\text{trans}$ stabiliser cycles: the sparser the transversal gates, the closer the LER to the memory case (at the cost of an increased compute time). \cref{app:transversals} estimates this overhead. We conclude that $r_\text{trans}=2$ is conservative (and indeed lower $r_\text{trans}$ is likely possible with smart compilation).

\begin{figure}[t]
    \centering
\includegraphics[width=\linewidth]{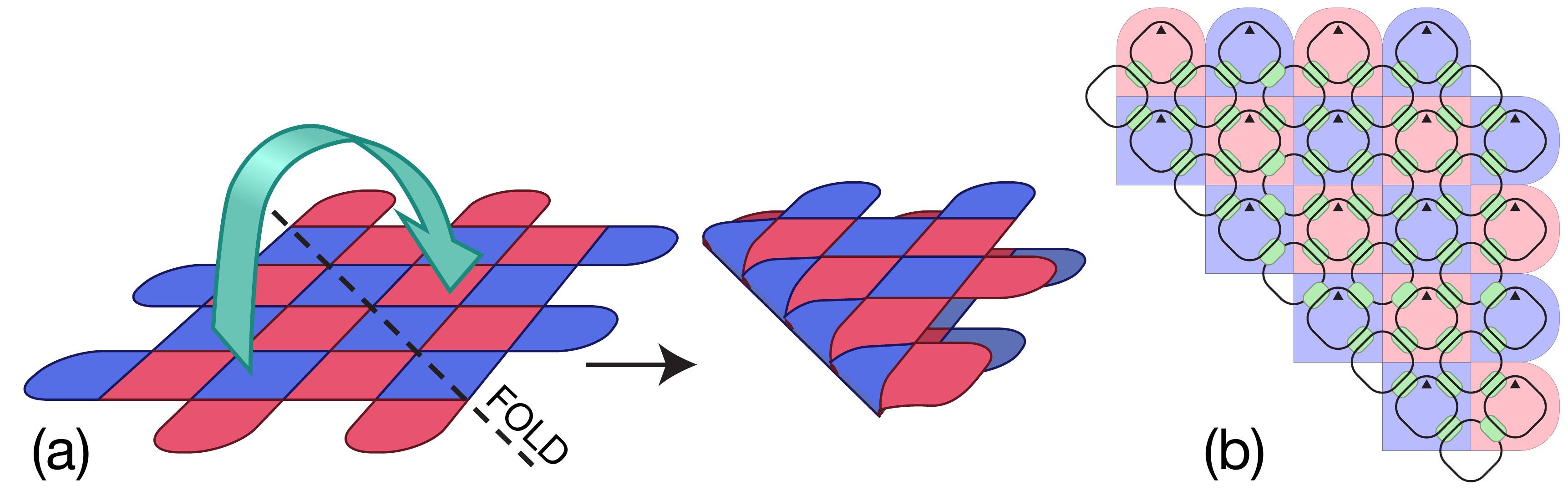}
    \caption{(a) Relation between a surface code ($d=5$) and the folded variant. (b) The LoPi architecture that can realise it, described in Ref.~\cite{sun2026foldedsurfacecodearchitecture}. Each loop hosts two data or two ancilla qubits for the code, except along the diagonal; those loops each host one qubit of the code, which is shuttled at twice the speed.
    }
    \label{fig:foldedCode}
\end{figure}

\subsubsection{Folded surface code} \label{sec:foldedSC}

Beyond \textsc{cnot}s, Hadamard and $S$ gates can also be made purely transversal (without additional patch rotation for $H$). This is enabled by exploiting the properties of the folded surface code, which is obtained by a simple enhancement of the LoPi architecture described in Ref.~\cite{sun2026foldedsurfacecodearchitecture}. This code is simply a variant where the canonically 2D square logical patch is folded along its diagonal, forming an isosceles right triangle as shown in \cref{fig:foldedCode}. Then X-type and Z-type borders of the patch are presented along each of the two remaining short sides. Consequently logical Hadamard operations no longer require $d$ rounds to compensate for unwanted reorientation of the patch, and $S$ gates are now transversal. The hardware adjustment is simply that certain loops, lying along a diagonal in the normal grid pattern, should have the option of shuttling at twice the speed (while hosting half as many qubits). 

Logic patches now span two layers of the `virtual $z$-direction' while occupying about half of the space in the $xy$-plane. Importantly, the transversal logical operations described in the subsection above remain available, i.e. folded-to-folded transversals are valid. An algorithm or subroutine that heavily relies on Hadamard or S operations can therefore fully benefit from this adaption. 

In the previous subsection, we required transversal \textsc{cnot} gates to be spaced by at least $r_\text{trans}$ stabiliser rounds, such that the additional noise incurred by the logical operation can be mitigated. We extend this concept here to Hadamards and $S$ gates, and now denote as $r_\text{trans} =2$ the number of rounds between any two transversal gates.

\subsection{Magic state factories} \label{sec:magicGeneration}

Magic states are consumed in order to implement non-Clifford logical operations, and therefore the quantum computer must continually generate them -- and with suitably low LERs. In recent years ideas such as magic state cultivation~\cite{gidney2024magic, vaknin2025efficient, sahay2025foldtransversal, claes2025cultivatingtstatessurface,chen2026efficient} have lowered the resource overhead, yet it often remains a bottleneck in quantum computing performance.

As explained in the previous subsection, transversal \textsc{cnot}s within a stack can conveniently be implemented in LoPi (without constraint that layers need be adjacent). The application to accelerated magic state synthesis in LoPi
has been studied in Sun and Cai~\cite{sun2026foldedsurfacecodearchitecture},
and the present paper refines the analysis in \cref{app:ccz_factories}.
We fold-transversally cultivate~\cite{sahay2025foldtransversal} eight T states which are then distilled into a $\ket{\CCZ}$ state.
Magic generation is fast because we place each distillation factory and its cultivations
in a single stack and implement all \textsc{cnot}s transversally.
We estimate preparation of a $\ket{\CCZ}$ state
takes the equivalent duration of
\begin{equation}
t_{\ket{\CCZ}} \approx 40 +7 r_\text{trans}
\label{eq:t_ccz}
\end{equation}
stabiliser cycles.
This is $1.59 \times$ faster because we used fold-transversal
(instead of original~\cite{gidney2024magic}) cultivation.

\subsection{Logical gate teleportation via the `bridge'} \label{sec:transversal_PM}

Combining same-stack logical \textsc{cnot}s with lattice surgery enables a range of effectively transversal logical gates between qubits in {\em distinct stacks} including \textsc{cnot}s, \textsc{cz}s, and same-basis parity measurements (PMs). Indeed, if we opted not to use the folded surface code (\cref{sec:foldedSC}) due to hardware preference, then the same methods would also enable effectively transversal Hadamard and S on the unfolded code. We therefore include those possibilities here as well.

\begin{figure*}
    \centering
    \includegraphics[width=\linewidth]{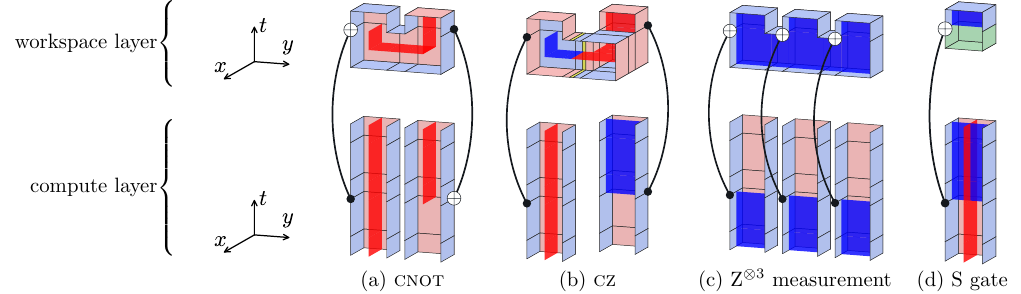}
    \caption{Lattice surgery pipe diagrams of some effectively transversal logical operations,
    enacted by teleporting a \emph{bridge}.
    X (Z) correlation surfaces are drawn red (blue),
    and each curved line represents a transversal gate between workspace and compute layer.
    The correlation surfaces show:
    (a) how $X_\mathrm{L}$ propagates from the left to the right qubit,
    (b) how $X_\mathrm{L}$ propagates to $Z_\mathrm{L}$ via a Hadamard (drawn yellow),
    (c) the measured parity,
    and (d) how $X_\mathrm{L}$ transforms into $Y_\mathrm{L}$.}
    \label{fig:bridge_examples}
\end{figure*}

The procedure for these gates (excluding Hadamard) is essentially teleportation~\cite{gottesman1999demonstrating}:
\begin{enumerate}
    \item In a vacant workspace layer, use lattice surgery to prepare
    a \emph{bridge}, i.e.\ a single logical resource state that may extend over multiple stacks and
    whose \emph{output ports}~\cite[p~326]{Tan2024} match the position, orientation, and size of the targeted patches within distinct stacks.
    This preparation can be done in advance of the desired operation.
    \item Apply transversal \textsc{cnot}s or \textsc{cz}s between the bridge's output ports and the targeted patches (patches `beneath' in the simple schematic of \cref{fig:arch}).
    \item Immediately measure the bridge's output ports in the relevant basis.
\end{enumerate}
The online time cost of this procedure is $r_\text{trans}$ rounds of syndrome extraction on the targeted patches, such that additional errors injected during the transversal operation can be detected by these rounds.
Offline in the workspace, the bridge preparation time cost is $\Theta(d)$ rounds.
\Cref{fig:bridge_examples} shows some examples of some possible logical operations.
A special case is the logical Hadamard,
which can be implemented as three sequential S-gate teleportations~\cite[\S 2.3.3]{KissingerWetering2024Book}:
\begin{equation}
H_\mathrm{L} =S_\mathrm{L} (HSH)_\mathrm{L} S_\mathrm{L}
\label{eq:bridge_based_hadamard}
\end{equation}
where the middle teleportation prepares its bridge in the opposite basis.
Note that bridges can bypass spacetime routing collisions experienced by conventional lattice surgery:
any such collision can be avoided by cutting the bridge into pieces and preparing each piece in a separate workspace layer.
The pieces can then be stitched together through transversal \textsc{cnot}s and port measurements.
\Cref{app:PM_fault_tolerance} demonstrates the fault tolerance of this gadget.

\begin{figure}
    \centering
    \includegraphics[width=\linewidth]{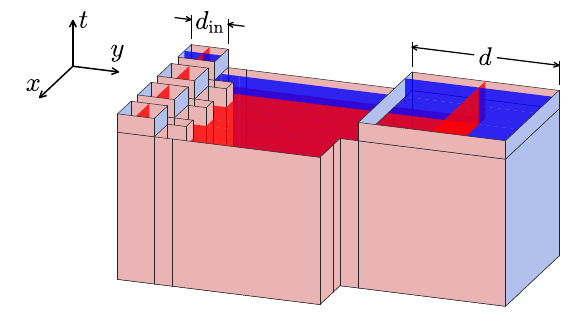}
    \caption{The lattice surgery pipe diagram of a bridge between
    a logical qubit in memory (four smaller patches) and one in the compute region (one large patch).
    This implements a \textsc{cnot}, $X_\mathrm{L}^{\otimes 2}$ measurement, or $Z_\mathrm{L}^{\otimes 2}$ measurement,
    depending on the basis the output ports are measured in and the transversal gates used.
    Two correlation surfaces are also shown.
    The large width and height of the bridge suppress logical hook and logical measurement errors, respectively.}
    \label{fig:memory_compute_bridge}
\end{figure}

We can also define bridges that act on patches of \emph{different} widths,
hence perform operations directly between the memory and compute regions;
\cref{fig:memory_compute_bridge} shows an example.
For such a hybrid bridge,
care must be taken to suppress logical measurement errors and logical hook errors to distance $d$,
which can be done by extending the time- and space-like dimensions of the bridge to $d$;
this is explained further in \cref{app:PM_fault_tolerance}.

We note our bridge gadget generalises Chen et al.'s idea for same-basis PMs; these were first investigated
in the context of hierarchical memories~\cite{chen2026hierarchicallogicalprocessorrotated}, which we adopt and describe in the next subsection.

\subsection{Transversal yoked memories} \label{sec:memory_region}

It is preferable to store idling qubits in a memory code that, although not suited for computation, achieves a higher encoding rate than the bare surface code. In this paper,  we adopt the 2D yoked surface code~\cite{gidney_yoked_2025} for our memory qubits. The underlying idea is to concatenate distance-$d_\text{in}$ patches with an outer code of distance $d_\text{out}$. This outer code is chosen for its high rate, at the cost of a small distance, typically 2 or 4. This however allows for $d_\text{in}$ to be only a fraction of $d$, yielding significant overhead reductions. 

The yoke method is effective because the errors that occur on the small inner-code patches are independent of one another. A simple rule to ensure this is the case in the LoPi architecture, is that the patches in a given yoked cohort must not share a stack -- thus, any hardware fault affecting multiple physical qubits in a loop does not cause correlated errors between yoked logical qubits.

Rather than directly implementing Ref.~\cite{gidney_yoked_2025}'s yoking strategy, which is based on lattice surgery, we rather exploit \emph{bridge} gadgets (described in \cref{sec:transversal_PM}) to measure the outer code stabilisers. At a target LER of $10^{-14}$ per logical qubit per cycle, we estimate a physical qubit overhead reduction between $\times2.9$ and $\times3.3$. A lattice-surgery-based protocol would achieve a $\times 2.9$ reduction, but with significantly longer outer code measurements. Details about the implementation and the simulation pipeline can be found in \cref{app:yoked_memories}.

\subsection{Universal logical operations}\label{sec:logical_ops}

\begin{table*}
    \centering
    \setlength{\tabcolsep}{12pt}
    \begin{tabular}{ccccc}
        \toprule
        Folded or unfolded & Regions & Logical operation & Implementation & Round \\
        surface code? & targeted & & & count \\
        \midrule
        \multirow{4}{*}{either}
        &
        \multirow{2}{*}{compute}
        & intrastack \textsc{cnot/cz} & transversal & \multirow{2}{*}{$r_\text{trans}$} \\
        & & interstack \textsc{cnot/cz}/PM & bridge & \\
        \cmidrule(l){2-5}
        &
        memory/both
        & interstack \textsc{cnot/cz}/PM & bridge & $\mathbin \le d_\text{in}$ \\
        \cmidrule(l){2-5}
        & both & memory extract/inject & two bridges & $d_\text{in} +r_\text{trans}$ \\
        \midrule
        folded & compute & S/H & transversal & $r_\text{trans}$ \\
        \midrule
        \multirow{2}{*}{unfolded} & \multirow{2}{*}{compute} & S & bridge & $r_\text{trans}$ \\
        & & H & three bridges & $3r_\text{trans}$ \\
        \bottomrule
    \end{tabular}
    \caption{Online time cost of the universal operation set.
    Compute and memory patches have code distances $d$ and $d_\text{in}$ respectively.
    We assume that the bridges are prepared prior to the measurements.
    PM = parity measurement.}
    \label{tab:logical_ops}
\end{table*}

As set out in the preceding subsections, LoPi's transversal gates are advantageous for fast logic. The device hosts two species of logical qubit: \emph{memory qubits}, inner patches of reduced distance $d_\text{in}$ protected to an effective distance $\sim d_\text{out}d_\text{in}$ by the outer code (\cref{sec:regions}); and \emph{compute qubits}, unyoked patches of full distance $d$. All logical operations reduce to a small set of primitives falling into two classes:
    bridge-mediated operations, which can act on memory qubits and/or compute qubits,
    and unitary transversal operations, which act on compute qubits only;
        memory qubits participating in them hence must first be extracted out of memory.
The cost of each gate is given in \cref{tab:logical_ops}, with a detailed explanation below.

\paragraph{\textsc{cnot}s and \textsc{cz}s} Between same-stack compute qubits, these gates are transversal.
\textsc{cnot}s and \textsc{cz}s involving one or two logical qubits in memory
are performed with a bridge (\textsc{cnot} example in \cref{fig:memory_compute_bridge})
that may be split across two workspace layers if it helps routing connectivity.

\paragraph{$S$ gates}
We consider $S$ gates only for compute qubits.
If using the folded surface code, the $S$ gate is transversal.
Otherwise, we resort to a 1-port bridge:
we prepare a logical S state in the workspace via Gidney's method~\cite{Gidney2024inplaceaccessto}
then teleport it onto the desired qubit using a transversal \textsc{cnot}.
The $\lfloor d/2\rfloor+2$ stabiliser rounds required to prepare the logical S state are performed offline.

\paragraph{Hadamard gates} Logical Hadamards are transversal: a single layer of physical Hadamards implements $H_\mathrm{L}$ while exchanging the roles of the $X$- and $Z$-stabilisers, and hence the two boundary types.
No further patch rotation ($d$ rounds) is needed
    if the surface code is folded
    or if the patch is brought back to memory afterwards
        (the shape of the bridge can be adjusted to match the Hadamarded patch's boundaries).
Otherwise, we avoid patch rotation using the three-bridge implementation in \cref{eq:bridge_based_hadamard}
whose online time cost is $3 r_\text{trans}$.
Memory logical qubits cannot be addressed selectively by Hadamards (a transversal Hadamard must target all qubits in a yoked cohort), so extraction out of memory is required.

\paragraph{Parity measurements}
These are implemented via the bridges introduced in \cref{sec:transversal_PM}.
Note that if a memory patch interacts with consecutive bridges (as is the case for yoked stabiliser measurement),
such interactions that are in the same basis should be temporally spaced by $d_\text{in}$-rounds;
this is a conservative rule introduced by Chen et al.~\cite[p~2]{chen2026hierarchicallogicalprocessorrotated}
to suppress error propagation from a memory patch to multiple bridges.

\paragraph{Extraction out of memory} Extraction is teleportation-based: a fresh compute patch $C$ is prepared in $\ket{+_\mathrm{L}}$, a hybrid $(Z_M Z_C)_\mathrm{L}$ PM is performed between
$C$ and a set of memory patches $M$,
and $M$ is read out in the $X$ basis using another PM (its data qubits cannot be read out destructively as this would impact other logical qubits stored in the memory).
This leaves the stored state on $C$ up to a Pauli-frame update and frees the memory slot. Injection back into memory is the mirrored protocol with the roles of $M$ and $C$ exchanged.
Note these two PMs are exempt from the $d_\text{in}$-spacing requirement since they are in different bases.

\paragraph{Magic} The generation of a $\ket{\CCZ}$ state requires $t_{\ket{\CCZ}}=54$ stabiliser rounds for patches of nominal distance $d=27$ (effective distance 23 with $\mathbin\sim1\%$ of components defective), as explained in \cref{app:ccz_factories}.

Together with transversal initialisation and readout alongside software Pauli-frame updates, these primitives generate the Clifford group and the Toffoli gate, and are therefore universal.

\section{\label{sec:compile}Compilation of an adder}
Adders are key subroutines of many fault-tolerant algorithms \cite{low2026denser, gidney2025factor, shor_1997, rubin_materials_2023}. In particular, we will focus on ripple-carry adders~\cite{cuccaro_adder_2004, gidney_halving_2018} that need few qubits and Toffoli gates, but whose carry must propagate from bit to bit so that their latency grows linearly with the number of bits. 

The compilation of adders has been explored for different platforms in the literature. Low et al.~\cite{low2026denser} compiled such an adder with lattice surgery, assuming superconducting-qubit parameters, and Zhou et al.~\cite{Zhou_2025} with transversal gates on neutral atoms. Chadwick et al.~\cite{chadwick_snaq_2026} evaluated the latter on a silicon spin-qubit architecture, finding a smaller space-time volume than with lattice surgery but a $2\times$ longer duration. 

Here we compile the controlled adder of Low et al.\ with the transversal gates of LoPi. It is a key subroutine of their FeMoco algorithm, which, to our knowledge, gives one of the most efficient published surface-code resource estimates for this problem (it has recently been compiled on cat qubits~\cite{kroell_cat_2026} with fewer resources). We take their lattice-surgery compilation as our baseline to gauge the improvement brought by transversal gates over lattice surgery. Moreover, their compilation is fully specified, so that its timing model can be ported to our silicon hardware parameters.

\subsection{\label{sec:adder} Ripple-carry adder}
\begin{figure*}[t]
    \centering
    \includegraphics[width=\linewidth]{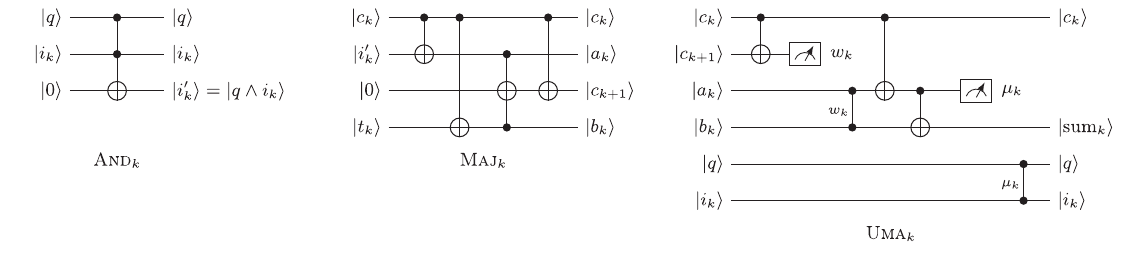}
    \caption{Sub-blocks of the controlled adder. (left) The \textsc{And}$_k$ block turning the controlled adder into an uncontrolled one with a modified input. (middle) The \textsc{Maj}$_k$ block computing the carry through a majority operation with $a_k = i'_k\oplus c_k$ and $b_k = t_k\oplus c_k$. (right) The \textsc{Uma}$_k$ block uncomputing the carry and outputting the sum. Both measurements of \textsc{Uma}$_k$ are performed in the X basis, and depending on their outcome ($w_k$ and $\mu_k$) \textsc{cz} corrections might be applied. The figure is adapted from \cite{low2026denser}.}
    \label{fig:adder}
\end{figure*}

The adder studied by Low et al.~\cite{low2026denser} adds an $N$-bit angle register $i$ and a phase-gradient register $t$ controlled on the state of a qubit $q$, with $N = 15$ for the study of FeMoco with 76 orbitals. Each bit $k$ goes through three sub-blocks (see \cref{fig:adder}), which together form block $k$. First, \textsc{And}$_k$ computes $i^{'}_k = q \wedge i_k$ turning the controlled adder into an uncontrolled one with a modified input. Then, \textsc{Maj}$_k$ computes the carry $c_{k+1}$ and \textsc{Uma}$_k$ uncomputes it and returns the sum (`unmajority and add'~\cite{cuccaro_adder_2004}). While the \textsc{And}$_k$ and \textsc{Maj}$_k$ each consume a $\ket{\CCZ}$ state, \textsc{Uma}$_k$ does not as it relies on measurement-based uncomputation \cite{gidney_halving_2018}. Because the addition is performed modulo $2^N$, the top block ($k = N-1$) does not need a \textsc{Maj} block. We summarise below the layout and the compilation. For more details and derivations see \cref{app:adder}.

\subsection{\label{sec:arch} Layout and timing}
To be able to process every bit in parallel, each one of them is associated with a single stack hosting its own $\ket{\CCZ}$ factory in the compute region ($F=N$ stacks). As such, apart from the bridge PM preparing the pre-shared pairs (\cref{app:copies}), every gate in block $k$ acts only (transversally) within stack $k$. The first $F-1$ stacks are composed of 24 patches of distance $d=27$: 12 for the factory and 12 for operands and ancillas (the top stack only needs 17, see \cref{tab:inventory}). Moreover, two short bridges connect neighbouring stacks (see \cref{app:arch}). Every patch uses the folded surface code \cite{sun2026foldedsurfacecodearchitecture} so that we can perform fast Hadamard gates as briefly explained in \cref{sec:foldedSC}. Since a folded patch spans two layers, a stack is composed of 48 layers (see \cref{tab:inventory}, to which we need to add up to four bridge layers). As we are concerned with the adder, we assume that copies of $q$ and $i_k$ are already present in each stack $k$, and thus do not account for the cost of their preparation. Finally, we express all durations in terms of the stabiliser cycle time $T_\text{stab} = \qty{4.2}{\micro s}$ (of the CSS code). In our model, a transversal \textsc{cnot} gate lasts $t_\textsc{cnot} = T_\textsc{cnot}/T_\text{stab} = 0.39$ cycles while a transversal Hadamard lasts $t_H = 0.12$ cycles. Two transversal gates on the same patch must be separated by $r_\text{trans} = 2$ cycles, a readout takes $t_\text{meas} = 0.12$ cycles (\qty{0.5}{\micro s}), the decoder reaction time is $r_\text{react}=1$ cycle and the factory period is $t_{\ket{\CCZ}}=54$ cycles (see \cref{app:ccz_factories}).
 
\subsection{\label{sec:parallelmaj} Parallelising the MAJ and UMA blocks}

The ripple-carry adder of \cref{fig:adder} seems to be serial as \textsc{Maj}$_{k+1}$ needs as input the carry $c_{k+1}$, which is the output of \textsc{Maj}$_k$. Each link of this chain is also slow: the carry comes from an AND gate teleported from a $\ket{\CCZ}$ state (see \cref{fig:and_trans} in the Appendix), whose Clifford corrections depend on decoded measurement outcomes and must be applied before the carry is passed on. Two ingredients remove these issues. 

First, each carry reaches the next stack through a pre-shared Bell pair (near$_k$, far$_k$), prepared by a bridge measurement during the \textsc{And} step (a similar technique was explored by Zhou et al.~\cite{Zhou_2025}). \textsc{Maj}$_{k+1}$ only uses far$_k$ as a \textsc{cnot} control, while writing the carry only acts on near$_k$ in stack $k$. As such \textsc{Maj}$_{k+1}$ can run before the carry is written into far$_k$ (\cref{app:copies}). Second, for this to work, far$_k$ must differ from the carry only by a Pauli frame flip. The corrections of the teleported AND gate are \textsc{cnot}s from the data onto its output, so until they are applied the carry is wrong by an amount that depends on the data itself, which cannot be tracked in the Pauli frame. In the \textsc{Maj} blocks, each correction is therefore parked in a \emph{chimney} \cite{low2026denser, gidney_chimney_2019}, a pair of patches prepared in advance in a Bell state and coupled to the data right away. Whether the correction is applied is decided later by choosing in which basis the chimneys are measured (\cref{app:parallelmaj}). The remaining Pauli flip on far$_k$ is absorbed by the chimney bases chosen in \textsc{Maj}$_{k+1}$ (\cref{app:offset}). The \textsc{Uma} blocks are parallelised in the same way, with their \textsc{cz} fix-ups parked on pre-prepared \textsc{Uma} chimneys (\cref{sec:paralleluma}). 

Every quantum gate of all \textsc{Maj} and \textsc{Uma} blocks therefore fires in a window whose depth does not depend on $F$. Only the chimney readouts (whose bases are set by classical decisions) remain serial: \textsc{Maj}$_{k+1}$ chooses its chimney bases once the \textsc{Maj}$_{k}$ chimneys have been read. We thus get a bottom-up chain of $F-1$ \textsc{Maj} decisions followed by a top-down chain of $F-2$ further \textsc{Uma} decisions (the decision of \textsc{Uma}$_{F-2}$ does not wait for the \textsc{Maj} chain), each link costing one reaction and one readout (\cref{app:serial}, \cref{sec:paralleluma}).

\subsection{\label{sec:adder_compilation} Latency}
The latency of the adder $t_\text{adder}$ is defined as the time between the arrival of the first $\ket{\CCZ}$ state (consumed by the \textsc{And} step) and the final operation of the adder. Here, the last operation is the read of the last \textsc{Uma} chimney. As in~\cite{low2026denser}, the final \textsc{cz} corrections coming from the uncomputation of the $i'_k$ are deferred and thus not counted in the latency (\cref{app:finalcz}). 

The part of the latency growing with $F$ comes from the chain of $2F-3$ ($F-1$ \textsc{Maj} and $F-2$ \textsc{Uma}) decisions. Each decision needs the outcome of the previous one, except the first one, made by \textsc{Maj}$_{0}$. The latency therefore has four parts. First, we wait for the \textsc{And} step ($t_\text{AND}$ cycles) to free the factory. Second, we generate the next $\ket{\CCZ}$ state ($t_{\ket{\CCZ}}$ cycles). Third, we wait until the \textsc{Maj}$_0$ has made its decision and its chimneys have been read (we denote this time by $t_{\textsc{Maj}_0}$). Finally, now that the first decision has been made, each of the remaining $2F-4$ decisions costs one decoder reaction and one readout such that:
\begin{align}
t_\text{adder} = {} & t_\text{AND} + t_{\ket{\CCZ}} + t_{\textsc{Maj}_0} \nonumber\\
& + (2F-4)\,(t_\text{meas} + r_\text{react}), \label{eq:Tadder}
\end{align}
with 
\begin{align}
    t_{\textsc{Maj}_0} = \max\big(&3t_\textsc{cnot}+2r_\text{trans}+t_\text{meas}+r_\text{react}, \nonumber\\
&4t_\textsc{cnot}+3r_\text{trans}\big)+t_\text{meas}, \label{eq:T0}
\end{align}
where the first argument is set by the decoder and the second by the gates (see \cref{app:compilation} for the derivation). This holds as long as the chain lasts longer than the gates of a stack, i.e.\ for $F \geq 5$ with our durations (see \cref{app:compilation}). With the durations of \cref{sec:arch} and $F = 15$, the adder takes $t_\text{adder}=93.4$ cycles, i.e.\ \qty{392}{\micro s}.

To evaluate the gain brought by the LoPi architecture, we compare our compilation with the explicit lattice-surgery compilation of this adder by Low et al.~\cite{low2026denser}, ported to silicon spin qubits. For both, we use a code distance $d = 27$, a one-cycle decoder reaction and a $0.12$-cycle (\qty{0.5}{\micro s}) readout. In their model, the \textsc{And} step takes $d$ cycles, their factory outputs a $\ket{\CCZ}$ state every $5.3d$ cycles, and the \textsc{Maj} gates take $2d$ cycles (after which the \textsc{Maj} chimneys are resolved one after the other, at one reaction time each) \cite{low2026denser}. Their links do not include a readout. We add $t_\text{meas}$ to every link of both compilations. For the comparison to be fair, we consider that both compilations add modulo $2^N$, so that the top block has no \textsc{Maj} and thus both have the same decision chains (with $F-1$ \textsc{Maj} decisions and $F-2$ \textsc{Uma} decisions). While Low et al.\ do not cost the \textsc{Uma} chain, we assume that it is also resolved top down and thus take it to be the same as ours.

Their latency thus has the form of \cref{eq:Tadder} with $t_\text{AND}=d$, $t_{\ket{\CCZ}}=5.3d$ and $t_{\textsc{Maj}_0}=2d+r_\text{react}+t_\text{meas}$. Indeed, their chimneys exit the \textsc{Maj} block $2d$ cycles after the $\ket{\CCZ}$ state is ready to be used, and the chimneys of \textsc{Maj}$_{k}$ are resolved $(k+1) (r_\text{react} + t_\text{meas})$ later. As such, those of \textsc{Maj}$_{0}$ are resolved one reaction time and one readout after the \textsc{Maj} block ends. Up to the last \textsc{Maj} chimney, we reproduce the second argument of their batch time \cite{low2026denser} (the first being set by the factory throughput) to which we add the \textsc{Uma} chain. This gives $t_\text{adder}=254.3$ cycles i.e.\ \qty{1.07}{ms} at $F=15$ (\cref{tab:latency}).
 
The transversal-based version is thus $2.7\times$ faster overall. The gain comes from the ability to perform transversal operations: the factory ($t_{\ket{\CCZ}}$) goes from $143.1$ to $54$ cycles, the \textsc{And} step ($t_\text{AND}$) goes from $27$ to $2.6$ and the time until the chimneys of \textsc{Maj}$_{0}$ have been read ($t_{\textsc{Maj}_0}$) from 55.1 to 7.7. However, part of the factory gain comes from a slack of $d$ cycles that Low et al.\ include in $t_{\ket{\CCZ}}$ to account for the non-deterministic cultivation process \cite{low2026denser}, while we use the mean cultivation time. Without this slack, their latency would be 227.3 cycles and the speed-up $2.4\times$.

Until this point, we have made an `apples to apples' comparison between our LoPi architecture and a simple all-planar surface code architecture, both in silicon with the same stabiliser times etc. It is also interesting to compare LoPi to the superconducting system assumed by Low et al. This is straightforward since one need only revise the all-planar solution with the relevant superconducting system parameters. Specifically: a fast \qty{1}{\micro s} stabiliser cycle, and a \qty{10}{\micro s} reaction time so that their batch time \cite{low2026denser} evaluated at $d=27$ and $F=15$ gives \qty{374}{\micro s} up to the last \textsc{Maj} chimney (\qty{364}{\micro s} with the modulo-$2^N$ saving of \cref{tab:latency}). Adding the \textsc{Uma} chain, which they do not cost, gives \qty{514}{\micro s} (\qty{494}{\micro s} with the saving). Our LoPi silicon adder is therefore $1.3\times$ faster in wall-clock time than the Low et al.\ compilation, and $1.1\times$ faster if both are stopped at the last \textsc{Maj} chimney (\qty{331}{\micro s} against \qty{364}{\micro s}). This is despite the LoPi system's $4.2\times$ slower stabiliser cycle. The gain comes from our shorter reaction time (\qty{4.2}{\micro s} against \qty{10}{\micro s}). However if we instead assume the same reaction time as theirs, our transversal gates still largely compensate for our $4.2\times$ slower cycle: our adder would then take \qty{549}{\micro s}, only about 11\% longer than the \qty{494}{\micro s} estimated for theirs.

The adder allows a clear comparison, but we expect it to understate the benefit of LoPi, for two reasons. First, the part of its latency that grows with the number of bits is set by the decoder reaction time, which transversal gates cannot shorten. Second, it makes little use of the connectivity of LoPi: for example, it never moves logical qubits between the memory and compute regions. Subroutines whose latency is dominated by gates rather than by classical feed-forward, or that move more data between memory and compute, such as phase oracles and block encodings, may therefore see larger speed-ups; we leave their study to future work.

\begin{table}[h!]
\centering\scriptsize\setlength{\tabcolsep}{3pt}
\renewcommand{\arraystretch}{1.3}
\begin{tabular*}{\columnwidth}{@{\extracolsep{\fill}}lrrrrr@{}}
\toprule
$F=15$ & \makecell{\textsc{And} +\\ factory} & $t_{\textsc{Maj}_0}$ & \makecell{\textsc{Maj}\\chain} & \makecell{\textsc{Uma}\\chain} & Adder\\
\midrule
Lattice surgery & 170.1 & 55.1 & 14.6 & 14.6$^{*}$ & 254.3\\
This work & 56.6 & 7.7 & 14.6 & 14.6 & 93.4\\
Speed-up & & & & & $2.7\times$\\
\bottomrule
\end{tabular*}
\caption{Latency of the controlled adder at $F=15$ for the lattice-surgery compilation of Low et al.~\cite{low2026denser} and ours, on the same silicon hardware ($d=27$, \qty{4.2}{\micro s} stabiliser cycle, \qty{4.2}{\micro s} or 1-cycle reaction time, \qty{0.5}{\micro s} or 0.12-cycle readouts, modulo-$2^N$ saving for both). We express the timings as stabiliser cycles from the arrival of the first $\ket{\CCZ}$ state. And + factory: time corresponding to the arrival of the \textsc{Maj} resource (lattice surgery: a $d$-cycle \textsc{And} step plus $t_{\ket{\CCZ}}=5.3d$; ours: 2.6-cycle \textsc{And} step plus a 54-cycle factory period). $t_{\textsc{Maj}_0}$: time until \textsc{Maj}$_{0}$ has made its decision and its chimneys have been read ($2d+r_\text{react}+t_\text{meas}$ against our $t_{\textsc{Maj}_0}$). Adder: last \textsc{Uma} chimney measured ($t_\text{adder}$, \cref{eq:Tadder}); the final $\CZ(q,i_k)$ are deferred in both. \textsc{Maj} chain and \textsc{Uma} chain: $F-2$ further decisions each, each costing one reaction and one read ($r_\text{react}=1$, $t_\text{meas}=0.12$ cycles). Values are rounded to 0.1 cycles so the rows do not add up exactly. $^{*}$Our estimate; if we instead resolved all their \textsc{Uma} chimneys in one reaction we would get 240.9 cycles and still obtain a $2.6\times$ speed-up.}
\label{tab:latency}
\end{table}

\section{\label{sec:conclusions}Conclusions}

The analysis we have presented here establishes the Looped Pipeline (LoPi) architecture as a promising option for fault-tolerant silicon-spin based quantum computing. Using silicon-specific noise models we have found that the component fidelities required for strong error suppression can be relatively forgiving, compared to generic depolarising models. We have confirmed that coherence in the noise processes can be mitigated, and that methods for tolerating finite (e.g. 1\%) rates of component dropout are available.  

Moreover we have explored the ways in which LoPi allows us to extend the canonical surface code -- our architecture remains two-dimensional, but transversal gates are possible and this enables significant enhancements for all QPU functions: memory, logic, magic state generation, and inter-region connectivity. By applying these methods in the context of the quantum addition task, a common subroutine in many applications, we show that a factor of $2.7$ speed-up over canonical methods is achieved.

Multiple directions for future research are suggested by this work. Broadly they divide into topics that further establish the performance of LoPi or the optimal way to compile codes to it, versus the topic of finding  alternatives to LoPi such as the recently proposed NeST scheme~\cite{siegel2026nest}. In the former category we would include further work on damage tolerance, which can go beyond the 1--2\% of the Snakes and Ladders scheme~\cite{lerouxSnakesAndLadders2025} by directly relying on the flexibility afforded by shuttling routes~\cite{eggerickx2026route}. Extending our present analysis of coherent noise impacts to larger studies is also of interest. A third direction relates to the deepest physical level of the system: we have assumed single-spin qubits (`Loss--DiVincenzo' qubits) throughout, but recent hardware developments have highlighted the merits of three-spin exchange-only qubits~\cite{hrl_digital_2026} while other work has shown that dual-spin implementations have merits as leakage-exploiting codes~\cite{siegel2026erasure}. These are all in principle compatible with LoPi, but the required variations of the low-level architecture have not been explored in this paper. 

It is interesting to estimate the QPU size needed to host a meaningful number of logical qubits at the $d$-round LER of $\sim10^{-13}$ from \cref{fig:ler_switching}.  Accounting for physical dropouts at $1\%$ by setting $d=27$ instead of the $d=23$, and using a layout like that in \cref{fig:basicLoops}(a) the data-to-data pitch is about \qty{4.2}{\micro m}. A single stack of surface code patches with a gap perimeter would then correspond to a region of width $\approx 28\times \qty{4.2}{\micro m}=\qty{118}{\micro m}$. Therefore with, say, 20 layers per stack this is a logical density of $20/(0.118)^2\approx 1400$ per square millimetre (neglecting the compression possible with yoked memories). A few square millimetres could therefore constitute a QPU of sufficient logical capacity for all of the mooted early utility era quantum tasks, such as RSA cryptanalysis or investigations of FeMoco -- these typically require at most a small number of thousands of logical qubits. As noted above, the speed of such a device should be competitive with the fastest alternative approaches.

Of course the supporting systems, including measurement processing, decoders, calibration etc, will still necessitate significant additional bulk -- at least in early realisations. But it is encouraging that the core system would be so compact. It is significant that silicon spin qubits operate at the high end of dilution fridge temperatures, in the hundreds of millikelvin (with experiments reporting success above \qty{1}{K}). The task of maintaining the chip's operating temperature is aided by the greatly increased cooling power at such temperatures, versus the few-millikelvin domain.

Perhaps the most interesting and challenging direction is that of compilation: finding the optimal way to map a full algorithm onto LoPi's rich set of logical operations. This last task may be beyond what is reasonable for a human team to attempt, and might instead need to await more mature automatic compilation tools.

These directions would complete the picture of LoPi as a platform for quantum computing. The other main direction would be to aim to `beat' the performance of LoPi using ultra-high-rate codes. To our knowledge the present paper is the most complete specification of a silicon-spin-based quantum computer and its operational performance. It therefore serves as a reference against which to measure alternative methods. Obviously one would expect far greater logical qubit densities (given a similar density of physical qubits) but the costs in terms of fidelity demands, computation time, and decoder complexity would need to be fully accounted for. This is perhaps the most exciting challenge ahead for researchers interested in the best route to fast, fault-tolerant, highly compact quantum computing with silicon.

\section*{Acknowledgements}

The authors are grateful to Vasco Ferreira, Po-Wei Huang, Bálint Koczor, Annina Lieberherr and Matt Sims-Goh for helpful conversations. ZC acknowledges support from the EPSRC Quantum Technologies Career Acceleration Fellowship (UKRI1226).
TC acknowledges support from
an EPSRC DTP studentship and three EPSRC projects:
QCS Hub (EP/T001062/1),
RoaRQ (EP/W032635/1),
and SEEQA (EP/Y004655/1). HJ and TRB acknowledge support from the QUICHE project (QUantum Integrated CHEmistry, reference: 10150101) funded by Innovate UK.

AI tools including Claude were used in the production of this work. They were crucial in designing and executing simulation runs, such as our main LER results in \cref{fig:ler_switching}, as well as exploratory work on theoretical derivations. The manuscript was written by the authors directly, parts of which were then revised using AI. The authors take full responsibility for its content.

\bibliography{refs}

\appendix

\section{Silicon spin quantum computing}

\subsection{Single-qubit gates}\label{appendix:single-qubit}

The Hamiltonian for a single qubit in the presence of a fixed magnetic field $\vec{B}_0 = (0, 0, B_0)$ is given in the $\{\ket{\uparrow},\ket{\downarrow}\}$ basis by,
\begin{align}
    H = \mu_B g \vec{B}_0\cdot\vec{S} 
   = \frac{1}{2} \begin{pmatrix}
        \omega_0 & 0 \\
        0 & -\omega_0
    \end{pmatrix} 
    \label{eq:zeeman_split_hamil}
\end{align}
where we set $\hbar = 1$, $\omega_0 \coloneqq \mu_B g B_0$ is the Zeeman splitting (which we denote $E_z$), $\mu_B$ is the Bohr magneton, and $g$ the electron's $g$-factor. To perform single-qubit gates, a transverse drive $\vec{B}_1 = (B_1\cos(\omega t + \phi), 0, 0)$ is added. Transforming to a frame rotating at the drive frequency $\omega$ and applying the rotating-wave approximation (RWA) yields,
\begin{align}
    H = \frac{1}{2}\begin{pmatrix}
        \delta \omega & \Omega e^{-i \phi} \\
        \Omega e^{i\phi} & -\delta \omega
    \end{pmatrix}
\end{align}
where $\delta \omega = \omega_0 - \omega$ is the detuning and $\Omega \coloneqq  \tfrac{1}{2}\mu_B g B_1$ is the Rabi frequency. Driving on resonance ($\delta\omega = 0$) enables rotations about any axis in the $xy$-plane by modulating the drive phase $\phi$, which with virtual $Z$ gates yield universal single-qubit control.

The exact unitary evolution $U(t)$ in the rotating frame (within the RWA) is given by,
\begin{align}
    U(t) &= \exp(-iHt) \nonumber \\
    &= \resizebox{0.4\textwidth}{!}{$
    \begin{pmatrix}
        \cos(\frac{\Omega_{r,1}t}{2})-i\frac{\delta \omega}{\Omega_{r,1}}\sin(\frac{\Omega_{r,1}t}{2}) & -ie^{-i\phi}\frac{\Omega}{\Omega_{r,1}}\sin(\frac{\Omega_{r,1}t}{2})  \\
        -ie^{i\phi}\frac{\Omega}{\Omega_{r,1}}\sin(\frac{\Omega_{r,1}t}{2}) & \cos(\frac{\Omega_{r,1}t}{2})+i\frac{\delta \omega}{\Omega_{r,1}}\sin(\frac{\Omega_{r,1}t}{2}) 
    \end{pmatrix}
    $}
    \label{eq:single_qubit_unitary}
\end{align}
with $\Omega_{r,1} = \sqrt{\delta \omega^2+\Omega ^2}$. 

It is worth noting that $Z$ gates can be applied virtually, i.e. for free, by absorbing them into the phase of the subsequent single-qubit gates \cite{virtual_z_gates}. The only driven single-qubit operation in the stabiliser cycles of this paper is the $Y(\pi/2)$ rotation that prepares an ancilla in, or returns it from, the $x$ basis (a Hadamard up to a virtual $Z$). We assume a gate time of \qty{0.5}{\micro s}, corresponding to $\Omega/2\pi = \qty{0.5}{MHz}$ for a square pulse. In the \textsc{cz} + H gate set, it is applied globally to every qubit, while in the \textsc{cz} + \textsc{cnot} gate set it only acts on the ancilla loops (\cref{sec:2Qgates}). All other single-qubit operations are virtual $Z$ rotations. 

Note that in devices where global pulses control large numbers of qubits, this approach works when the same gate sequences (and thus same virtual $Z$) are to be applied over the entire targeted cohort of qubits. More generally, one can exploit actual phase shifts by properly tuning shuttling path phase acquisition (locally, per path) to `compile in' such gates.

\subsection{Two-qubit gates}\label{appendix:two-qubit}

Two-qubit gates in silicon spin qubits inherently rely on the exchange interaction between neighbouring dots \cite{burkard_2023, meunier_cz, veldhorst_two-qubit_2015, petta_coherent_2005}. Emerging from Pauli antisymmetry and Coulomb repulsion, this interaction is governed by the Heisenberg Hamiltonian:
\begin{align}
    H = J \vec{S}_1\cdot\vec{S}_2,
\end{align}
with $J$ the exchange coupling and $\vec{S}_i =\tfrac{1}{2}\left(\sigma_x, \sigma_y, \sigma_z\right)$. In the basis $\{ \ket{\uparrow\uparrow}, \ket{\uparrow\downarrow}, \ket{\downarrow\uparrow}, \ket{\downarrow\downarrow}\}$, the Hamiltonian is given by,
\begin{align}
H = \frac{J}{2}\begin{pmatrix}
    0 & 0 & 0 & 0 \\
    0 & -1 & 1 & 0 \\
    0 & 1 & -1 & 0 \\
    0 & 0 & 0 & 0
\end{pmatrix},
\end{align}
up to a constant $J/4$ which corresponds to a global phase. 
Time evolution under this Hamiltonian generates a $\text{\textsc{swap}}$ gate at $T_{\text{\textsc{swap}}} = \pi/J$ and an entangling $\sqrt{\text{\textsc{swap}}}$ gate at $T_{\sqrt{\text{\textsc{swap}}}} = \pi/(2J)$.

In realistic devices, distinct local $g$-factors introduce a Zeeman energy gradient across the dots, modifying the Hamiltonian to \cite{meunier_cz, Burkard_cz}:
$$H = \frac{1}{2}\begin{pmatrix} 2E_z & 0 & 0 & 0 \\ 0 & \Delta E_z - J & J & 0 \\ 0 & J & -\Delta E_z - J & 0 \\ 0 & 0 & 0 & -2E_z \end{pmatrix},$$
where $E_z = (\omega_1+\omega_2)/2$ and $\Delta E_z = \omega_1-\omega_2$. This system naturally yields the $\sqrt{\text{\textsc{swap}}}$ gate when $J \gg \Delta E_z$. Furthermore, it supports a \textsc{cz} gate via direct evolution in the adiabatic regime ($\Delta E_z \gg J$) \cite{meunier_cz, Burkard_cz}, or geometrically by setting $J = \Delta E_z/\sqrt{3}$ at $t = \pi/J$ \cite{petit_design_2022, Russ_2018}. In this case, the exchange completes exactly one full oscillation in the odd-parity subspace while the conditional phase reaches $\pi$ (so that the pulse does not need to be adiabatic). More generally we obtain a \textsc{cz} gate for $J = \Delta E_z/\sqrt{4n^2-1}$ (for $t=\pi/J$), with $n$ the number of oscillations in the odd-parity subspace. Adding an external microwave drive in this regime also enables a \textsc{crot} gate \cite{watson_programmable_2018, veldhorst_two-qubit_2015, Zajac_2018, Russ_2018}.

In this paper we consider two types of two-qubit gates: a \textsc{cz} and a \textsc{cnot}. We consider a scenario where only the \textsc{cz} is available and the case where both gates can be used. Our \textsc{cz} is a geometric  gate, where a sudden exchange pulse to $J' = \Delta E_z/\sqrt{3}$ ($J^{'}/2\pi = \qty{2.9}{MHz}$) is applied for $\pi/J' = \qty{173}{ns}$, within a \qty{250}{ns} slot of the schedule. The \textsc{cnot} gate corresponds to a \textsc{crot} at the comparatively large exchange $J = \Delta E_z/2$ ($J/2\pi = \qty{2.5}{MHz}$), in which $J$ is ramped on adiabatically (\qty{0.43}{\micro s}), a shaped resonant $\pi$ pulse (a four-harmonic in-phase/quadrature envelope of \qty{0.60}{\micro s}, peak $\Omega/2\pi \approx \qty{2.3}{MHz}$) is applied at the exchange-shifted frequency of the target spin, and $J$ is ramped off again (\qty{0.42}{\micro s}). The total gate time is \qty{1.45}{\micro s}. The envelope is optimised so that the coherent error of the ideal pulse is below $10^{-4}$ and so that the error produced by exchange and frequency noise is predominantly $Z$-type, about half of it on the control spin (\cref{sec:noiseModels}). The $\sqrt{\text{\textsc{swap}}}$ and the adiabatic \textsc{cz} are not used.

The closed-form expression for the undriven unitary $U(t) = \exp(-iHt)$ (in a frame rotating at $\omega$ for both spins), which generates the \textsc{cz} is
\begin{widetext}
\begin{align}
    U(t) = \begin{pmatrix}
        e^{-i(E_z-\omega) t} & 0 & 0 & 0 \\
        0 & \left(\cos(\tfrac{\Omega_{r,2} t}{2})-i\tfrac{\Delta E_z}{\Omega_{r,2}}\sin(\tfrac{\Omega_{r,2} t}{2})\right)e^{i\frac{Jt}{2}} & -i\tfrac{J}{\Omega_{r,2}}\sin(\tfrac{\Omega_{r,2} t}{2})e^{i\frac{Jt}{2}} & 0 \\
        0 & -i\tfrac{J}{\Omega_{r,2}}\sin(\tfrac{\Omega_{r,2} t}{2})e^{i\frac{Jt}{2}} & \left(\cos(\tfrac{\Omega_{r,2} t}{2})+i\tfrac{\Delta E_z}{\Omega_{r,2}}\sin(\tfrac{\Omega_{r,2} t}{2})\right)e^{i\frac{Jt}{2}}  & 0 \\
        0 & 0 & 0 & e^{i(E_z-\omega) t}
    \end{pmatrix}
    \label{eq:exchange_gate}
\end{align}
\end{widetext}
where $\Omega_{r,2} = \sqrt{J^2+\Delta E_z^2}$. The parameter values used in our numerical simulations are  given in \cref{tab:physical_params} and the noise parameters are given in \cref{tab:ler_noise_set}.

\begin{table}
    \centering
    \small
    \begin{tabular}{ll}
        \toprule
        Parameter & Value used\\
        \midrule
        Zeeman difference $\Delta E_z/2\pi$ & \qty{5}{MHz} \\
        Exchange $J/2\pi$ during \textsc{cnot} & \qty{2.5}{MHz} ($\Delta E_z/J = 2$) \\
        Exchange $J'/2\pi$ during \textsc{cz} & \qty{2.9}{MHz} (=$\Delta E_z/\sqrt{3}$) \\
        \textsc{cz} pulse / slot & \qty{173}{ns} / \qty{250}{ns} \\
        \textsc{cnot} drive pulse (peak $\Omega/2\pi$) & \qty{0.60}{\micro s} ($\approx \qty{2.3}{MHz}$) \\
        \textsc{cnot} exchange ramps & $\approx \,\,$\qtyproduct[product-units=single]{2 x 0.42}{\micro s} \\
        \textsc{cnot} layer & \qty{1.45}{\micro s} \\
        $Y(\pi/2)$ pulse ($\Omega/2\pi$, square) & \qty{0.5}{\micro s} (\qty{0.5}{MHz}) \\
        Readout window & \qty{0.5}{\micro s} \\
        Shuttling edge & \qty{2.5}{\micro m} in \qty{100}{ns} \\
        \bottomrule
    \end{tabular}
    \caption{Control parameters of the gate set used in the logical-error-rate simulations (\cref{sec:noiseModels}). The absolute Zeeman energy $E_z$ enters only through the rotating frame and is not needed; the ratio $\Delta E_z/J$ and the pulse shapes set the gate durations and the Pauli structure of the gate errors, whose magnitudes follow from the noise parameters of \cref{tab:ler_noise_set}.}
    \label{tab:physical_params}
\end{table}

\subsection{Shuttling}

Electron shuttling can be performed in two different ways. The first is the bucket-brigade approach \cite{Yoneda_2021, buonacorsi_simulated_shuttling_2020, ginzel_spin_shuttling_dqd_202, mills_shuttling_2019}, where an electron is transferred between adjacent quantum dots by modulating their relative energy detuning. The second is the conveyor-belt technique \cite{Seidler_2022, xue_qubus_2024, Langrock_2023, kunne_spinbus_2024, desmet2024highfidelitysinglespinshuttlingsilicon, minjun_shuttling_2024, nagai_digital_controlled_2025}, which relies on smoothly translating the confining potential itself to carry the electron along the array. 

There is in effect a third choice, which is fast and precise spin state exchange along a sequence of fixed electrons (rather than physical transport of an electron). This may be relevant in the case of systems built for exchange-only operations, as in for example Ref.~\cite{hrl_digital_2026}.

In this work, we do not specify the detailed mechanism for shuttling but in our LER modelling we assume a performance (speed, fidelity) consistent with a developed form of the conveyor belt approach reported in Ref.~\cite{desmet2024highfidelitysinglespinshuttlingsilicon}.

\subsection{Noise model}\label{sec:noise_models}

The LERs of \cref{sec:LER_results} rest on the noise model summarised in \cref{sec:noiseModels} and \cref{tab:ler_noise_set}. This section describes how the entries of that table follow from the physics of \cref{appendix:single-qubit,appendix:two-qubit}, and what the model leaves out.

As noted in the main paper, for the XZZX code with its dual native two-qubit gates \textsc{cz} and \textsc{cnot}, we made the decision to force the infidelities in these two kinds of gate to be equal. In this way, we can sweep that single infidelity parameter to determine what is needed for $\Lambda=10$ in the LER scaling (thus matching the CSS code study). Moreover the resulting message makes for a clear comparison with the CSS code: we conclude that under the XZZX code the two-qubit gates can be twice as bad and yet obtain the same performance. 

However in a real device the two gate types' infidelity would not be expected to be equal; with the underlying noise processes that we have assumed here, one might expect the \textsc{cz} to be somewhat higher fidelity than \textsc{cnot}. Therefore our noise models are deliberately rather unfavourable for \textsc{cz} and generous for \textsc{cnot}. 

\subsubsection{A note on fidelities}
Every error that we quote for a physical operation (\cref{tab:ler_noise_set,tab:ler_variants,tab:pauli_channels} and the text) is a \emph{Pauli error probability}: the probability that the Pauli-twirled channel of the operation applies a Pauli operator other than the identity. This quantity, also known as the process or entanglement infidelity, is the one that enters a circuit-level simulation, and it is the meaning of $p$ in the uniform depolarising models of the error-correction literature. Experiments, by contrast, may report the \emph{average gate fidelity} $F_\text{avg}$ obtained from randomised benchmarking. The two are related by $1 - F_\text{avg} = \tfrac{D}{D+1}\,p$, where $D = 2^n$ is the dimension of the $n$ qubits acted upon~\cite{nielsen_simple_2002}, so that the Pauli error probability is $3/2$ times the average infidelity for a single-qubit operation and $5/4$ times that for a two-qubit gate. 

This leads to slight adjustments between our numbers and those which would be seen in a randomised benchmarking experiment on the same device. Our two-qubit errors of \expo{1.5}{-3} and \expo{3}{-3} thus correspond to average gate fidelities of $99.88\%$ and $99.76\%$, while a reported two-qubit gate fidelity of $99.5\%$ corresponds to a Pauli error probability of about \expo{6}{-3}. The same conversion is applied below to the shuttling fidelity of Ref.~\cite{desmet2024highfidelitysinglespinshuttlingsilicon}. For readout, the error we quote is the probability that the outcome is flipped, taken to be the same for both outcomes; a flip probability of $10^{-3}$ is an assignment fidelity of $99.9\%$ and a visibility of $99.8\%$.

\subsubsection{Noise processes}
In this work, we consider three classes of noise process. Charge noise in silicon has an approximately $1/f$ spectrum ~\cite{kepa_2023, elsayed_low_2024, yoneda_noise_correlation_2023} and we split its effect at the gate duration. Its low-frequency component enters the first two below as quasi-static offsets, while its high-frequency part enters the third as within-pulse noise.

First, \emph{quasi-static frequency noise} arising from slow charge noise (and residual nuclear spins) which offsets the Zeeman energy of every spin by a Gaussian random variable $\delta \omega$ with standard deviation $\sigma_\omega = \sqrt{2}/T_2^{*}$ with $T_2^{*} = \qty{30}{\micro s}$ \cite{steinacker_industry-compatible_2025}. This noise process dephases a spin when it is idling and detunes it during pulses.

Second, \emph{quasi-static exchange noise} coming from slow charge noise on the gates setting the exchange modifies the exchange coupling $J$ by a Gaussian random variable $\delta J$ with $\sigma_J/J = 2.4\%$. This is consistent with the quality factor $Q \approx 10$ of exchange oscillations measured in a natural-silicon MOS device~\cite{jacob_cascade_2026} which gives $\sigma_J/J = 2.2 \%$ through $\sigma_J/J = \sqrt{2}/(2\pi Q)$ for a Gaussian decay. Note that there the exchange is controlled using the detuning and as the experiment is performed in natural Silicon it includes hyperfine noise. Our choice of $\sigma_J/J$ is thus conservative as $Q \approx 50$ yielding $\sigma_J/J \approx 0.5\%$ has been measured in Si/SiGe~\cite{weinstein_universal_2023} when operating at symmetric point in purified silicon. 

Third, two other components can cause issues during a pulse. \emph{Fast exchange noise} coming from the high-frequency part of the charge noise spectrum leads to an error that partly averages out over the pulse (motional narrowing), and thus produces an incoherent (mostly $ZZ$-type) error rather than a coherent over-rotation. \emph{Pulse-area noise} is a shot-to-shot variation of the area $A = \int J\,dt$ of the sudden \textsc{cz} pulse, static within a pulse, which we attribute to distortion of the fast edges of the barrier pulse and quote as a relative rms error $\sigma_A/A$. It adds $0.93\,(\sigma_A/A)^2$ to the \textsc{cz} error. It is an error of the exchange integral at fixed pulse length, and is kept distinct from a drift of the exchange amplitude, which is already described by $\sigma_J$. Unlike the other parameters, the strengths of these two components are not taken from experiment. They are the only parameters that differ between the two noise sets of \cref{tab:ler_noise_set}, and we choose them so that the two-qubit gates in these two cases have a certain error rate. In the \textsc{cz} + H set, $\sigma_A/A = 2.2\%$, which contributes \expo{4.5}{-4}, and the within-pulse noise contributes \expo{4.7}{-4} to the total \textsc{cz} error of \expo{1.5}{-3}. In the \textsc{cz} + \textsc{cnot} set, the within-pulse noise is five times weaker, so that it contributes only \expo{4.7}{-4} to the eight-times-longer \textsc{cnot}; its share of the \textsc{cz} error falls to \expo{0.9}{-4}, and a larger pulse-area error, $\sigma_A/A = 5.0\%$, contributes \expo{2.3}{-3} and raises the \textsc{cz} error to the total of \expo{3.0}{-3} (matching the \textsc{cnot} error in the XZZX scenario).

\subsubsection{Gate error channels} 

In order to use the tool Stim~\cite{gidney2021stim}, which allows for LER estimation with codes of significant size, it is necessary to represent each gate noise process as a probabilistic Pauli channel (but see \cref{subsect:coherentNoise} for an analysis retaining coherent noise via exact simulation). As noted in the main paper, we adjust the two-qubit gate noise spectrum that arises directly from the underlying physical assumptions so as to `force' certain error rates that we are interested in, namely \expo{1.5}{-3} for the \textsc{cz} in the CSS context and \expo{3}{-3} for both \textsc{cz} and \textsc{cnot} in the XZZX approach. Where we make adjustments we generally favour the Z-type channels. We aim to highlight the role of two-qubit errors in the two approaches and find the limits of bias-adapted methods, while keeping other noise rates (single-qubit, shuttling, measurement) static.

For the quasi-static offsets, we compute the unitary $U(\delta\omega_1,\delta\omega_2,\delta J)$ of each gate from the Hamiltonians of \cref{appendix:single-qubit,appendix:two-qubit} with the pulses of \cref{tab:physical_params}. For the \textsc{cnot} this unitary covers the \qty{0.60}{\micro s} drive window, with the exchange ramps treated as ideal adiabatic maps between the bare and the exchange-dressed states; the ramps enter separately, as described below. To first order in the offsets, the error unitary $E = U_\text{target}^\dagger U$ (which should be the identity in the absence of noise) is
\begin{equation}
E \approx \mathds{1} - i\sum_P \left(\delta\omega_1\, g_{\omega_1,P} + \delta\omega_2\, g_{\omega_2,P} + \delta J\, g_{J,P}\right) P,
\end{equation}
where $g_{x,P} = (i/d)\,\mathrm{Tr}[P\,\partial E/\partial x]$, evaluated without noise, is the sensitivity of the gate to the offset $x$ in Pauli component $P$, and $d$ is the Hilbert-space dimension.
Pauli-twirling this error and averaging over independent, zero-mean Gaussian offsets gives a Pauli channel with probabilities
\begin{equation}
p_P = \sigma_\omega^2\left(|g_{\omega_1,P}|^2 + |g_{\omega_2,P}|^2\right) + \sigma_J^2\,|g_{J,P}|^2 .
\end{equation}
The two fast components are added to these channels directly, as $Z$-type errors ($ZZ$, $ZI$, $IZ$) in the proportions that quasi-static exchange noise gives for the same gate, since the main effect of the exchange is a phase. This is a simplification for both: pulse-area noise is static within a pulse and would carry the full channel of a quasi-static $\delta J$, and the composition of within-pulse noise depends on its spectrum. The terms left out are quantified below; the two fast components are the free parameters we use to bring each gate to its target error, and we place them on $Z$-type Paulis to enhance the noise bias. The gate errors quoted in the main text are the total non-identity probabilities $\sum_{P\neq\mathds{1}} p_P$, i.e.\ process infidelities.

As we twirl each gate separately, the quasi-static offsets are independent from one gate to the next, and their coherent buildup is neglected. (We consider the cumulative effect of coherent noise, and mitigations, in \cref{subsect:coherentNoise}). A coarser-grained alternative, left for future work, would simulate a full stabiliser extraction (four data qubits and an ancilla in the bulk) exactly, so that the noise builds up coherently over the extraction, and only then convert it into a Pauli channel. Since the extraction includes the ancilla readout, the result is a set of correlated data-Pauli and outcome-flip errors, which Stim represents as hyperedges and which the Tier-2 decoder of \cref{sec:decoder_LER} handles natively.

\paragraph*{\textsc{cz} gate.} Here, exchange noise has two consequences. First, the conditional phase is set by $\int J\,\mathrm{d}t$, so any error in $J$ directly yields a $ZZ$ error. Second, the gate relies on the spins completing exactly one precession cycle in the odd-parity subspace (\cref{eq:exchange_gate}). A deviation in $J$ thus leaves this cycle incomplete, adding $ZI$, $IZ$ and smaller $XX$, $YY$ errors. For quasi-static exchange noise, the resulting channel is two-thirds $ZZ$, one eighth each $ZI$ and $IZ$, and one twenty-fourth each $XX$ and $YY$. Pulse-area noise, which is static within a single pulse, gives the same channel. Quasi-static frequency noise contributes little over the \qty{173}{ns} pulse (about \expo{1.5}{-5} per spin). In our simulations, pulse-area and within-pulse noise are both added as $Z$-type errors, split between $ZZ$, $ZI$ and $IZ$ in the proportions above (\cref{tab:pauli_channels}). This is a slight simplification: pulse-area noise would also carry an $XX$, $YY$ share of one twelfth, and within-pulse noise, which varies during the precession cycle, would produce $XX$, $YY$, $XY$ and $YX$ terms. Together these omitted terms amount to about \expo{2.5}{-4} of the gate error in both sets. In the simulations this weight is carried as $Z$-type error instead, enhancing the noise bias while leaving the gate totals unchanged. This is a slight benefit to the XZZX code, while in the CSS cycle the Hadamard layers already mix $Z$ and $X$. A jitter of the pulse length at fixed $J$ would give a different channel again (one third $ZZ$, two thirds $XX$ and $YY$) and is not what is modelled. Note that operating at the symmetric point~\cite{Reed2016reduced} reduces $\sigma_J/J$, but not the sensitivity of the gate to a given $\delta J$.

\paragraph*{\textsc{cnot} gate.} Several noise sources contribute to the \textsc{cnot} error. Frequency noise on the control spin leaves a phase error on it, i.e.\ a $Z$ on the ancilla. Frequency noise on the target spin and exchange noise both detune the driven transition, slightly mis-rotating the target ($X$ or $Y$ on the data) and adding $Z$ and $ZZ$ phases. The adiabatic exchange ramps (\qty{0.85}{\micro s} in total) add a dephasing of $\tfrac12(t_\text{ramp}/T_2^*)^2$ on each spin. 
The within-pulse exchange noise is set so that the \textsc{cnot} reaches its target error; it contributes \expo{4.7}{-4} and is treated as $Z$-type; this is a choice which supports the noise bias. Fast noise does not commute with the drive, and the exchange operator also contains a flip-flop term, so part of this weight would in practice fall on $X$ or $Y$ of either spin, in a share that depends on the spectrum. The drive envelope is optimised to keep the $X$/$Y$ error on the data small. Pulse-area noise, in contrast, is attributed to the fast edges of the sudden \textsc{cz} pulse, and the \textsc{cnot}, whose exchange ramps are slow, is assumed to be largely free of it: the level that costs the \textsc{cz} \expo{2.3}{-3} is charged to the \textsc{cnot} at a nominal \expo{7}{-5}. This exemption is an assumption of the model, not a result.

In total, the \textsc{cnot} error is \expo{3.1}{-3}: \expo{1.6}{-3} of $Z$ on the ancilla, \expo{1.0}{-3} of $Z$-type error on the data and \expo{5}{-4} of $X$ or $Y$ on the data. By source, \expo{1.5}{-3} comes from quasi-static exchange noise, \expo{8}{-4} from the ramps, \expo{5}{-4} from within-pulse exchange noise, \expo{2}{-4} from quasi-static frequency noise and \expo{7}{-5} from pulse-area noise.

The \textsc{cnot} channel above is built from separate contributions, and is therefore not the first-order channel of the full gate layer: its sensitivities to the quasi-static offsets are evaluated over the \qty{0.60}{\micro s} drive window only, and the ramps add their single-spin dephasing as a probability. In practice a quasi-static offset persists through the ramp up, the drive and the ramp down, so that its contributions from the three stages add in amplitude. Evaluated over the whole \qty{1.45}{\micro s} layer at the baseline $T_2^* = \qty{30}{\micro s}$ and $\sigma_J/J = 2.4\%$, the \textsc{cnot} error would be \expo{5.5}{-3} instead of \expo{3.1}{-3}, with the same $X$ or $Y$ error on the data and about twice the $Z$-type error. The channel of \cref{tab:pauli_channels} therefore describes a \textsc{cnot} tuned beyond our baseline parameters: on the whole-layer evaluation it corresponds to quasi-static noise during the gate at 0.7 times the baseline amplitude ($\sigma_J/J \approx 1.7\%$ and $T_2^* \approx \qty{42}{\micro s}$), where the composition is close to the simulated one but with less $X$ or $Y$ error on the data. Idling errors are simulated at $T_2^* = \qty{30}{\micro s}$ throughout.

As a result, the two gates of the \textsc{cz} + \textsc{cnot} set are tuned to different degrees relative to the baseline parameters. The \textsc{cz} is degraded to $0.3\%$ infidelity by a $5\%$ pulse-area error, from which the \textsc{cnot} is assumed to be exempt, while the \textsc{cnot} only reaches $0.3\%$ if the exchange and frequency noise lie below their baseline values. This set should therefore be read as a specification, in which both gates have $0.3\%$ infidelity with the Pauli compositions of \cref{tab:pauli_channels}, rather than as the performance of a device with a single set of parameters. The \textsc{cz} + H set, which contains no \textsc{cnot}, is unaffected. The complete Pauli channels used in our simulations are listed in \cref{tab:pauli_channels}.

\begin{table}
    \centering
    \small
    \begin{tabular}{lcrr}
        \toprule
        Operation & Pauli & CSS code & XZZX code \\
        \midrule
        \textsc{cz} & $ZZ$ & \expo{1.03}{-3} & \expo{2.12}{-3} \\
            & $ZI$ & \expo{2.10}{-4} & \expo{4.19}{-4} \\
            & $IZ$ & \expo{2.10}{-4} & \expo{4.19}{-4} \\
            & $XX$ & \expo{2.4}{-5} & \expo{2.4}{-5} \\
            & $YY$ & \expo{2.4}{-5} & \expo{2.4}{-5} \\
            & total & \expo{1.50}{-3} & \expo{3.00}{-3} \\
        \midrule
        \textsc{cnot} & $IZ$ & -- & \expo{1.60}{-3} \\
            & $ZI$ & -- & \expo{6.78}{-4} \\
            & $YI$ & -- & \expo{3.26}{-4} \\
            & $ZZ$ & -- & \expo{2.79}{-4} \\
            & $YZ$ & -- & \expo{1.72}{-4} \\
            & $XI$ & -- & \expo{1.3}{-5} \\
            & $XZ$ & -- & \expo{1.4}{-6} \\
            & total & -- & \expo{3.07}{-3} \\
        \midrule
        $Y(\pi/2)$ pulse & $X$ & \expo{2.5}{-4} & \expo{2.5}{-4} \\
            & $Z$ & \expo{2.5}{-4} & \expo{2.5}{-4} \\
        \midrule
        Shuttling, per edge & $Z$ & \expo{3}{-4} & \expo{3}{-4} \\
        \midrule
        Idling for $t$ & $Z$ & $\tfrac12 (t/T_2^*)^2$ & $\tfrac12 (t/T_2^*)^2$ \\
        \midrule
        Readout & outcome flip & $10^{-3}$ & $10^{-3}$ \\
        \bottomrule
    \end{tabular}
    \caption{Pauli error channels of every operation in the simulations of \cref{sec:LER_results}, for the two noise sets of \cref{tab:ler_noise_set}. Each entry is the probability that the listed Pauli is applied after the ideal operation. For the two-qubit gates the first letter acts on the data spin and the second on the ancilla; in the \textsc{cnot} the ancilla is the control and the data spin the target. Two-qubit Paulis that are not listed are not included in the simulations: they vanish at first order for the quasi-static offsets, and the smaller terms that the fast components would add are discussed in the text. In particular the \textsc{cnot} is given no $X$ or $Y$ on its control. The \textsc{cnot} channel is built from drive-window sensitivities and describes a gate tuned beyond the baseline parameters (see text). The $Y(\pi/2)$ pulse acts on every spin in the CSS code and on the ancilla spins only in the XZZX code. The readout error is a classical flip of the recorded outcome. When we consider a variant of the XZZX approach with higher shuttling error or lower 2Q error, these variants are scaled linearly with the same relative Pauli probabilities as shown in the table.}
    \label{tab:pauli_channels}
\end{table}

\paragraph*{Single-qubit gate.} The $Y(\pi/2)$ pulse lasts \qty{0.5}{\micro s}. Quasi-static frequency noise detunes it from resonance, which at $T_2^* = \qty{30}{\micro s}$ gives an error of \expo{1.1}{-4}, split equally between $X$ and $Z$. Frequency noise of any spectrum produces this equal split: over the quarter turn of the pulse, a $Z$ error is progressively rotated into an $X$ error, and spends equal weight on each. We conservatively set the total error to \expo{5}{-4}, with the same split, to allow for other control imperfections; this is several times the error of the best single-qubit gates reported~\cite{wu_five_nines_2025} (note that this paper shows that multiple qubits can be driven with mutually high fidelity, but does observe a drop-off with qubit number). Amplitude errors of the drive, which would produce $Y$ errors, are not modelled separately.

\paragraph*{Shuttling.} We model shuttling as follows: each time a spin is moved along one \qty{2.5}{\micro m} edge of its loop, which takes \qty{100}{ns}, it suffers an independent $Z$ error with probability $p_\text{sh} = \expo{3}{-4}$. For comparison, De Smet et al.~\cite{desmet2024highfidelitysinglespinshuttlingsilicon} report an average fidelity of 99.54\%, measured by interleaved randomised benchmarking, over an effective distance of \qty{10}{\micro m}. This distance was accumulated in 24 round trips along a track of about \qty{0.2}{\micro m}. If we convert this fidelity to a dephasing probability and assume that it grows linearly with distance, we obtain about \expo{1.7}{-3} per edge, roughly six times our value. The linear scaling is itself an assumption, since a longer track would also bring new disorder. In a real device, the phase acquired while shuttling depends on the sites visited and drifts only slowly, so that it adds up coherently over successive edges. As shown explicitly for the CSS cycle in \cref{app:FurtherLER}, however, the stabiliser measurements break this coherence after at most one full syndrome extraction cycle. Provided that the phases of the different sites are independent and have zero mean, what remains is a Pauli error with the same mean rate as in our model, but distributed unevenly across qubits. We do not simulate this uneven distribution.

\paragraph*{Idling.} A spin that waits for a time $t$ between two of its operations, while other spins are gated, measured or shuttled, suffers the dephasing caused by quasi-static frequency noise~\cite{burkard_2023, yoneda2018quantum, muhonen2014storing}:
\begin{equation}
    p_\text{idle} = \frac{1}{2} \left(1 - \mathrm{e}^{-\left(t/T_2^*\right)^2}\right) \approx \frac{1}{2}\left(\frac{t}{T_2^*}\right)^2.
\end{equation}
We charge this error separately for each uninterrupted wait, which ends with the spin's next shuttle or gate; these operations carry their own errors. Treating successive waits as independent is, however, an approximation. The frequency offset of a spin can persist from one wait to the next, so that its dephasing keeps adding up until the spin undergoes an operation that does not commute with $Z$, such as a $Y(\pi/2)$ pulse or a \textsc{cnot} in which it is the target, or until it is read out. One example is a bulk data qubit of the XZZX cycle between the last \textsc{cnot} of one round and the first of the next. It waits through an ancilla pulse, the readout and a second ancilla pulse, each lasting \qty{0.5}{\micro s}, separated by its two return shuttles. We charge it \expo{4.2}{-4} per round for these three waits. If its frequency offset persisted through the shuttles, the error would instead be \expo{1.6}{-3} over the full \qty{1.7}{\micro s}, or \expo{1.25}{-3} counting the waits alone. Because the error grows as $t^2$, long waits are the most costly, the pipelining of the loop cycle shortens these (\cref{fig:loop_cycle}).

\paragraph*{Readout and preparation} Each ancilla readout takes \qty{0.5}{\micro s} and returns the wrong outcome with probability $p_\text{meas} = 10^{-3}$, leaving the ancilla in the measured state. This value remains a target beyond what has been demonstrated, although by less than a factor of ten in infidelity at this speed. Using a parity readout based on Pauli spin blockade, Takeda et al.~\cite{takeda_rapid_2024} estimate a measurement infidelity below $0.1\%$ for an integration time of \qty{2}{\micro s} and below $1\%$ for \qty{0.5}{\micro s}, and they measure a combined state-preparation-and-measurement fidelity of $99.8\%$ with \qty{3}{\micro s} of integration. Our value asks for the infidelity they reach in \qty{2}{\micro s} to be reached in a quarter of that time. No separate preparation or reset error is charged, because the ancilla is not reset: the $Z$ eigenstate left by its readout is turned into $\ket{\pm}$ by the following $Y(\pi/2)$ pulse, so that any preparation error is already part of the pulse error. A spin that flips during or after a correctly recorded readout, for example through relaxation, would act as a preparation error in the next round; we do not charge this error. Data qubits are prepared ideally at the start of a memory experiment, since a preparation error there is equivalent to an error in the first round.

\paragraph*{What is not modelled.} (i) Every channel is the same at every location and is drawn independently for every operation. In a real device, however, the frequency and exchange offsets are set by the local environment and drift only slowly, so that the noise varies from site to site and persists over many rounds. A given gate site thus has a lasting error, and the phase that a spin collects along its route repeats from round to round. \Cref{app:FurtherLER} shows that the stabiliser measurements and the $Y(\pi/2)$ pulses limit the coherent buildup of these phases~\cite{Bravyi_2018}, leaving error rates that are uneven across qubits. \Cref{subsect:coherentNoise} assesses the Pauli-twirled treatment on small codes, and where single-qubit control is local, randomised Pauli twirling~\cite{Cai_2019} can twirl these errors further. Noise correlated between neighbouring spins~\cite{yoneda_noise_correlation_2023, rojas_charge_noise_2026}, or between the layers of a stack, which visit the same shuttling sites, is also not included. (ii) We neglect crosstalk of the drive and of the exchange pulses on spectator spins, leakage, relaxation ($T_1$), and valley or orbital excitation during shuttling. (iii) In the \textsc{cz} + H set, the $Y(\pi/2)$ pulse is global. This assumes that every spin is on resonance with the pulse up to the quasi-static offset $\delta\omega$, which requires either the spins to share a calibrated frequency where the pulse is applied, or a multi-tone or robust pulse. In the \textsc{cz} + \textsc{cnot} set, the pulse must address the ancilla loops but not the data loops. We assume this without specifying the mechanism, which could for instance be a static frequency offset between the two species, set by superconducting wires.

\section{Further details of logical error rate models} \label{app:FurtherLER}

This section provides a more detailed account of the gate sequences and assumptions used for our modelled stabiliser sequences.

\subsection{Gate sequences and shuttle patterns}
\label{subsect:LERsgateSeq}
For the CSS code, in the first half of the round the $Z$-type ancillas visit their four corners in the order NE, SE, SW, NW, performing a \textsc{cz} with a data qubit at each, while each data qubit moves one or two edges along its own loop to meet it; a global $Y(\pi/2)$ then acts on every qubit; the $X$-type ancillas extract their checks by the same circuit in the order SE, SW, NW, NE; and a second global pulse returns the data to the original frame. Each ancilla is read out in the $Z$ basis at a fixed station halfway along one edge of its loop, and is not reset: the global pulse that follows turns the post-measurement eigenstate into $\ket{\pm}$, so the readout also prepares the ancilla for its next extraction, and each detector compares an outcome with the same ancilla's outcome two rounds earlier (without a reset, successive outcomes differ by the stabiliser value itself).

For the XZZX code we use the same fundamental loop arrangement and cyclic motion. Now, every ancilla visits its four corners in one of two hook-safe orders, NE, SE, NW, SW or NE, NW, SE, SW according to its plaquette class, so that the first and last slots are \textsc{cnot} layers on the $X$ legs and the middle two are \textsc{cz} layers on the $Z$ legs, each slot again a single global pulse type; a data qubit is gated in every slot, walks one, two and one edges between its gates, and returns two edges around the ancilla readout, one and a half edges before it and half an edge after. The ancilla is pulsed into $\ket{\pm}$ before its gates and pulsed again before its $Z$ readout, and these pulses act on the ancilla loops only: applied to the data as well, they move the data's $Z$-type errors into the sector of the code that has only the bare distance, and $\Lambda$ halves. Every loop runs the same shuttling cycle, those at the boundary of the patch included, a boundary qubit skipping the gate for which it has no partner; and the data are charged their idling error through the ancilla pulses and the readout, during which they are not gated. The round is not pipelined, since an ancilla must be pulsed between its readout and its first gate, and lasts \qty{5.50}{\micro s}, of which the two \textsc{cnot} slots are \qty{2.9}{\micro s}.

\subsection{Logical error rate sensitivity to noise types}
\label{subsect:LERsensitivity}
Three features of the noise explain why two-qubit gates below 99.9\% fidelity suffice; the sensitivities that support them, measured at $d = 5$ and 7, are collected in \cref{tab:ler_sensitivities}. First, the error of both exchange gates is overwhelmingly $Z$-type, and where that $Z$ error sits decides its cost. In the XZZX scheme about half of the \textsc{cnot} error is a $Z$ on the ancilla, which acts like a measurement error and is cheap: removing it altogether leaves $\Lambda$ unchanged within errors, whereas the same weight placed on the data qubit lowers $\Lambda$ to about 7.6. The scheme tolerates a $0.3\%$ \textsc{cnot} for this reason, and the measurement-like part of that error is also why it does not pull ahead of the \textsc{cz} + H scheme despite preserving the bias. The $X$ or $Y$ error that the \textsc{cnot} leaves on the data, \expo{5}{-4}, is the next lever: $\Lambda = 10$ requires it to stay near or below this value. Second, in the \textsc{cz} + H scheme the Hadamard layers churn the $Z$ bias into both types, and the scheme pays for that with a hard single-qubit requirement: doubling the $Y(\pi/2)$ error to $10^{-3}$ lowers $\Lambda$ to about 7. Third, the \textsc{cz} error is a strong lever of both schemes; the XZZX scheme can afford the larger value because its data receive no single-qubit pulse. What the XZZX scheme cannot afford is a \textsc{cz} error of this size from exchange noise of a different spectrum: white or quasi-static exchange noise strong enough to give a \expo{3.0}{-3} \textsc{cz} raises the error of the eight-times-longer \textsc{cnot} to 1--1.5\% and lowers $\Lambda$ to 3--4 (last two rows of the table). This is why the second set of \cref{tab:ler_noise_set} attributes its \textsc{cz} error to a pulse-area error, which is assumed not to reach the \textsc{cnot}.

\begin{table}
    \centering
    \small
    \setlength{\tabcolsep}{4pt}
    \begin{tabular}{lccc}
        \toprule
        Change to the noise set & \multicolumn{2}{c}{LER / base} & $\Lambda$ \\
        & $d = 5$ & $d = 7$ & ($d = 5 \to 7$) \\
        \midrule
        \multicolumn{4}{l}{\emph{CSS code, \textsc{cz} + H (both memories pooled)}} \\
        None (base case) & 1 & 1 & $9.1 \pm 0.5$ \\
        $Y(\pi/2)$ error $10^{-3}$ & 1.5 & 1.9 & $7.3 \pm 0.4$ \\
        $Y(\pi/2)$ ideal & 0.63 & 0.51 & $11.4 \pm 0.6$ \\
        \textsc{cz} at \expo{2.0}{-3} & 1.6 & 1.8 & $8.1 \pm 0.4$ \\
        \midrule
        \multicolumn{4}{l}{\emph{XZZX code, \textsc{cz} + \textsc{cnot} ($Z$ memory)}} \\
        None (base case) & 1 & 1 & $10.3 \pm 0.5$ \\
        \textsc{cnot} data $X$/$Y$ doubled & 1.2 & 1.5 & $8.1 \pm 0.7$ \\
        \textsc{cnot} data $X$/$Y$ halved & 0.82 & 0.75 & $11.3 \pm 0.9$ \\
        \textsc{cnot} ancilla $Z$ removed & 0.82 & 0.78 & $10.8 \pm 0.9$ \\
        \textsc{cnot} ancilla $Z$ moved to data & 1.8 & 2.4 & $7.6 \pm 0.6$ \\
        \textsc{cz} at \expo{1.5}{-3} & 0.68 & 0.58 & $12.1 \pm 1.0$ \\
        \textsc{cz} at \expo{4.0}{-3} & 1.2 & 1.4 & $9.0 \pm 0.7$ \\
        \textsc{cz} from white exchange noise & 5.9 & 19 & $3.2 \pm 0.3$ \\
        \textsc{cz} from $\sigma_J/J = 5.5\%$ & 8.6 & 22 & $4.1 \pm 0.3$ \\
        \bottomrule
    \end{tabular}
    \caption{Sensitivity of the logical error rate to individual noise components, on the loop cycles of \cref{fig:circuitsAppendix} with the switching decoder. Each row changes one component of the noise set of \cref{tab:ler_noise_set} and gives the logical error rate relative to the base case at $d = 5$ and 7, and $\Lambda$ for that step. The \textsc{cz} error is varied through its pulse-area error, at fixed Pauli composition. In the \textsc{cnot} rows the gate total stays at \expo{3.1}{-3}, except where the ancilla $Z$ is removed (\expo{1.5}{-3}). In the last two rows the \textsc{cz} error remains \expo{3.0}{-3} but is produced by exchange noise that also reaches the \textsc{cnot}, whose error rises to \expo{1.5}{-2} and \expo{1.0}{-2} respectively. Uncertainties are $1\sigma$, from at least 300 logical failures per point.}
    \label{tab:ler_sensitivities}
\end{table}

{\bf Further notes for \cref{fig:ler_switching}}: For the XZZX code, while the $X$-type memory LER is lower than the $Z$-type for the sampled point, its suppression rate is slightly weaker: $\Lambda = 9.4 \pm 0.2$ against $10.5 \pm 0.2$ for the $Z$ memory. Meanwhile for the CSS code the two memories were found to give the same $\Lambda$ ($10.2 \pm 0.4$ for $X$ over $d = 5$--9). Both options suppress the logical error by a constant factor per distance step over the whole range: weighted log-linear fits give $\Lambda = 10.2 \pm 0.3$ for CSS and $\Lambda = 10.5 \pm 0.2$ for the XZZX code, and both extrapolate to $10^{-13}$ per experiment at $d \approx 23$.
Tier 1 alone gives $\Lambda = 6.6 \pm 0.4$ and $5.8 \pm 0.2$. Points are Monte-Carlo estimates from 200--970 logical failures each (18--1070 for Tier 1 alone); their $\pm 1\sigma$ statistical uncertainty is smaller than the markers. Lines are weighted log-linear fits with $1\sigma$ bands, the switching-decoder ones extrapolated to their $10^{-13}$ crossing (open circles).

\begin{figure*}[t]
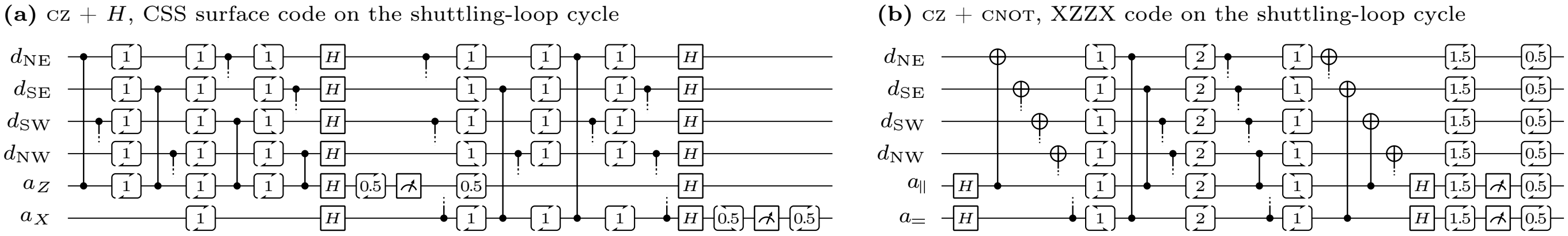

  \centering
   \input{figures/lps-symbols.tex}
  \lpsFit{figures/circuit_css.tikz,figures/circuit_xzzx.tikz}
  \begin{tabular}[t]{@{}l@{}}
    {\scriptsize\textbf{(a)} \textsc{cz} + $H$, CSS surface code on the shuttling-loop cycle}\\[1ex]
    \input{figures/circuit_css.tikz}
  \end{tabular}\hfill
  \begin{tabular}[t]{@{}l@{}}
    {\scriptsize\textbf{(b)} \textsc{cz} + \textsc{cnot}, XZZX code on the shuttling-loop cycle}\\[1ex]
    \input{figures/circuit_xzzx.tikz}
  \end{tabular}
    \caption{This is the same figure presented in the main text as \cref{fig:circuitsMain}. (a) \textsc{cz} + H on the CSS code, one round of the shuttling-loop cycle shown in its entirety for $d=3$ in \cref{fig:loop_cycle}. The $Z$-type ancilla $a_Z$, already in $\ket{\pm}$ from the previous round's readout and global pulse, is coupled to its four data qubits by \textsc{cz}s at the corners NE, SE, SW, NW of its loop, moving one edge between gates; the global $Y(\pi/2)$ (drawn as $H$) then acts on every qubit; $a_Z$ moves half an edge to its readout station and is measured in $Z$, which also prepares it for the next round. The neighbouring $X$-type ancilla $a_X$, prepared by that same pulse, extracts its check at the corners SE, SW, NW, NE, of which the two shared with the drawn plaquette are shown (the corners here are labelled relative to the $X$-type ancilla, so labels do not match those in the circuit, which are relative to the $Z$-plaquette); a second global pulse restores the frame, and $a_X$ is read out in the same way. A two-qubit gate drawn without a partner \lpsFadeH{} means the other qubit is not part of the shown set. Arrow boxes \lpsShuttleCW{k} indicate a shuttling operation by $k$ edges in the arrow direction; a bulk data qubit moves six edges per round. (b) \textsc{cz} + \textsc{cnot} on the XZZX code, one round on the same loops: every ancilla extracts its check in a single pass, so all plaquettes are active in the same four slots. Each ancilla $a_{\lpsCols}$ / $a_{\lpsRows}$, pulsed into $\ket{\pm}$ from its previous $Z$ readout, is coupled by a \textsc{cnot} (ancilla control) on its NE and SW legs and by a \textsc{cz} on SE and NW, in the order NE, SE, NW, SW for the plaquette class $a_{\lpsCols}$, and NE, NW, SE, SW for the class $a_{\lpsRows}$ (relative to the plaquette of $a_{\lpsRows}$); a second pulse on the ancilla loops only precedes its $Z$ readout at the station. Every data qubit takes part in a gate in every slot, one with each of its four plaquettes: those with plaquettes that are not drawn are shown as one end of the gate \lpsFadeH{} but without its partner. Both the data and ancilla qubits move a total of six edges per round. Every loop, including those at the patch boundary, runs this same cycle; a boundary qubit skips the gate for which it has no partner.}
    \label{fig:circuitsAppendix}
\end{figure*}

\begin{figure*}
    \centering
    \input{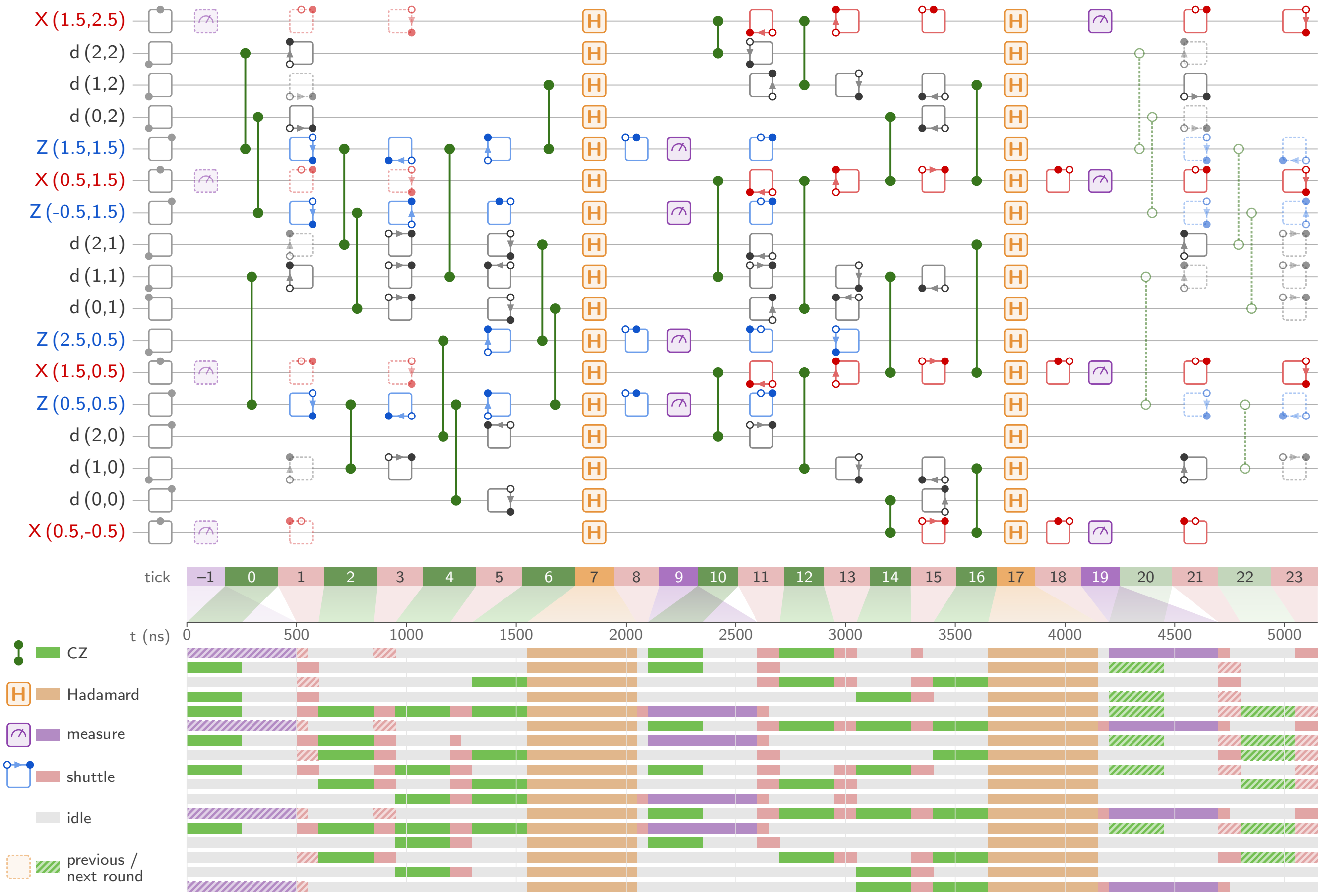}
    \caption{The shuttling-loop cycle of the \textsc{cz} + $H$ set at $d = 3$, drawn against wall-clock time using the durations in \cref{tab:ler_noise_set} (slots of \qty{250}{ns} for the \textsc{cz}, \qty{500}{ns} for the global pulse and for the readout, and \qty{100}{ns} per edge). One round is shown; overlapping operations from the previous and following rounds are drawn pale and dashed. One lane per qubit: $Z$ ancillas (blue), $X$ ancillas (red) and data (grey). A square with an empty and a filled dot marks a shuttle operation from the empty to the filled position, and a green bar joins the two participants of a \textsc{cz}. The top panel shows the sequence of operations as in a circuit diagram; the bottom panel depicts the exact timing of each operation, colour-coded. The order of qubits in the timing diagram is the same as in the top panel. The steady-state period is \qty{4.2}{\micro s}. (The simulated circuits delay the \textsc{cz} of slot 2 by a further \qty{50}{ns}, until the $X$ ancillas have completed their return; this changes the error per round by 0.2\%.)}
    \label{fig:loop_cycle}
\end{figure*}

\subsection{Limited impact of coherent noise}
\label{subsect:coherentNoise}

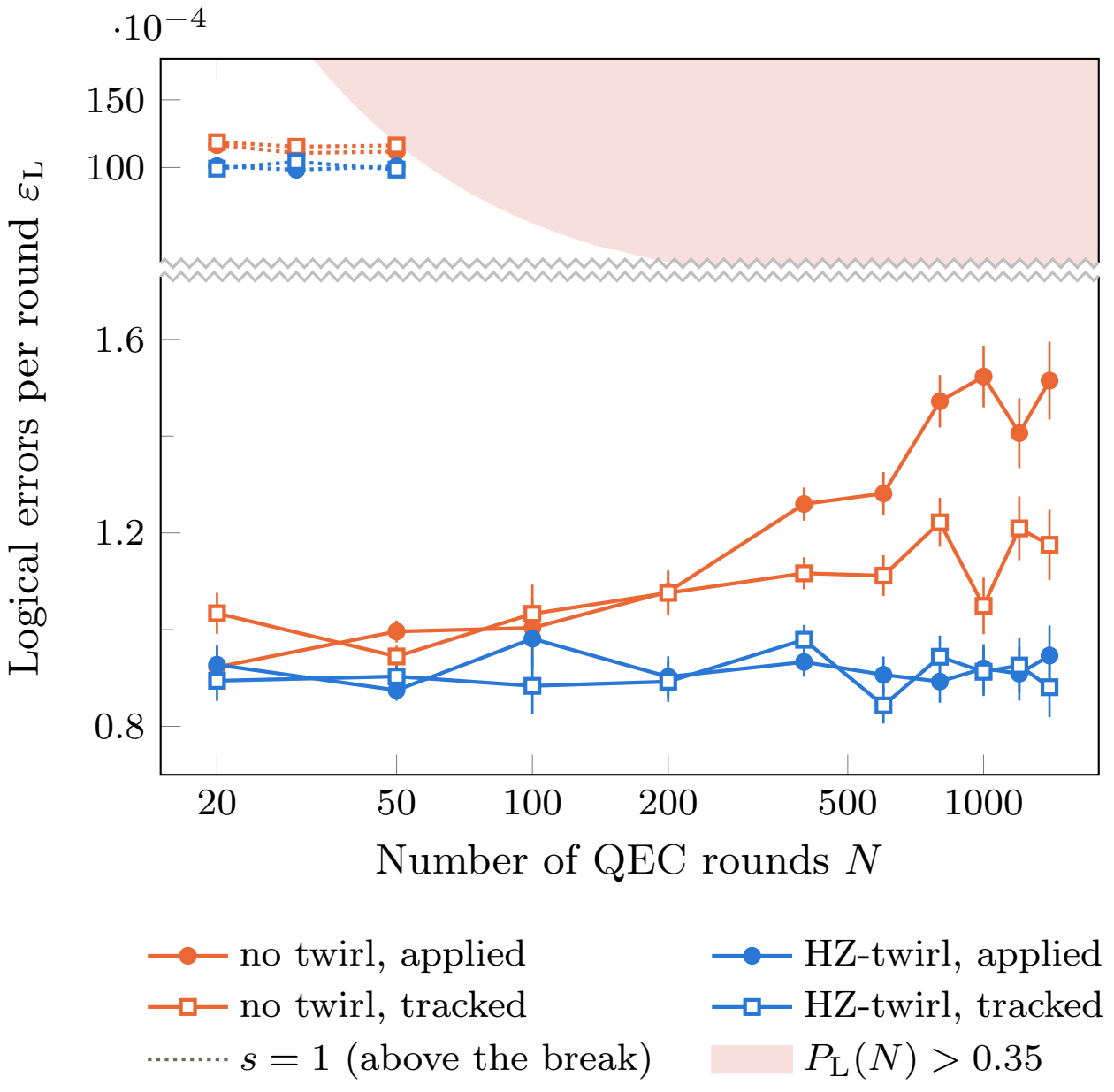
\begin{figure}
\centering
\begin{tikzpicture}
\pgfplotstableread{figures/buildup.dat}\buildupdata
\definecolor{notwirl}{HTML}{EB6834}
\definecolor{hztwirl}{HTML}{2A78D6}
\definecolor{muted}{HTML}{6B6A64}
\definecolor{satred}{HTML}{F7DFDC}
\pgfplotsset{
  every axis/.append style={xmode=log, xmin=15, xmax=1800, width=8.6cm,
    log ticks with fixed point, /pgf/number format/1000 sep={},
    xtick={20,50,100,200,500,1000},
    tick label style={font=\footnotesize}, label style={font=\small},
    axis line style={draw=none}, ytick pos=left, unbounded coords=discard,
    scaled y ticks=false},
  data/.style={mark size=1.5pt, line width=0.8pt,
    error bars/y dir=both, error bars/y explicit, error bars/error mark=none,
    error bars/error bar style={line width=0.5pt, solid}},
  applied/.style={mark=*, mark options={solid}},
  tracked/.style={mark=square*, mark options={solid, fill=white}},
  sone/.style={densely dotted},
}
\begin{groupplot}[group style={group size=1 by 2, vertical sep=9pt}]
\nextgroupplot[height=3.0cm, ymin=40, ymax=180, ytick={100,150},
  xtick pos=top, xticklabels={}]
\addplot [name path=sat, draw=none, domain=15:1800, samples=1500] {1e4 * (1 - 0.3^(1/x)) / 2};
\addplot [name path=top, draw=none, domain=15:1800, samples=2] {1e4};
\addplot [satred, draw=none] fill between [of=sat and top];
\coordinate (sat0) at (axis cs:140.00,42.814670);
\coordinate (sat1) at (axis cs:145.32,41.252960);
\coordinate (sat2) at (axis cs:150.85,39.747990);
\coordinate (sat3) at (axis cs:156.58,38.297720);
\coordinate (sat4) at (axis cs:162.54,36.900160);
\coordinate (sat5) at (axis cs:168.72,35.553420);
\coordinate (sat6) at (axis cs:175.13,34.255660);
\coordinate (sat7) at (axis cs:181.79,33.005110);
\coordinate (sat8) at (axis cs:188.70,31.800070);
\coordinate (sat9) at (axis cs:195.88,30.638890);
\coordinate (sat10) at (axis cs:203.32,29.519990);
\coordinate (sat11) at (axis cs:211.05,28.441830);
\coordinate (sat12) at (axis cs:219.08,27.402940);
\coordinate (sat13) at (axis cs:227.41,26.401890);
\coordinate (sat14) at (axis cs:236.05,25.437330);
\coordinate (sat15) at (axis cs:245.03,24.507910);
\coordinate (sat16) at (axis cs:254.34,23.612370);
\coordinate (sat17) at (axis cs:264.01,22.749480);
\coordinate (sat18) at (axis cs:274.05,21.918050);
\coordinate (sat19) at (axis cs:284.47,21.116950);
\coordinate (sat20) at (axis cs:295.29,20.345070);
\coordinate (sat21) at (axis cs:306.51,19.601340);
\coordinate (sat22) at (axis cs:318.17,18.884750);
\coordinate (sat23) at (axis cs:330.26,18.194310);
\coordinate (sat24) at (axis cs:342.82,17.529070);
\coordinate (sat25) at (axis cs:355.85,16.888110);
\coordinate (sat26) at (axis cs:369.38,16.270550);
\coordinate (sat27) at (axis cs:383.43,15.675540);
\coordinate (sat28) at (axis cs:398.00,15.102250);
\coordinate (sat29) at (axis cs:413.14,14.549900);
\coordinate (sat30) at (axis cs:428.84,14.017720);
\coordinate (sat31) at (axis cs:445.15,13.504980);
\coordinate (sat32) at (axis cs:462.07,13.010970);
\coordinate (sat33) at (axis cs:479.64,12.535010);
\coordinate (sat34) at (axis cs:497.88,12.076440);
\coordinate (sat35) at (axis cs:516.81,11.634630);
\coordinate (sat36) at (axis cs:536.46,11.208960);
\coordinate (sat37) at (axis cs:556.85,10.798850);
\coordinate (sat38) at (axis cs:578.02,10.403730);
\coordinate (sat39) at (axis cs:600.00,10.023050);
\addplot [notwirl, data, applied, sone] table [x=N, y=s1_nta, y error=s1_nta_err] {\buildupdata};
\addplot [notwirl, data, tracked, sone] table [x=N, y=s1_ntt, y error=s1_ntt_err] {\buildupdata};
\addplot [hztwirl, data, applied, sone] table [x=N, y=s1_hza, y error=s1_hza_err] {\buildupdata};
\addplot [hztwirl, data, tracked, sone] table [x=N, y=s1_hzt, y error=s1_hzt_err] {\buildupdata};
\nextgroupplot[height=5.2cm, ymin=0.7, ymax=1.7, ytick={0.8,1.2,1.6},
  minor ytick={1.0,1.4,1.8},
  xtick pos=bottom, xlabel={Number of QEC rounds $N$},
  legend style={at={(0.5,-0.3)}, anchor=north, draw=none, font=\footnotesize,
    legend columns=2, /tikz/every even column/.append style={column sep=10pt}},
  legend cell align=left]
\addplot [notwirl, data, applied] table [x=N, y=nta, y error=nta_err] {\buildupdata};
\addlegendentry{no twirl, applied}
\addplot [hztwirl, data, applied] table [x=N, y=hza, y error=hza_err] {\buildupdata};
\addlegendentry{HZ-twirl, applied}
\addplot [notwirl, data, tracked] table [x=N, y=ntt, y error=ntt_err] {\buildupdata};
\addlegendentry{no twirl, tracked}
\addplot [hztwirl, data, tracked] table [x=N, y=hzt, y error=hzt_err] {\buildupdata};
\addlegendentry{HZ-twirl, tracked}
\addlegendimage{muted, densely dotted, line width=0.8pt, mark=none}
\addlegendentry{$s = 1$ (above the break)}
\addlegendimage{area legend, satred, fill=satred, draw=none}
\addlegendentry{$P_\mathrm{L}(N) > 0.35$}
\end{groupplot}
\coordinate (gap) at ($(group c1r1.south west)!0.5!(group c1r2.north west)$);
\coordinate (gapup) at ([yshift=1.4pt]gap);
\coordinate (gapdn) at ([yshift=-1.4pt]gap);
\begin{scope}            
  \clip (gapup) decorate [decoration={zigzag, segment length=3.5pt, amplitude=0.9pt}]
    {-- (gapup -| group c1r1.south east)} -- ([yshift=0.5pt]group c1r1.south east)
    -- ([yshift=0.5pt]group c1r1.south west) -- cycle;
  \fill [satred] (sat0) -- (sat1) -- (sat2) -- (sat3) -- (sat4) -- (sat5) -- (sat6) -- (sat7) -- (sat8) -- (sat9) -- (sat10) -- (sat11) -- (sat12) -- (sat13) -- (sat14) -- (sat15) -- (sat16) -- (sat17) -- (sat18) -- (sat19) -- (sat20) -- (sat21) -- (sat22) -- (sat23) -- (sat24) -- (sat25) -- (sat26) -- (sat27) -- (sat28) -- (sat29) -- (sat30) -- (sat31) -- (sat32) -- (sat33) -- (sat34) -- (sat35) -- (sat36) -- (sat37) -- (sat38) -- (sat39) -- ([yshift=-20pt]gapup -| sat39)
    -- ([yshift=-20pt]gapup -| group c1r1.south east) -- ([yshift=1pt]group c1r1.south east)
    -- ([yshift=1pt]group c1r1.south east -| sat0) -- cycle;
\end{scope}
\draw [line width=0.4pt] (gapup) -- (group c1r1.north west) -- (group c1r1.north east)
  -- (gapup -| group c1r1.north east);
\draw [line width=0.4pt] (gapdn) -- (group c1r2.south west) -- (group c1r2.south east)
  -- (gapdn -| group c1r2.south east);
\foreach \c in {gapup, gapdn}
  \draw [black!25, line width=0.6pt, decorate,
         decoration={zigzag, segment length=3.5pt, amplitude=0.9pt}]
    (\c) -- (\c -| group c1r1.south east);
\coordinate (mid) at ($(group c1r1.north west)!0.5!(group c1r2.south west)$);
\node [rotate=90, anchor=south, font=\small] at ([xshift=-2pt]group c1r1.outer west |- mid)
  {Logical errors per round $\varepsilon_\mathrm{L}$};
\node [anchor=south, font=\footnotesize, inner sep=1pt] at ([yshift=3pt]group c1r1.north west)
  {$\cdot 10^{-4}$};
\end{tikzpicture}
\caption{Marginal logical errors per round $\varepsilon_\mathrm{L}(N)$ vs the number of rounds $N$ for the aligned device in averaged $X$- and $Z$-type memory experiments on a $3\times 3$ rotated surface code patch. Here, $\varepsilon_\mathrm{L}(N_k) = [a(N_k) - a(N_{k-1})] / [2(N_k - N_{k-1})]$, with $a(N) = -\ln[1 - 2P_\mathrm{L}(N)]$, where $P_\mathrm{L}(N)$ is the total logical error probability after $N$ rounds. This is the effective number of logical errors per round between consecutive $N_k$ points. A constant error rate would leave $\varepsilon_\mathrm{L}$ flat, so a growing $\varepsilon_\mathrm{L}$ indicates the accumulation of errors across rounds. The red shaded region marks a total error probability $P_\mathrm{L} > 0.35$, where the total error saturates and $\varepsilon_\mathrm{L}$ becomes less meaningful. The devices at full noise strength ($s=1$), dotted above the break, quickly approach this region before coherent error buildup becomes visible. The lines below the break (smaller by a factor of $s^{-4}\approx 120$) use a scaling factor of $s=0.3$ for every noise angle. The labels \emph{applied} and \emph{tracked} refer to the way single-qubit corrections are treated; the coherent noise buildup is strongest when applying corrections and not twirling, shrinks when tracking the corrections, and is absent over the rounds considered when performing the HZ-twirl (see main text).}
\label{fig:noise_buildup}
\end{figure}
\Cref{sec:decoder_coherence} already discussed how coherent noise on ancilla qubits remains local both in space and time. Additionally, most, but not all, of the noise is decohered by the stabiliser measurements~\cite{Beale_2018}. If we assume a $Z$-rotation on every data qubit as a simplified noise model, the stabiliser measurements along with the decoder corrections project the state back into the code space, but the code by design cannot distinguish between the logical operators $\mathbb{I}_\mathrm{L}$ and $Z_\mathrm{L}$. Expanding the product $\prod_k \exp(-i\theta_k Z_k) = \prod_k [\cos(\theta_k) \mathbb{I}_k - i\sin(\theta_k)Z_k]$ and measuring all $X$-stabilisers most likely results in trivial or correctly decodable syndromes if $\theta_k$ is small. However, there will be some weight on $Z$-strings that are logical $Z$-operators or will be corrected to them. This results in a logical rotation $(\mathbb{I}_\mathrm{L} - i\varepsilon Z_\mathrm{L}) \propto e^{-i\tilde{\varepsilon} Z_\mathrm{L}}$ where $\tilde{\varepsilon} = \arctan{\varepsilon}$ depends on the observed syndrome~\cite{Bravyi_2018,Marton_2023}. Typically, $\tilde{\varepsilon}$ will be small but finite, so a logical rotation remains even after decoding and correcting the syndromes, which can accumulate across many rounds~\cite{Greenbaum_2017}.

As we show presently, this coherent buildup of noise across stabiliser rounds can be mitigated by very cheap adjustments to the extraction circuits. In the canonical approach, Pauli twirling converts coherent noise into stochastic Pauli noise by sandwiching each noisy Clifford operation $\tilde{U}$ between a random Pauli $P$ and a restoring Pauli $Q$ such that $Q U P = U$, where $U$ is the ideal version of $\tilde{U}$~\cite{Wallman_2016}. However, injecting these Paulis at every noise location in the syndrome extraction circuit is infeasible on a silicon spin device, as general Paulis would need targeted microwave pulses, driving up noise and extraction cycle time.

Instead, for the CSS syndrome extraction circuit in \cref{fig:circuitsAppendix}, we use a twirl that acts block-wise (similar to Ref.~\cite{Kern_2005}), where twirling Paulis are only inserted at the Hadamard layers. For each qubit, choosing one of $H$, $ZH$, $HZ$, and $ZHZ$ with equal probability amounts to applying $H$, $ZH$, $XH$, $YH$ with equal probability, which is equivalent to opening a twirl right after $H$ is applied. Following this opening twirl, the new Pauli frame propagates through half of the extraction round up to the next layer of Hadamards, where the process repeats. Formally, at the next $H$-layer, we would close the previous block's twirl with a matching operation (named $Q$ above) and open a new one for the next. But, since the product of the closing Pauli and a newly chosen random Pauli is again a uniformly random Pauli, we can simply draw and apply a new $P$ for every qubit and -- because the circuit contains only Clifford gates -- track the Pauli frame classically~\cite{Knill_2005}. This process twirls the whole block between Hadamard layers as if it were one big unitary, thus limiting coherent buildup to within a single block. We will refer to this method as the Hadamard-assisted $Z$-twirl, or HZ-twirl.

On the devices considered here, this HZ-twirl is essentially free, with one caveat. Before applying a Hadamard, a calibrated phase correction will be performed in any case -- adjusting that phase by an extra $\pi$ comes at no extra cost, which allows injecting $Z$ operations before the Hadamard independently on each qubit. Additionally, because Hadamards are implemented via $Y(\pm \pi/2)$-rotations, changing the sign of the rotation angle conjugates the Hadamard by $Z$. But, since the pulse is global, this choice can only be made for the whole device at once, not on a per-qubit basis. The twirling scheme therefore reduces to per-qubit random $X$-gates and random $Z$-gates applied to none or all qubits at once as frame changing operations. As we demonstrate below, this is still sufficient to twirl the dominant noise sources we anticipate. Only even-weight $X$-strings remain untwirled, and we expect their strength to be negligible in this context.
To keep labels simple, we will still refer to this restricted version as HZ-twirl, as it is the only variant we numerically investigate.

To show the effectiveness of this HZ-twirl, we make some very adversarial choices. For every error mechanism (qubit frequency offset, shuttling phases, pulse detuning, phase errors of \textsc{cz} gates) we fix the magnitude such that its process fidelity matches that in \cref{tab:ler_noise_set}, and choose the signs so that phases add constructively (never destructively) wherever they meet. This models a device with the highest phase buildup at the given fidelities, and we refer to it as the \emph{aligned device}. Additionally, in one variant of the memory experiments, the single-qubit corrections are physically applied as soon as the decoder is certain of them, in contrast to the usual setup where corrections are classically tracked instead of applied. \Cref{fig:noise_buildup} shows the marginal LER (i.e. the logical error per round since the previous data point) vs the number of rounds in memory experiments (averaged between $X$- and $Z$-type) on a $3\times 3$ rotated surface code patch.

The aligned device at full noise strength proves too noisy for $d=3$, shown at the top with dotted lines. It reaches a total error probability of around $0.35$ -- which is drawn as the red shaded region -- after only $50$ rounds. At that point, the total error begins to saturate and per-round error rates become less meaningful. This configuration is therefore not adequate to show the buildup of coherent noise with these parameters.

We thus scale down the noise by a factor of $s=0.3$, meaning every angle in a noise process is multiplied by $s$, reducing the individual error probabilities by a factor of $\approx s^2$. With these reduced errors, buildup of coherent rotations across rounds at $d=3$ becomes visible. The bottom part of \cref{fig:noise_buildup} shows the marginal error rates of scaled devices for different setups. Two distinct effects are visible. First, comparing the \emph{applied} (single-qubit errors physically corrected during the run) and \emph{tracked} (single-qubit errors only stored for corrections in post) lines of the untwirled devices, tracking the corrections instead of applying them somewhat limits the buildup of coherent noise. This is due to a limited self-twirling property of the circuit used. Because the data qubits spend half of the extraction round Hadamarded in the $|\pm\rangle$ basis, and the other half in the canonical $|0/1\rangle$ basis, the dominant noise source -- phase errors -- causes both $Z$- and $X$-flips. These flips of the physical qubits reverse the sign of the logical rotation from time to time, inhibiting coherent buildup past a certain point, analogous to the passive error correction discussed in Ref.~\cite{Witzel_2026}. Applying the corrections physically breaks this self-twirling and the coherent buildup shows more strongly in the \emph{applied} line. We want to emphasise that there is no good reason to frequently apply physical corrections in a device instead of tracking the frame; this is a purely pedagogical choice to showcase the behaviour of the error.

The second effect is demonstrated by the \emph{HZ-twirl} lines: regardless of whether corrections are applied or tracked, if we deliberately switch Pauli frames at every Hadamard layer, the coherent buildup disappears.

The XZZX code needs a different implementation, because there are no Hadamards on the data qubits that could be used for twirling. Though not demonstrated in this work, the way $\CNOT$s are implemented on a silicon device (see~\cref{appendix:two-qubit}) allows the control to be chosen as either a regular control or an anti-control. By a gate identity, this is equivalent to having a $\CNOT$ followed by an $X$ on the target, i.e. the data qubit. Together with physical $Z$ gates, this again allows Pauli twirling of the data qubits in a similar vein to the idea presented here.

\subsection{Decoder switching during logic \label{subsec:decoder_switching_during_logic}}

The main paper used a memory model to estimate LERs with a specific decoder switching paradigm. As noted there, there are considerations that arise when we hope to use the same approach to support logical operations. First, some logical operations consume decoder output in real time. Second, transversal gates and bridge measurements couple the detector graphs of several patches; the errors that propagate through a transversal \textsc{cnot} are correlated across the patches it connects~\cite{correlated_decoding_2024}.

The switching rates of \cref{fig:ler_switching} make the first point benign. The Tier-1 decoder must keep pace with the stabiliser round, \qtyrange{4.20}{5.50}{\micro s} here, which is the usual real-time requirement on a matching decoder. The switching rate falls by a factor of 6.0--6.3 per distance step, from 6.6\% (\textsc{cz} + H) and 13\% (XZZX) of decodes at $d = 5$ to 0.02\% and 0.06\% at $d = 11$, and extrapolates to about $10^{-8}$ or below at $d = 23$. The Tier-2 decoder is invoked for this fraction $f$ of the decodes, each of which here covers a memory experiment of $d$ rounds, and if a Tier-2 decode takes a time $t_2$ the expected stall is $f\,t_2$ per decode: for illustration, with $f \approx \expo{2}{-4}$ to \expo{6}{-4} at $d = 11$ a millisecond-scale Tier 2 would add \qtyrange{0.2}{0.6}{\micro s} per decode on average, a 0.4--1\% lengthening of the logical clock since a decode spans eleven rounds, whereas at $d = 23$, where $f \lesssim 10^{-8}$, Tier 2 is called once in $10^{8}$ decodes and its latency is irrelevant. (The Tier-2 latency of Tesseract on windows of this size has not been measured in this work.) Moreover a stall matters only on the critical path: a decode in progress does not interrupt the stabiliser rounds, and only an operation that waits on that decode's outcome is delayed, so a scheduler that keeps a few rounds of slack between a logical measurement and the operation conditioned on it absorbs most Tier-2 calls without delaying the computation at all.

The second point is addressed in \cref{app:transversals}, although we left some questions open. In that appendix, the cost of a transversal layer is quantified with the patches it connects decoded jointly, as one detector graph~\cite{correlated_decoding_2024} --- across a transversal \textsc{cnot} the detectors compare measurements of both patches. In our simulations Tier~1 is plain MWPM on the joint graph, with no cross-patch hyperedges (using the strategy of \cite{cain2025fastcorrelateddecodingtransversal}), such that its complementary gap remains a calibrated confidence. The complementary gap flags the windows in which this decode is uncertain for a Tier-2 decoder that works on the undecomposed joint detector error model, including the $X$--$Z$ correlations that matching cannot use. Tesseract decodes general detector error models, hyperedges included, so the correlated problem needs no change of decoder. The method is effective as the $\Lambda$ obtained for transversal decoding approaches that of memory qubits when the transversal \textsc{cnot}s are sufficiently sparse. The switching rate also falls exponentially with the code distance, as observed in the memory case. What remains open is the cost of running Tesseract on the joint graph of multiple large-distance logical qubits. Even if rarely called, this runtime may prove prohibitive.

The same confidence measure serves the logical layer directly.
The yoked memory of \cref{app:yoked_memories} decodes an outer code over inner patches;
a confidence score attached to each inner decoder's outcome lets an outer-code decoder weight unreliable results,
which is the mechanism by which yoked surface codes reach their performance~\cite{gidney_yoked_2025}. In the switching architecture that soft information comes for free from Tier 1 and is refined by Tier 2 on the specific decodes where it matters. 

A further point that deserves study but is beyond the scope of this paper relates to the XZZX code where there is significant advantage gained from the Z-noise bias. This bias persists from one stabiliser cycle to the next in the memory mode of the system and the decoder chain can benefit from it. However when Z noise is introduced immediately before an operation such as transversal logic, it remains to be seen whether the consequent syndrome can be interpreted efficiently by the decoders; if not, then such logic operations may become associated with a higher LER which would need to be allowed for in sizing the logical patches.

\section{Resilience to defects} \label{app:defects}

This section expands upon the discussion of defects presented in the main text.

There are two approaches to tolerating finite rates of damage in the surface code. The first is common to any device that supports the surface code: one can vary the code itself to exclude the damaged element, effectively making a code variant with holes which will have a somewhat reduced level of protection from errors. The second is a recently explored approach specific to shuttling-based devices, where one reroutes to avoid damage~\cite{eggerickx2026route}. This latter approach is reported to tolerate levels of damage that reach or exceed 10\%. However, a full exploration of the rerouting process is beyond the scope of this paper. We focus on the former solution.

\begin{figure}
    \centering
    \includegraphics[width=\columnwidth]{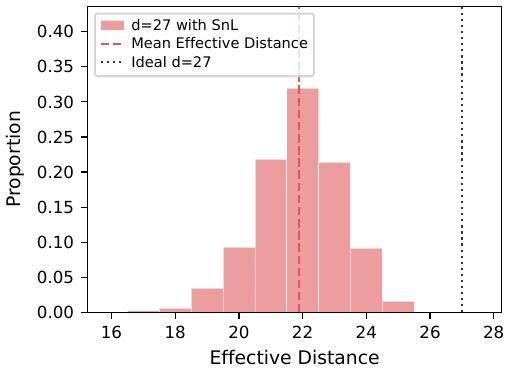}
    \caption{Distribution of effective code distances when defective components are randomly placed in a surface code patch. A 1~\% total defect rate is fixed and we adopt the SnL approach~\cite{lerouxSnakesAndLadders2025} to recover a workable code with a smaller distance within a $d=27$ patch.}
    \label{fig:one_percent_defect_rate}
\end{figure}

Varying the code to avoid damage leads to a bespoke code with a lower distance~\cite{augerFaultToleranceThresholds2017,strikisQuantumComputingScalable2023,siegelAdaptiveSurfaceCode2023,linCodesignQuantumError2024}. In \cref{fig:one_percent_defect_rate}, we model performance of the Snakes and Ladders (SnL)~\cite{lerouxSnakesAndLadders2025} approach, which is a high-performing solution that requires only variants of the standard surface code stabilisers. We consider a 1~\% total defect rate on a distance 27 surface code. Defects are randomly distributed throughout the patch, with SnL applied to find an optimal mitigation strategy, and a distribution of effective distances is observed with a mean close to 22. Allowing for factors such as refinement to the SnL scheme and compiler awareness of patch distance, we assume that effective distance 23 is achievable.

We establish in the following that SnL is compatible with the Looped Pipeline architecture. However, SnL and other component-disabling strategies start to struggle or fail if the total defect rate exceeds around 2\%. For shuttling-based architectures it is instead possible to route qubits around defects. Based on the CAbLECAR method~\cite{chadwick2026cablecar} where ancilla qubits are shuttled around a lattice to fixed data qubits, Ref.~\cite{eggerickx2026route} shows how a defect rate exceeding 10\% can be tolerated using route-solving software to find efficient defect-avoiding pathways.

\subsection{Background on Snakes and Ladders} Snakes and Ladders (SnL) is a framework introduced in \cite{lerouxSnakesAndLadders2025} for tolerating hardware defects when implementing the surface code. Building upon prior work \cite{augerFaultToleranceThresholds2017,strikisQuantumComputingScalable2023,siegelAdaptiveSurfaceCode2023,linCodesignQuantumError2024} that introduces the data-qubit disabling (DQD) scheme --- in which defective data qubits, together with those adjacent to a defective ancilla qubit or two-qubit coupler, are removed from the code and the surrounding stabilisers are merged into higher-weight `superstabilisers' --- SnL aims to overcome the significant loss of code distance that DQD incurs (a reduction of two per ancilla defect and one per gate defect). Its core primitive, known as \textit{ancilla repurposing}, has the ancilla qubits neighbouring a defective ancilla or link measure weight-two gauge checks whose product reconstructs the missing stabiliser, thereby recovering its value. By combining this ancilla repurposing strategy with DQD, SnL generates and compares many global strategies for an arbitrary configuration of defective components and selects the one that returns the maximal effective code distance, subject to the constraint that all stabilisers and superstabilisers can be measured within the minimal two error-correction rounds.

\subsection{Defects and SnL in Looped Pipelines} On a conventional 2D chip, each qubit occupies its own fixed site with dedicated gate, storage, and readout hardware. A single component defect in this picture impacts at most one location in the device, and defects across the device are independent and randomly scattered. In the Looped Pipeline architecture, the $n_\text{layers}$ qubits forming a stack reside on and shuttle through the same loop and may share gate devices and measurement locations. A defective component, therefore, can be experienced by corresponding qubits in each of the $n_\text{layers}$ layers if the component is shared by all qubits in one loop.

\begin{figure}
    \centering
    \includegraphics[width=\linewidth]{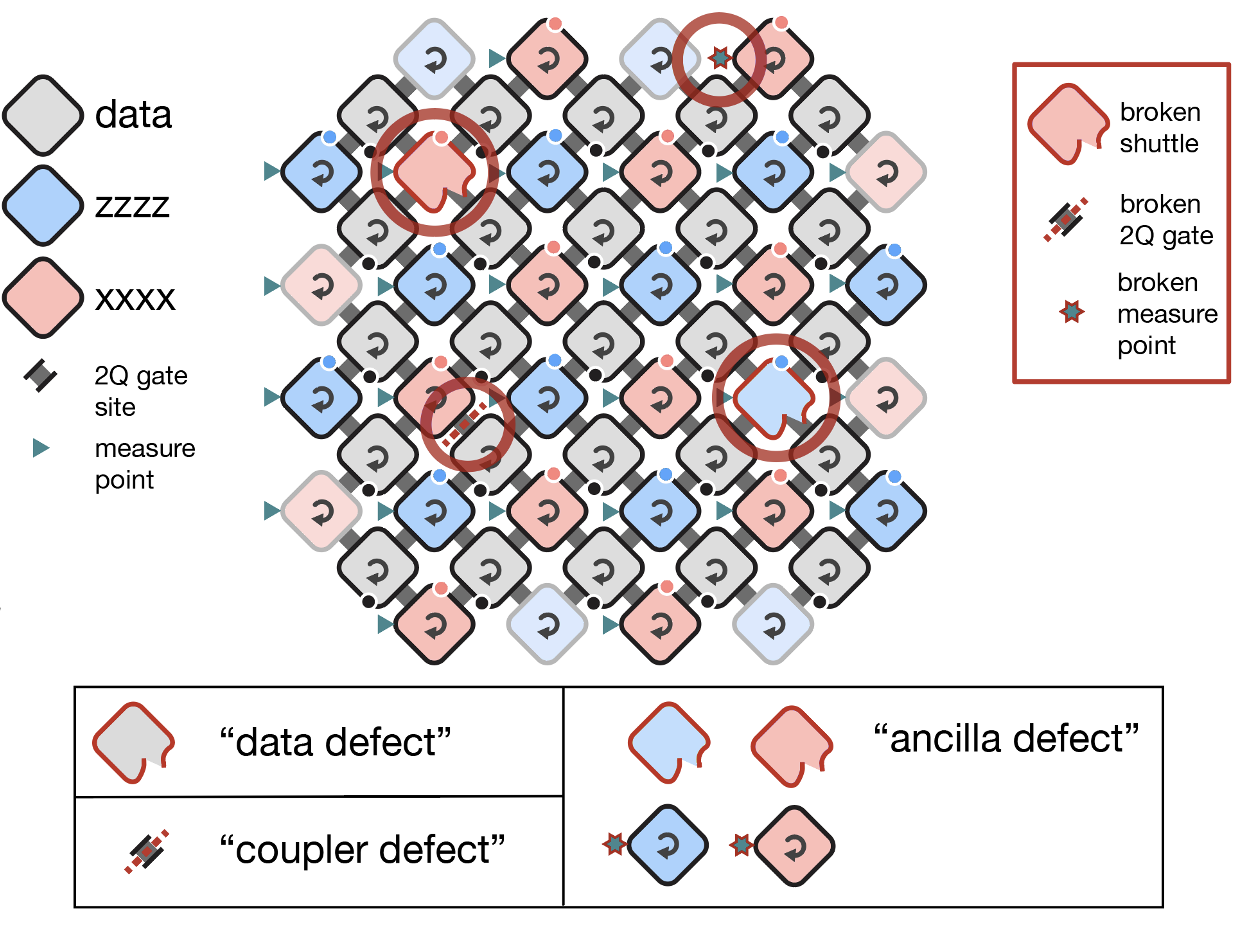}
    \caption{Example defect scenarios in a Looped Pipeline device.}
    \label{fig:defect_scenarios}
\end{figure}

\begin{figure*}
    \centering
    \includegraphics[width=\textwidth]{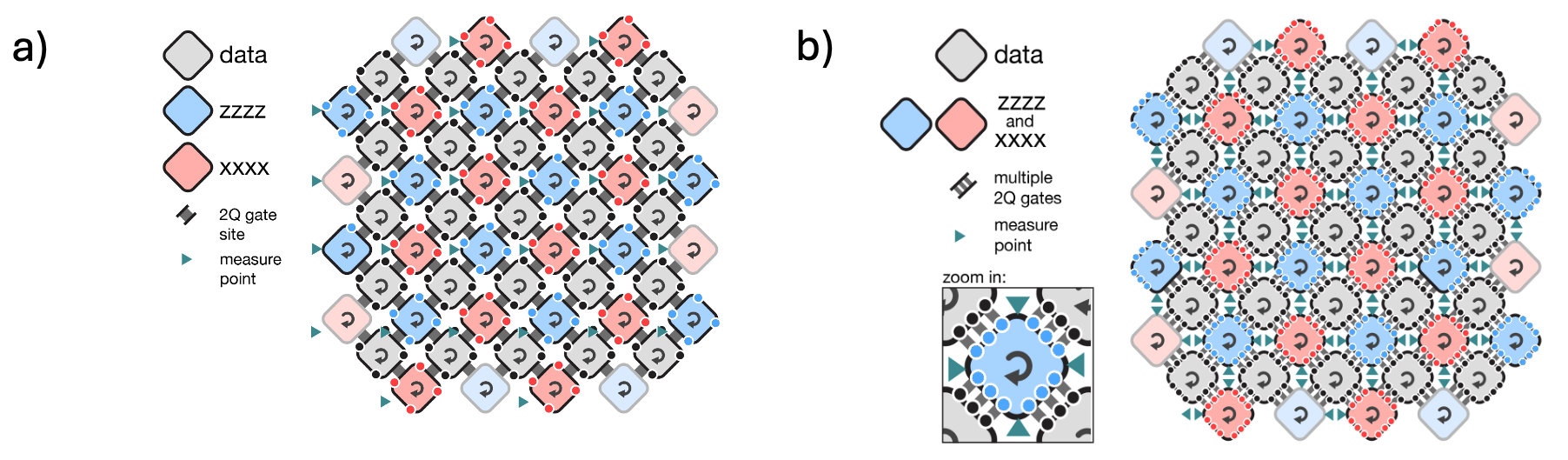}
    \caption{(a) $n_\text{layers}=4$ with four qubits per loop vs (b) $n_\text{layers}=12$ with twelve qubits per loop.}
    \label{fig:4q_vs_12q_per_loop}
\end{figure*}

We can consider various defect scenarios (\cref{fig:defect_scenarios}) and their impacts on a surface code implementation in this architecture. A broken shuttle track represents the most detrimental defect type, effectively disabling all qubits that sit on the affected loop (absent rerouting). Mapping this to the virtual stack, this renders the physical qubits in the corresponding positions across the $n_\text{layers}$ layers inoperative. More generally, the reach of a defect through the stack is determined by whether the affected component is time-shared by all $n_\text{layers}$ qubits or replicated, and in the latter case by how the copies are assigned to layers. A sole per-loop component is time-shared by every qubit in the loop, so its failure impacts the same position across all $n_\text{layers}$ layers, producing a column of faults through the stack. A broken shuttle track is one example of this; the same holds for interaction edges with only one coupler --- a defect forces this connection to be disabled across all $n_\text{layers}$ logical qubits --- and for the only measurement position on an ancilla loop, whose failure is equivalent to a broken loop and disables the corresponding ancilla position in every layer. When a component is replicated, the impact of a defective component depends on how the copies are shared across layers. If the component copies are pooled and accessed by all layers (consider measurement points that are used by multiple qubits per loop), then a single failure disables no layer: the survivors are still available to all $n_\text{layers}$ qubits, at the cost of reduced parallelism. If instead a component copy is dedicated to a particular data qubit in a loop, then its failure is confined to that one logical qubit, leaving the layers with distinct defect maps. Consider, as an example, the different impacts of a single coupler defect (i.e. a location where we cannot perform the two-qubit gate that the design should support) for $n_\text{layers}=4$ and $n_\text{layers}=12$ architectures (shown in \cref{fig:4q_vs_12q_per_loop}). For $n_\text{layers}=4$, a single coupler per edge is shared by all four layers; a defect disables the connection in every patch, with no alternative site to reroute through. For $n_\text{layers}=12$, the edge supports three coupler sites and the qubits pass through them in batches, so a single broken site disables only the batch routed through it --- four layers, i.e. one third of the stack in this instance --- unless we idle those qubits and complete their interactions through a surviving site in a later timestep (recovering all interactions at a throughput cost). Different logical qubits across the stack can therefore have different defect patterns, depending on the number of available per-loop hardware components. 

\begin{figure}
    \centering
    \includegraphics[width=\linewidth]{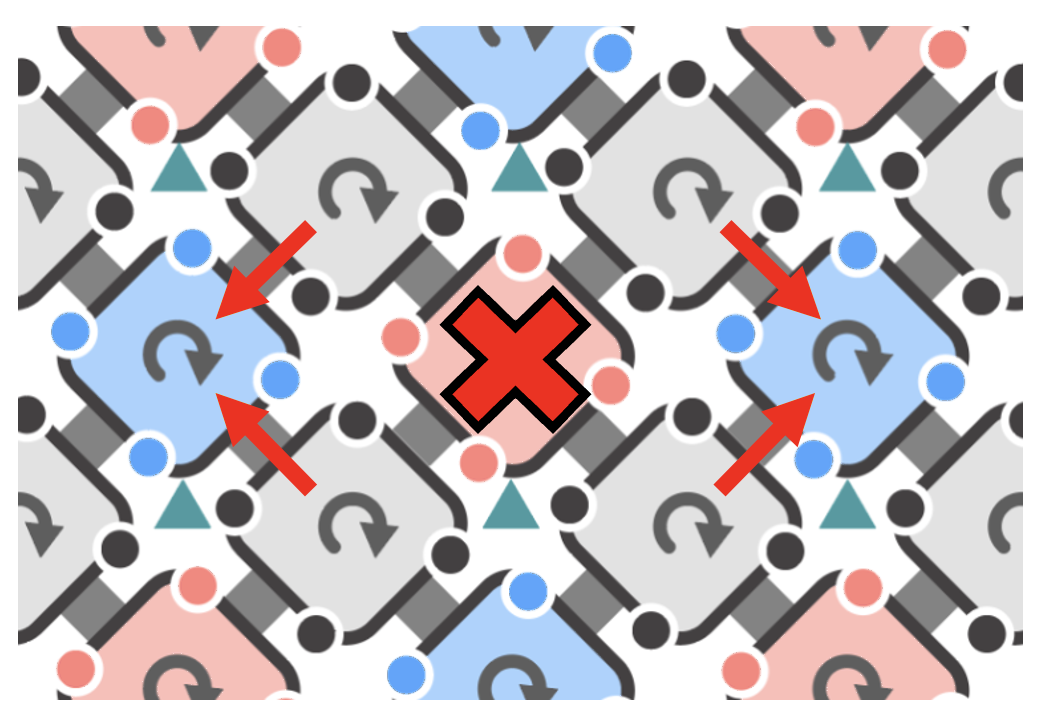}
    \caption{A defective ancilla loop (marked with a red cross) that is treated with SnL will repurpose neighbouring ancilla loops (pointed to by red arrows) to form weight-two gauge checks.}
    \label{fig:repurposed_ancilla}
\end{figure}

The Looped Pipeline architecture is highly compatible with the SnL protocol. The 2D planar layout of the loops enables the same nearest-neighbour interactions as the surface code for each layer in the stack, allowing superstabilisers to be formed in the same manner as prescribed by SnL. For a defective ancilla loop, for example, data loops can interact with `repurposed' ancilla loops to form the required weight-two gauge checks (as illustrated in \cref{fig:repurposed_ancilla}).

\subsection{Transversal gates in the presence of defects} An important feature of defects in the Looped Pipeline (LoPi) architecture is that physical defect patterns are often (or can easily be mapped to) identical patterns across the logical layers. Transversal \textsc{cnot} is available within a stack since corresponding physical qubits of different layers occupy the same loop and can be coupled by a single intra-loop gate; it preserves the codespace provided that the active (defect-adapted) stabiliser rowspaces satisfy $S_X^A \subseteq S_X^B$ and $S_Z^B \subseteq S_Z^A$, and the intended logical map is induced. When the codes are identical, this condition is met in the simplest way --- no potentially costly deformations or patch symmetrisations (e.g. forcing large superstabilisers on a fully intact patch to map to a common adapted code) are needed. When layers carry different defect-adapted codes, however, a naive pairwise \textsc{cnot} does not necessarily preserve the intended stabiliser codespace: a check that is a stabiliser in one layer may be mapped to an operator involving a non-stabiliser check in the other layer, for example.

The LoPi architecture meets the necessary transversality condition for free when a shared-component defect modifies the same position in all $n_\text{layers}$ layers and leads to the same defect-adapted code by construction. As a result, the transversal \textsc{cnot} carries over onto the modified code at no additional overhead. This stands in contrast to independent 2D patches, where defects are randomly scattered and participating patches would have to be reconciled even before the connectivity obstacle that already makes transversal gates impractical there is addressed. Note that in cases where a hardware defect does not lead to a uniform error configuration across layers (e.g. when a coupler fails on a multi-coupler loop edge), uniformity can nonetheless be restored by symmetrising the layers, retiring in every layer the qubits and checks that are defective in any layer. This promotes a defect localised to a subset of layers to a column, trading a simple restoration of transversality for a sharing of the defect across the other layers.

We can demonstrate the transversal gate condition in a few steps. For the joint logical codespace to be preserved, any valid stabiliser after the gate must correspond to a valid stabiliser of the initial state before the gate. Given an initial joint stabiliser group $S^A \otimes S^B$, the inclusions are derived from \textsc{cnot} propagation rules:

\begin{enumerate}

    \item \textbf{$X$-Stabiliser Condition:} Under \textsc{cnot} conjugation, an $X$ operator on the control $A$ propagates to the target $B$: $\CNOT(X \otimes I) \CNOT = X \otimes X$. To measure an $X$-stabiliser $s_X^A \in S_X^A$ on block $A$ after the gate, the initial state must have satisfied the pre-image $s_X^A \otimes s_X^A$. For this joint operator to be a valid stabiliser of the initial state, the operator $s_X^A$ applied to block $B$ must also be a valid stabiliser of $B$. Therefore, every $X$-stabiliser of $A$ must be an $X$-stabiliser of $B$, and $S_X^A \subseteq S_X^B$.
    \item \textbf{$Z$-Stabiliser Condition:} A $Z$ operator on the target $B$ propagates backwards to the control $A$: $\CNOT(I \otimes Z)\CNOT = Z \otimes Z$. To measure a $Z$-stabiliser $s_Z^B \in S_Z^B$ on block $B$ after the gate, the initial state must have satisfied the pre-image $s_Z^B \otimes s_Z^B$. This requires that $s_Z^B$ applied to block $A$ is also a valid stabiliser of $A$. Therefore, every $Z$-stabiliser of $B$ must be a $Z$-stabiliser of $A$, and $S_Z^B \subseteq S_Z^A$.    
    
\end{enumerate}

\subsection{Distribution of defects in Looped Pipelines} The earlier discussion established how far a single defect reaches through the stack; we now turn to a consideration of defects when scattered at random across the device. For any component that is time-shared by all $n_\text{layers}$ qubits in a loop --- the shuttle track and gate or measurement devices whenever they are not replicated --- the $n_\text{layers}$ layers inherit one common defect map in place of $n_\text{layers}$ independent ones. Viewed in isolation, each layer is unaffected by this: a given logical qubit experiences the same per-component failure rate, and hence the same expected number of defects, as it would on a dedicated patch. What changes is the \textit{joint} distribution across the stack: with the layers perfectly correlated rather than independent, the averaging that ordinarily suppresses fluctuations across a collection of patches disappears, and the variance of the stack's total defect load grows. Counting defective sites summed over the $n_\text{layers}$ layers (a sum of $n_\text{layers}$ perfectly correlated counts in the stacked case vs $n_\text{layers}$ independent ones in the standard patch case), the variance scales as $n_\text{layers}^2$ for a single stack against $n_\text{layers}$ for $n_\text{layers}$ independent patches: $\text{Var}(n_\textrm{layers}Y) = n_\textrm{layers}^2 \text{Var}(Y)$ vs $\text{Var}(\sum_{j}Y_j) = n_\textrm{layers} \text{Var}(Y)$, with $Y$ denoting the defect count of a single map.

The upshot of this increased variance is that the best fabrication outcomes get better while the worst get worse. A cluster severe enough to threaten the code becomes an all-or-nothing event for a stack:  either it is absent from the shared map, leaving every layer clean, or it is present and strikes the same position in all $n_\text{layers}$ layers at once.

\subsection{Additional savings} The LoPi architecture can lend further savings in defect scenarios. For instance, if a region of the physical device were to be impacted by temporary or persistent hardware defects, every layer of the stack would experience that region in turn and acquire a correlated error signature at the same position. The shared loop hardware therefore provides an additional axis of correlation in the syndrome record --- across the $n_\text{layers}$ layers of the virtual stack --- that is absent on a static 2D chip, which can be diagnostically valuable: a hardware defect, which results in a common anomaly on all $n_\text{layers}$ layers, can be much more easily distinguished from ordinary gate noise, which is independent between layers. This means that faulty components can be identified during normal operation without dedicated characterisation runs. Because each code cycle yields $n_\text{layers}$ syndrome samples of the same component, the statistics needed to localise a defect are collected roughly $n_\text{layers}$ times faster than on a single-qubit-per-site device, and the temporal dimension of the correlated block can further separate a persistent defect from a transient one. Once localised, a defect can be reclassified from unmodelled stochastic noise to a known defect site and handled by SnL.

Whereas error correlations between logical qubits that coexist in a stack can be helpful for the decoders, there is a scenario we need to be cautious of. In the main paper we explain that yoked memory is a compact means of logical storage in the LoPi architecture just as it is in conventional strictly 2D surface code devices. However, the efficacy of the yoke method, i.e. the outer code that detects and identifies errors in its cohort of small surface codes, depends on the assumption that errors occur uniformly randomly across different logical patches. In order to preserve the validity of this assumption, we ensure that we orientate a given cohort of yoked surface codes in the $xy$-plane rather than within a stack.

\subsection{Impact of defects with SnL on surface-code QEC} 
\begin{figure}
    \centering
    \includegraphics[width=\linewidth]{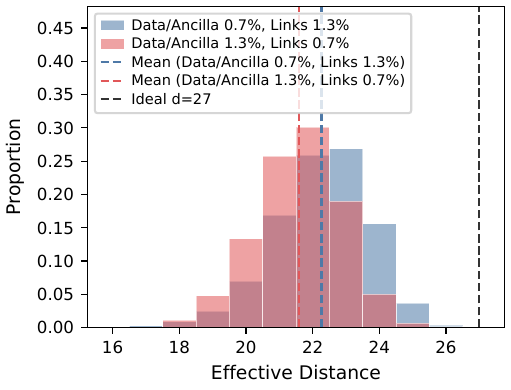}
    \caption{The distribution of SnL effective distances for a non-uniform distribution of defect rates. The blue histogram has defect rates $0.7\%$ and $1.3\%$ for qubits and links, respectively, while the red histogram has rates $1.3\%$ and $0.7\%$.}
    \label{fig:mixed_defect_rate}
\end{figure}

We suppose that our device has a $1\%$ defect rate. Using the SnL toolkit developed in and accompanying \cite{lerouxSnakesAndLadders2025}, we can model the impact of this defect rate on our code sizes of interest. We find that for a $d = 27$ rotated surface code patch, the mean effective distance for a uniform 1\% defect rate is $\sim 22$, as displayed in \cref{fig:one_percent_defect_rate}. We also see that non-uniform defect rates (for example 0.7\% for ancilla/data qubits and 1.3\% for couplers) lead to slightly different effective distance distributions, as shown in \cref{fig:mixed_defect_rate}.

As the defect rate increases, we find that there is a steady linear decline in the effective distance with uniform defects. At $2\%$ the loss of effective distance is significant but not exceedingly destructive, so we treat this rate as harmful yet tolerable. Note that many sampled defect configurations in the $\gtrsim 2\%$ regime either `fail' (if SnL cannot find a valid repair, e.g. if defects are very dense) or time out during the computation of a solution (with runtime caps of 1 to 15 minutes per configuration). This leads to the interesting metric of `yield,' which measures the number of successfully adapted defect configurations divided by the total number of sampled configurations (including failed and timed-out configurations). We observe that the yield remains high for defect rates up to $\sim 1.5$--$2\%$, with a steep drop-off after this point. Operating above $2\%$ therefore appears impractical within this paradigm, and would likely call for a different approach to defect tolerance rather than incremental adaptation.

\section{Transversal CNOTs in the  LoPi architecture} \label{app:transversals}

As explained in the main paper,  Ref.~\cite{Cai_2023} introduced the Looped Pipeline approach and established that when multiple qubits coexist in the same loop, then each such qubit is a member of a different logical surface code. The architecture itself does not prescribe any specific number of qubits per loop. Generally, the maximum number is limited by the time required for operations such as two-qubit gates and measurement. However, these limits can be relaxed if parallelism is engineered into the device: by having multiple points at which measurement can take place and/or multiple points where a given pair of loops support qubit-qubit interaction. In the main paper we consider the optimal number of qubits per loop, i.e. layers per $z$-direction stack, that enable accelerated quantum addition operations. In \cref{app:ccz_factories} we show a magic state production process that is optimal where there are at least 12 layers in the virtual stack (or 24 if each layer is a folded surface code).

Transversal gates involve intra-loop interactions, see \cref{fig:LoPiFull}. Two data qubits are made to interact within the same loop, and this is replicated simultaneously for each equivalent pair in other loops so that every data qubit of logical qubit A interacts with its opposite number in logical qubit B. This can be exploited to perform transversal gates between layers.

However, directly interacting two same-loop qubits is experimentally challenging. We assume that the qubits are shuttled in a conveyor belt fashion (see \cref{sec:silicon_qc}), meaning that they are placed in a travelling sinusoidal potential. Reducing the distance between two specific minima of the sine wave may not be the optimal approach; moreover it would restrict interactions to nearest neighbours in the loop.

Alternatively, we propose to implement a \textsc{cnot} gate between two same-loop data qubits by parking one of them in a pit stop. Once this is done, the second spin can be shuttled around the loop and placed in the vicinity of the first one, enabling their interaction. The pit stop can be the already-present initialisation/readout zone, meaning no additional hardware complexity is required. In practice however, the number of pit stops controls how parallel the transversal gates can be made, so we may for example place four pit stops per loop (one per edge). In \cref{fig:LoPiFull}(c) we show a single dedicated pit stop in order to keep the figure uncluttered; the steps for performing a transversal gate are shown. If pit stops are not convenient to engineer or more parallelism is desired, another possibility for transversal-gate implementation is to interact data qubits via a mediating ancilla which simply lives in any neighbouring ancilla loop. This way, no additional complexity is put onto the hardware. This may involve swapping the state of the first data qubit onto a $\ket{0}$ state, then implementing the transversal \textsc{cnot} before swapping back. This alternative does increase the injected noise due to the presence of the \textsc{swap} gates.

Importantly, in both the pit-stop and ancilla-mediated cases, this protocol \textit{does not} require more shuttling than a normal stabiliser cycle, whatever the original positions of the data qubits are. In particular, they need not be neighbours in the loop. As a result, this protocol enables long-range transversal gates between layers of the same stack, as shown in \cref{fig:LoPiFull}.
In the worst case of data qubits being diametrically opposite in the loop, the shuttling distance for bringing the spins together and then back to their original positions is $d_\text{loop}$.

This section solely focuses on the CSS surface code. As \textsc{cnot}s are not native gates for our CSS code case, we have to decompose them into an H-\textsc{cz}-H sequence in that case.  This brings the total transversal \textsc{cnot} time for the CSS code to
\begin{align}
    T_{\CNOT} &= 2T_\text{H} + T_{\CZ} + T_\text{shuttling} \\
                   &= \qty{1.65}{\micro s}
\end{align}
For simplicity, we will assume in the rest of the paper that $T_{\CNOT} \approx 0.39\times T_\text{stab}$.

As applying a transversal gate requires (up to) three gates plus some shuttling, more noise is injected in the device whenever this operation is performed. In order to limit the impact, one must interleave enough stabiliser rounds between each transversal operation. We denote this number $r_\text{trans}$. In order to estimate its value, we run the following experiment: the physical qubits of two $d\times d$ surface code patches A and B are initialised in the $\ket{+}$ state, then $r_\text{trans}\,d$ rounds of stabiliser measurements are performed for each code. In between them, transversal \textsc{cnot}s are interleaved, spaced by $r_\text{trans}$ stabiliser rounds, such that the total number of transversal gates is always $d$. For simplicity, we assume that A is always the target of the \textsc{cnot}s and B always the control. Correlated decoding is performed, meaning that detectors around every transversal gate are built according to how errors propagate through it. More specifically, we adopt the decoding strategy of Cain et al.~\cite{cain2025fastcorrelateddecodingtransversal}, where we only include detectors that appear on the measured logical operator's back-propagation path through the transversal gates. Removing unnecessary detectors has two main benefits: first, it reduces the size of the decoding problem; second, all hyperedges become simple edges, thereby allowing matching-based decoders to be used. This experiment is built on Stim \cite{gidney2021stim} and decoded via the same decoder switching strategy as for the memory experiment. Again, we here only focus on the CSS surface code.

Sweeping $r_\text{trans}$ through 1/4, 1/2, 1 and 2, we find that $\Lambda$ takes the respective values 4.4, 6.2, 6.6 and 7.9, therefore approaching the memory reference $\Lambda_\text{mem}=10$. It is expected that as $r_\text{trans}$ increases, $\Lambda$ would converge towards $\Lambda_\text{mem}$ as the transversal gates become sparser and sparser. Taking a large value however increases the compute time accordingly. In the rest of this paper, we pick $r_\text{trans} = 2$. This means that consecutive transversal gates (including Hadamard gates) must be spaced by 2 rounds of stabiliser cycles. Although we did not directly simulate logical Hadamards, their inclusion with the same value of $r_\text{trans}$ is conservative; indeed a transversal $H$ requires only one physical gate per data qubit and no shuttling, thus making it less noisy than a transversal \textsc{cnot}. Do note that the reduced value of $\Lambda$ (from 10 to 7.9) only concerns transversal activity in the algorithm, which may be small compared to the amount of time spent idling.

As we will be heavily relying on transversal gates in our algorithm, one may wonder how the decoding task will be able to keep up with the computation. Indeed, although transversal Clifford gates with only $O(1)$ syndrome-extraction rounds per gate preserve fault tolerance \cite{zhou_low-overhead_2025}, they complicate decoding: logical qubits must be decoded jointly as explained above \cite{correlated_decoding_2024}. However, recent advances have addressed the decoder throughput question: because the number of syndrome-extraction rounds is reduced by a factor of $d$ relative to lattice surgery, the total decoding volume --- and hence total runtime --- can be smaller than for conventional lattice-surgery-based computation with modular decoding \cite{cain2025fastcorrelateddecodingtransversal}, the independent logical products can be decoded in parallel, and corrections can be committed in software so that regions of spacetime are never re-decoded. For real-time operation, windowed variants of these observable-based matching decoders confine the decoding volume per commitment step \cite{decoding_Serra_2026}, so that classical processing keeps pace with the fast logical clock cycle rather than becoming the bottleneck. One bottleneck may however arise when such correlated decoding is combined with decoder switching, as Tesseract may become prohibitively expensive. We leave this study for future work.

\section{CCZ factories} \label{app:ccz_factories}

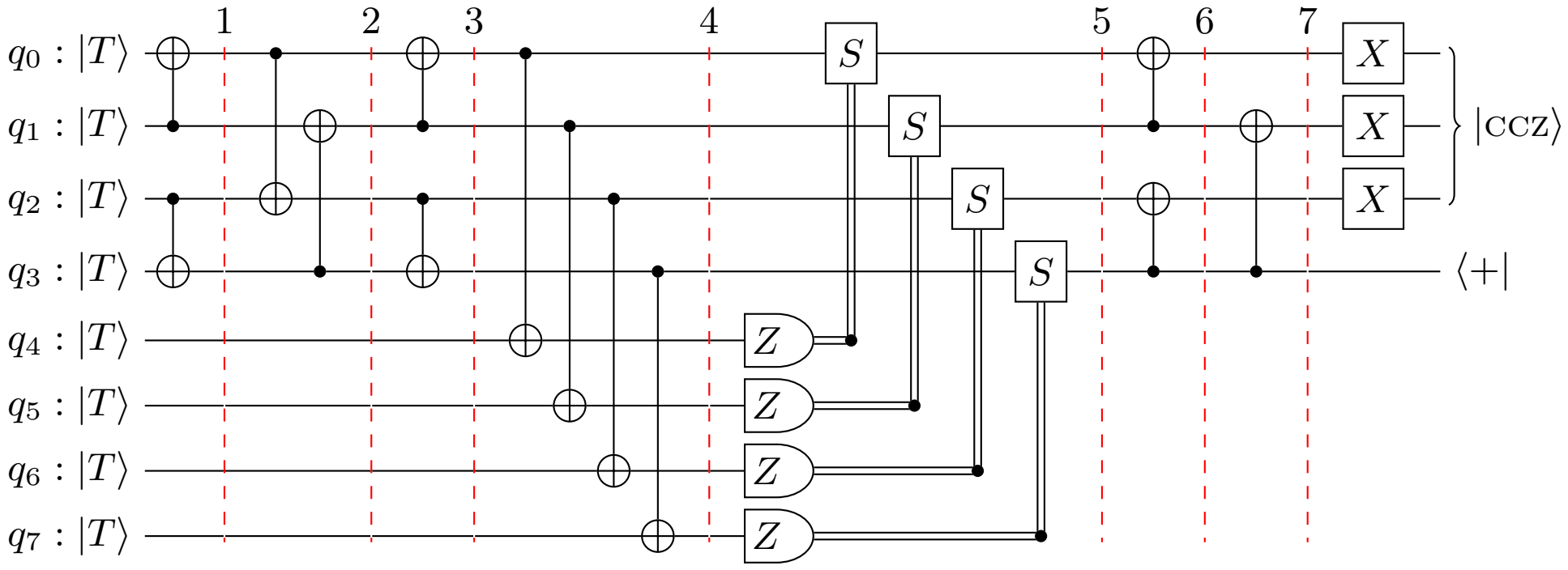
\begin{figure*}
    \centering
\begin{tikzpicture}
\begin{yquant*}[operator/minimum width=0pt, operator/separation=1mm]
qubit {$q_{\idx}:\ket{T}$} a[8];

cnot a[0] | a[1];
cnot a[3] | a[2];

[red, label=1] barrier (a);
cnot a[2] | a[0];
cnot a[1] | a[3];

[red, label=2] barrier (a);
cnot a[0] | a[1];
cnot a[3] | a[2];

[red, label=3] barrier (a);
cnot a[4] | a[0];
cnot a[5] | a[1];
cnot a[6] | a[2];
cnot a[7] | a[3];

[red, label=4] barrier (a);
dmeter {$Z$} a[4-7];

box {$S$} a[0] | a[4];
discard a[4];
box {$S$} a[1] | a[5];
discard a[5];
box {$S$} a[2] | a[6];
discard a[6];
box {$S$} a[3] | a[7];
discard a[7];

[red, label=5] barrier (a);
align a[0], a[3];
cnot a[0] | a[1];
cnot a[2] | a[3];

[red, label=6] barrier (a);
cnot a[1] | a[3];

[red, label=7] barrier (a);
X a[0-2];

hspace {2mm} a[0];
output {$\ket{\CCZ}$} (a[0,1,2]);
output {$\bra{+}$} a[3];

\end{yquant*}
\end{tikzpicture}
\caption{Circuit diagram of the 8T-to-\textsc{ccz} factory optimised for the folded surface code in the LoPi architecture.
The red dashed lines indicate 7 time slices.
Source: \cite[Fig.~10]{sun2026foldedsurfacecodearchitecture}.}
\label{fig:CCZ}
\end{figure*}

Throughout this appendix we consider a device whose patches have nominal distance $d = 27$ and in which about $1\%$ of the components are defective, so that a patch performs as a defect-free patch of effective distance $d_\text{eff} \approx 23$ (\cref{sec:defects} and \cref{app:defects}); this is the distance that the target LERs require (\cref{sec:LER_results}). Wherever the distance enters a duration we make the more conservative of the two choices and say so.

\subsection{Fold-transversal cultivation}
Our use of the folded surface code allows us to
use the fold-transversal cultivation proposed by Sahay et al.~\cite{sahay2025foldtransversal},
which has lower spacetime cost than original cultivation~\cite{gidney2024magic}
and does not suffer its degraded fault distance
\cite[\S 6]{chan2026diagnosingrestoringdegradedfault} \cite[\S H.2]{wan2026exactlogicalerrorrates}.
The protocol from Sahay et al.\ demands three capabilities we do not have:
\begin{enumerate}
    \item Physical \CCZ\ gates~\cite[Fig.~6]{sahay2025foldtransversal};
    we avoid these via a modification from Claes~\cite{claes2025cultivatingtstatessurface}
    which deforms the folded surface code into a self-dual code during the logical check.
    \item Long-range \textsc{cnot}s for preparing and stabilising
    the initial small code across a large spatial area~\cite[Figs.~4,5]{sahay2025foldtransversal};
    we instead prepare our initial code across a small spatial area,
    growing outward for growth and escape.
    As a bonus,
    this allows us to pack multiple early attempts along the patch diagonal.
    \item Long-range \textsc{cnot}s from ancilla GHZ states during the logical check~\cite[Figs.~7,11]{sahay2025foldtransversal};
    we instead prepare larger GHZ states that cover the footprint of the folded surface code.
\end{enumerate}
Thus, each cultivation requires 3 auxiliary LoPi layers:
    one to host the additional qubits of the self-dual code,
    and two for the GHZ states that measure the logical stabiliser.
We assume that our hybrid cultivation protocol performs similarly to that of Sahay et al.
These cultivated states are the input of our distillation factory,
which we describe next.

\subsection{Distillation Factory}
For the magic state factory, we implement the 8T-to-\textsc{ccz} factory in \cref{fig:CCZ}.
To provide a concrete runtime estimate, we assume an output LER of $10^{-7}$ for T-state cultivation. Under 8T-to-\textsc{ccz} distillation, this corresponds to a \textsc{ccz} error rate of
\begin{equation} \label{eq:pL_ccz}
    p_{\mathrm{L},\CCZ} = 28\times(10^{-7})^2 = \expo{2.8}{-13}.
\end{equation}
This assumed cultivation error rate has been shown to be sufficient for large-scale applications such as factoring 2048-bit RSA integers \cite{gidney2025factor}. However, the required cultivation error rate is application dependent, and determining an appropriate target generally requires a case-by-case analysis of the algorithm and its overall error budget.
Note that \cref{eq:pL_ccz} counts only the errors of the input T states.
The logical errors of the eight patches during the distillation circuit are not included:
with the memory error rates of \cref{sec:LER_results} at the effective distance 23 (3 to \expo{4}{-13} per patch per $d$ rounds, counting both error types) they amount to a few times $10^{-12}$ over the circuit layers that follow cultivation. This is a rough estimate, which neglects both the noise added by the transversal gates and the fact that part of these errors is detected by the distillation checks, but it indicates that at this distance the Clifford part of the factory, not cultivation, sets the \textsc{ccz} error rate.

\subsection{Time cost estimate}
\subsubsection{Fold-transversal cultivation \label{app:fold_transversal_cultivation}}
We estimate the mean time $T_\text{cul}$ to prepare eight T states by classical Monte Carlo simulation of a 24-layer factory.
We pack up to $\lfloor d_\text{eff}/3 \rfloor$ distance-3 or $\lfloor d_\text{eff}/5 \rfloor$ distance-5
attempts along each shared patch diagonal (the conservative choice),
and allow at most 19 states in preparation or storage (which we find as optimal).
Failed attempts restart as resources allow, and auxiliary layers are reused after the logical checks.
We extract survival fractions $f_i$ from \cite[Fig.~17b]{sahay2025foldtransversal}
and the final survival fraction $f_M \approx 0.22$ at LER \num{1e-7} from the paper's raw data.
Assuming growth to $d=27$, eight circuit layers per $T_\text{stab}$ interval,
and neglecting rearrangement time and additional noise on waiting patches,
$10^4$ simulated batches give
\begin{equation}
T_\text{cul} \approx 37 T_\text{stab}. \label{eq:mean_duration_cultivate_8_t_states}
\end{equation}

The above estimate assumes uniform depolarising noise of strength $10^{-3}$ on every operation~\cite[\S III.A]{sahay2025foldtransversal}. Our noise sets (\cref{tab:ler_noise_set}) are of a different kind: the two-qubit gate errors are \expo{1.5}{-3} for the \textsc{cz} + H set and \expo{3}{-3} for the \textsc{cz} + \textsc{cnot} set, shuttling adds \expo{3}{-4} per edge travelled, and the errors are predominantly of $Z$ type. These sets were chosen so that the memory performance matches that of uniform depolarising noise at $10^{-3}$ ($\Lambda \approx 10$, \cref{sec:LER_results}), but this equivalence has been established for memory only. It need not carry over to cultivation, which is predominantly postselection-based: its discard rate, and hence its spacetime volume, depends on the total error probability of the circuit and not on $\Lambda$. We have not simulated the cultivation protocol under our noise sets and leave this for future work.

The estimate also imports the cost of cultivation from the defect-free case, which is a simplification. The early stage of the protocol can typically be placed on a defect-free part of a patch, but the larger code into which the state is subsequently grown will in general contain defects, and neither Sahay et al.~\cite{sahay2025foldtransversal} nor the Snakes and Ladders analysis of \cref{app:defects} covers postselected cultivation on such a patch. A full simulation of cultivation in the presence of defects is a topic for future work.

\subsubsection{Distillation}
Our distillation circuit comprises 6 transversal \textsc{cnot} layers
and one classically controlled S-gate layer.
Recall from \cref{sec:lpip} that $r_\text{trans}$ is the number of code cycles at each time slice.
Overall, the runtime of the \textsc{ccz} factory is given by
\begin{align}
T_{\ket{\CCZ}}
&=T_\text{cul}
+6 T_\text{\CNOT}
+ T_\text{meas}
+ T_\text{react}
+7 r_\text{trans} T_\text{stab}
\notag \\
t_{\ket{\CCZ}}
&=T_{\ket{\CCZ}} / T_\text{stab} \notag \\
&\approx 40 +7 r_\text{trans}, \tag{\cref{eq:t_ccz} repeated}
\end{align}
where in the last line we have used \cref{eq:mean_duration_cultivate_8_t_states}
and \cref{sec:arch} for the other durations.

\subsubsection{Original and fold-transversal cultivation}
It is worth seeing how much \cref{eq:mean_duration_cultivate_8_t_states}
would change if we used original~\cite{gidney2024magic}
instead of fold-transversal~\cite{sahay2025foldtransversal} cultivation.
Thus, we repeat the simulation of \cref{app:fold_transversal_cultivation};
all parameters are kept the same, except we use
    the original protocol's
        circuit depths,
        survival fractions~\cite[Fig.~15 right]{gidney2024magic},
        and final survival fraction $f_M \approx0.034$.
We also assume one LoPi layer per attempt before the final logical check, and allow at most 39 states in preparation or storage (which we find as optimal). We assume that whether the colour code escapes into the unfolded or folded surface code
makes no difference to time cost.
Over $10^4$ independent batches we find $T_\text{cul}\approx 69T_\text{stab}$.
This would then change \cref{eq:t_ccz} to $t_{\ket{\CCZ}} =72 +7 r_\text{trans}$
which is a $1.59 \times$ increase at our chosen value of $r_\text{trans} =2$.

\section{Bridges} \label{app:transversal_PM}
In \cref{sec:transversal_PM}, we presented an efficient way to perform inter-stack logical operations and S and H gates via a \textit{bridge} gadget.
Here, in \cref{app:PM_fault_tolerance} we justify the fault tolerance of a general bridge,
and in \cref{app:details_of_a_simple_example} we outline a simple example bridge.

\subsection{Fault tolerance} \label{app:PM_fault_tolerance}
The bridge gadget inherits its fault tolerance from lattice surgery:
its height and width (as a spacetime object)
suppress physical timelike and spacelike errors,
respectively.
Concretely, its height and width should be $d$ to make its fault distance $d$.
When the bridge acts solely on compute patches,
this is straightforward because the patches themselves are width $d$.
The case for a hybrid bridge acting on both the memory and compute regions,
e.g.\ in \cref{fig:memory_compute_bridge}, is less straightforward:
each memory port (of width $d_\text{in}$)
must be attached to the rest of the bridge by a merge held
for $d$ rounds to suppress timelike logical measurement errors to distance $d$,
as is done in Low et al.~\cite[Fig.~18]{low2026denser}.

The only exception to the width requirement is
for outer code stabiliser measurements in the memory region:
such bridges can afford to have a smaller width of $d_\text{in}$,
suppressing logical measurement errors to only distance $d_\text{in}$,
leaving the outer code to handle higher-weight errors.
However, these bridges still need a height (i.e.\ temporal distance)
of $\alpha_b d_\text{in}$ where $\alpha_b \ge 2$ to suppress \emph{logical hook errors};
these are described in more detail for the simple example below.

Note that whether logical measurement errors are time- or spacelike
depends on the bridge's spacetime orientation.
If timelike, then the logical hook errors are spacelike,
and vice versa.

\subsection{Details of a simple example \label{app:details_of_a_simple_example}}
\begin{figure}
    \centering
    \includegraphics[width=\linewidth]{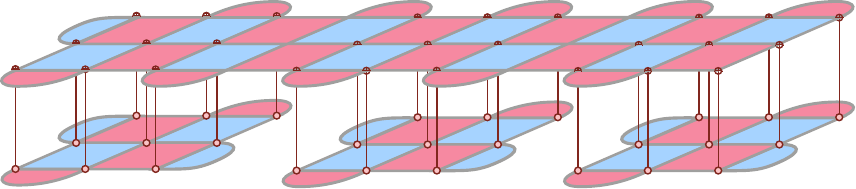}
    \caption{$Z$ parity measurement gadget. A rectangular \emph{Z bridge} patch (top layer) is placed above the targeted square logical patches (bottom layer).
    The bridge patch is a logical cat state pre-prepared via lattice surgery;
    before the lattice-surgery splits,
    transversal \textsc{cnot}s (vertical links) are applied between the bridge and each square patch, with the patches as controls and the bridge as target.
    A destructive $Z$-basis readout of the bridge then yields the desired outcome.
    An $X$ parity measurement is performed analogously by swapping initialisation and measurement bases, and the transversal \textsc{cnot} orientation.}
    \label{fig:transversal_PM}
\end{figure}

A simple example of a bridge is
a logical cat state prepared by initialising $\ket{0_\mathrm{L}}^{\otimes n}$ and measuring the $n -1$ logical stabilisers $(X_i X_{i+1})_\mathrm{L}$.
This bridge can be used to measure $Z_\mathrm{L}^{\otimes n}$ when all measured patches are of the same size.
Note its lattice-surgery splits and transversal \textsc{cnot}s act on different physical qubits, hence trivially commute;
each split can thus be delayed to occur simultaneously with output-port measurement.
With this interpretation we call such a bridge a \emph{Z bridge} since
the procedure resembles a linear bridge-like structure; see \cref{fig:transversal_PM}.
At the microscopic level, a Z-bridge PM is performed as follows:
\begin{enumerate}
    \item initialise a rectangular patch in a workspace layer, with all data qubits in the $\ket{0}$ state;
    \item measure the bridge stabilisers for $r_\text{prep}$ rounds,
    where $r_\text{prep}$ is greater than the minimum distance of any measured patch;
    \item apply transversal \textsc{cnot}s between the data qubits of the bridge and the square patches;
    \item immediately measure the physical qubits of the bridge in the $Z$ basis.
\end{enumerate}
An \emph{X bridge} is the analogous bridge for measuring $X_\mathrm{L}^{\otimes n}$,
obtained by swapping initialisation and measurement bases, and orienting the \textsc{cnot}s in the opposite direction.

For the rest of this subsection,
we elaborate on the two types of logical error a Z bridge suffers from
when used to measure a Z-type stabiliser of the outer code for quantum memory.

\subsubsection{Logical hook errors \label{app:logical_hook_errors}}
\begin{figure}
    \centering
    \includegraphics[width=\linewidth]{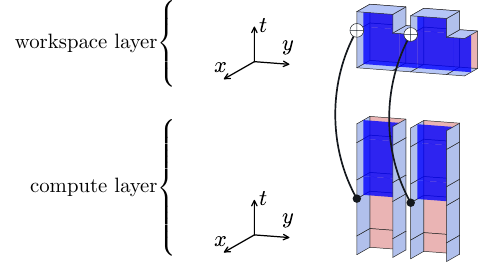}
    \caption{An example of a logical hook error from a bridge that measures $Z_\mathrm{L}^{\otimes 4}$.
    Only one end of the bridge is shown.
    The blue correlation surface shows that one timelike logical error in the workspace layer
    (at the cutaway)
    equals two spacelike logical errors in the compute layer.
    Each curved line represents a transversal logical \textsc{cnot}.
    }
    \label{fig:logical_hook}
\end{figure}

Let us first focus on the logical $Z$ errors.
These are timelike chains of $Z$ errors
spanning the height of the bridge,
and terminating at a spatial coordinate $P$ that is not inside an output port. After the transversal \textsc{cnot}, such a chain, of length $\mathbin \ge r_\text{prep}$, is equivalent to a logical $Z$ error on all output ports sitting on one side of $P$;
we can thus interpret it as a \emph{logical hook error}.
See \cref{fig:logical_hook} for an example.
This shows that a Z bridge measurement has a $Z$-fault distance of $r_\text{prep}$.

Since the bridge acts on memory patches (of reduced distance $d_\text{in}$, see \cref{app:yoked_memories}),
we are at risk of logical hook errors that affect multiple inner patches of the concatenated memory,
which the outer code cannot detect.
To suppress them,
we set $r_\text{prep} =\alpha_b\,d_\text{in}$ with $\alpha_b \ge 2$ or 4,
depending on whether there are 2 or 4 output ports on one side of $P$.
Note logical hook errors are not unique to the bridge;
they are experienced and suppressed similarly in the pure lattice-surgery implementation~\cite[Fig.~3]{gidney_yoked_2025}.

\subsubsection{Logical measurement errors \label{sec:logical_measurement_errors}}
We next consider logical X errors, which flip the outcome measured by the bridge.
These are spacelike chains of X errors spanning the width of the bridge;
such a chain has length $\mathbin \ge d_\text{in}$ for bridge width $d_\text{in}$
and leaves no residual error on any measured patch given the orientation of the transversal \textsc{cnot}s.
This shows that the $X$-fault distance of the Z bridge is $d_\text{in}$.
The bridge width need not exceed $d_\text{in}$ since this type of error can be detected by the outer code.

\section{Transversal yoked memories} \label{app:yoked_memories}

Instead of using the standard surface code everywhere in the device, it is customary \cite{gidney2025factor, low2026denser, webster2026pinnaclearchitecturereducingcost} to make use of a more compact code for qubits left in memory. In this paper, we resort to the 2D yoked surface code \cite{gidney_yoked_2025}, and show in this section how it fits in the Looped Pipeline architecture.

While Ref.~\cite{gidney_yoked_2025}'s initial proposal embeds the yoked memory in a strictly 2D device, the Looped Pipeline architecture enables the use of a 3D lattice with long-range transversal gates along the $z$-direction. We will show in the rest of this section that this makes the yoked memories up to $\times 3.3$ more compact than normal surface codes at a target LER of $10^{-14}$ per logical qubit per stabiliser cycle (against $\times 2.9$ for the strictly 2D, lattice-surgery-based implementation of Ref.~\cite{gidney_yoked_2025} under the same noise model and decoding strategy).

\subsection{2D yoked surfaces}

The 2D yoked surface code is a hierarchical code, where an $\llbracket n^2, n^2 - 4n + 2, 4\rrbracket$ parity check code is concatenated on top of inner surface code patches. The outer code is chosen to be high-rate yet low-distance. The error correction power of the concatenated structure is then boosted by the use of the decoder confidence score of the inner surface codes. Similarly to the decoder switching picture \cite{toshio2025decoderswitchingbreakingspeedaccuracy}, instead of simply extracting a correction for every inner surface code, one can measure how confident the decoder is with its computed correction. This soft information can be passed to the outer code, to improve its decoding.

Yoked surface codes are simply implemented by measuring $X$ or $Z$ logical parities over the inner surface code patches. In the original implementation of Ref.~\cite{gidney_yoked_2025}, these are measured via lattice surgery and patch rotations, a procedure that requires a considerable number of stabiliser cycles. For instance, for a $16\times 16$ 2D yoked surface code, a single round of syndrome extraction takes 404$d$ stabiliser cycles of the inner codes. While this does not directly slow down the computation as it only concerns the memory qubits, it leaves more time for errors to accumulate before they are caught by the outer code. Additional errors may also be left undetected if a logical qubit is extracted out of memory before all outer checks are performed (or one may have to wait up to $404d$ rounds to mitigate this effect).

\subsection{Resource estimation} \label{app:yokes_resource_estimation}

\begin{figure}
    \centering
    \includegraphics[width=\linewidth]{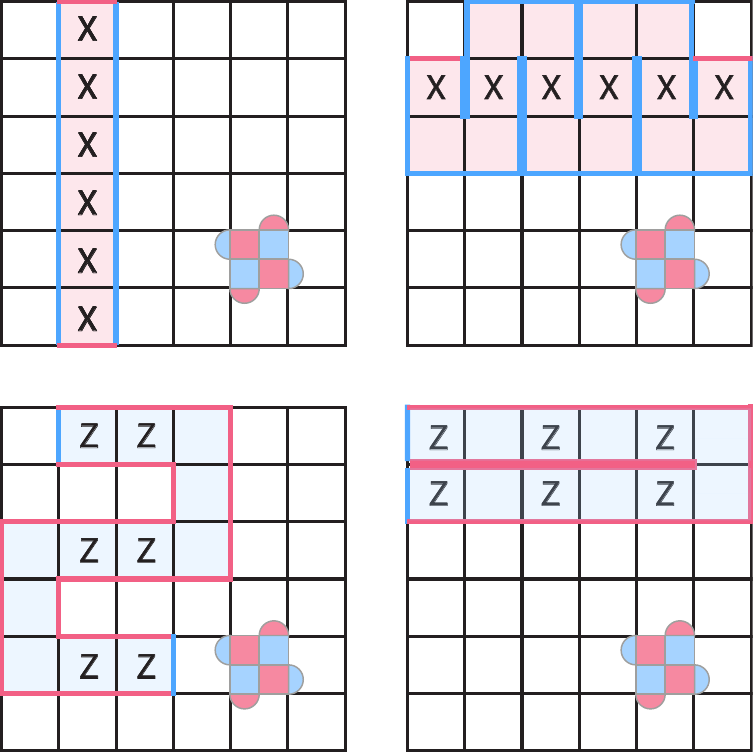}
    \caption{Yoked measurements strategy. Each square represents a $d_\text{in} \times d_\text{in}$ surface code patch, whose orientation is shown with a small $3\times 3$ patch. Altogether, they form a 2D yoked surface code. There are four kinds of outer code checks:
    row and column $X$ checks, and bi-row and bi-column $Z$ checks.
    Each check can be measured effectively transversally
    using an \emph{X or Z bridge} (\cref{app:details_of_a_simple_example}),
    prepared in another layer for $\alpha_b d_\text{in}$ stabiliser cycles.
    The X and Z bridges are shown in faded red and blue, respectively.
    Each must snake to match the boundaries of the measured patches.}
    \label{fig:yoked_measurements}
\end{figure}

However, by making use of the gadget presented in \cref{sec:transversal_PM}, it becomes extremely convenient and compact to measure the yoke checks. This reduces the yoked syndrome extraction from $404d$ to $10\alpha_b d_\text{in}$ stabiliser cycles for a memory layer with its own workspace (with $\alpha_b$ defined below), i.e.\ ${\sim}40\times$ shorter for $\alpha_b = 1$ and ${\sim}10\times$ for $\alpha_b = 4$. This is illustrated in \cref{fig:yoked_measurements}. Here snake-like bridges are placed above square inner patches to measure the yoke checks. In some cases they have to take wiggly shapes such that the longer logical operator of the bridge is aligned with the correct logical operators of the inner patches. Bridges measuring different checks of the same kind can operate in parallel as long as they do not spatially overlap, so the four check families are measured in sequential slots: the column-like $X$ checks can all be measured in parallel in one slot, while the row-like $X$ checks take three slots as the bridge is three times wider. Similarly the bi-column and bi-row $Z$ checks respectively take up four and two slots. During each slot, the bridge is initialised, undergoes $r_\text{prep}=\alpha_b d_\text{in}$ rounds of syndrome extraction, is then coupled to the inner patches through a single layer of parallel transversal \textsc{cnot}s, before being finally measured out. Putting all slots together, a full round of outer-code syndrome extraction takes $r_1 = 10\alpha_b d_\text{in}$ cycles in our simulations. Note that each inner patch is only touched for a single stabiliser cycle per check it supports: the remaining cycles of a slot are spent making the bridge itself fault tolerant, and run concurrently with the inner patches' normal syndrome extraction. Because the bridge-patch coupling is a single transversal layer, the gadget of \cref{sec:transversal_PM} also does not introduce physical hook errors: there is no multi-round ancilla path through which a single fault could spread onto two data qubits of an inner patch. Logical hook errors however may be introduced, as explained in \cref{app:transversal_PM}. The rate at which they are suppressed is controlled by $\alpha_b$: asymptotically the full distance $d_\text{out}\,d_\text{in}$ of the concatenated code is only achieved when $\alpha_b=d_\text{out}$. Whether smaller values suffice in practice is non-trivial. Ref.~\cite{chen2026hierarchicallogicalprocessorrotated} uses $\alpha_b = 1$, supported by numerical simulations, but they do not investigate distances so large that rare logical hook errors would potentially arise and corrupt the logical state. We therefore report results for both $\alpha_b = 1$ and $\alpha_b = d_\text{out} = 4$.

Using this method, we aim to estimate the resource savings enabled by the yoked memories compared to standard surface codes under the noise model given in \cref{tab:ler_noise_set}. Everything is here based on the CSS surface code. Relevant parameters are the distance $d_\text{in}$ of the inner surface codes, the width $w$ of the outer code (with $n_\text{yokes} = w^2$ inner patches), and the number $r_1$ of inner code stabiliser cycles per round of outer-code syndrome extraction (which is set to $10\alpha_b d_\text{in}$). We simulate the scheme by adapting the hierarchical soft-output pipeline of Ref.~\cite{chen2026hierarchicallogicalprocessorrotated}, which measures yoke checks with transversally coupled ancilla patches closely analogous to our bridges. The full procedure, together with the checks we performed to validate it, is detailed in \cref{app:yoked_simulation}. For simplicity, we here do not make use of decoder switching (\textit{i.e.} switching to Tesseract) but expect this could naturally be added to the decoding pipeline. Using the obtained data, we can extract an extrapolation for the LER \textit{per logical qubit per stabiliser cycle} of the yoked memory. For instance, for $w=16$:
\begin{equation}
    P_{\mathrm{L},\text{yokes}} = r_1^{2.45} \; 50.6^{-d_\text{in}} \, / \, 11.7
    \label{eq:yoked_extrapolation}
\end{equation}
The exponent of the round overhead $r_1$ is fitted rather than fixed ($r_1$ is artificially increased by adding idling rounds between the yoke checks): its value $2.45 \pm 0.03$ is close to, but below, the cubic exponent expected from the path-counting arguments laid out in Ref.~\cite{gidney_yoked_2025} for a distance-4 outer code. The constants are fitted independently for each outer-code width $w$; the full table is given in \cref{app:yoked_simulation}.
Similarly, we obtain for a normal rotated surface code:
\begin{equation}
    P_{\mathrm{L},\text{1 SC}} = 2.97^{-d} \, / \, 17.2
\end{equation}
The fact that $50.6 \approx 2.97^{3.6}$ is consistent with a distance boost close to 4 when upgrading a normal surface code to a yoked memory. Constants for the other outer-code widths are given in \cref{app:yoked_simulation}.

We re-simulate the lattice-surgery-based yokes of Ref.~\cite{gidney_yoked_2025} under the same noise model and with the same two-level decoding strategy: each inner patch is decoded alone with correlated matching, and its complementary gap then weights the outer-code decoding (\cref{app:yoked_simulation}). This gives $\lambda = 61.5 \pm 8.9$ at $w = 16$, against $50.6 \pm 1.0$ for our transversal scheme (where $\lambda=\sqrt{\Lambda}$ is the per-unit-distance suppression factor). Lattice surgery thus retains a moderately stronger error suppression per unit of inner distance, but this is outweighed by the round-overhead prefactor --- $(404d)^3$ for lattice surgery against $r_1^{2.45}$ with $r_1 = 10\alpha_b d_\text{in}$ using transversal gates. The resource savings thus come from shorter yoke cycles, which leave less time for errors to accumulate. Note however that the $10\alpha_b d_\text{in}$ rounds were evaluated in the case where every memory layer has its own workspace layer dedicated to yoke measurements. While this speeds up the outer code syndrome extraction, thus reducing the LER, it also increases the resource overhead. Rather, since the transversal gates are long-range along the $z$-direction, a single workspace layer can be time-shared between $m$ memory layers, at the cost of lengthening the yoke cycle to $r_1 = 10\alpha_b d_\text{in}\,m$.

\begin{figure}
    \centering
    \includegraphics[width=\linewidth]{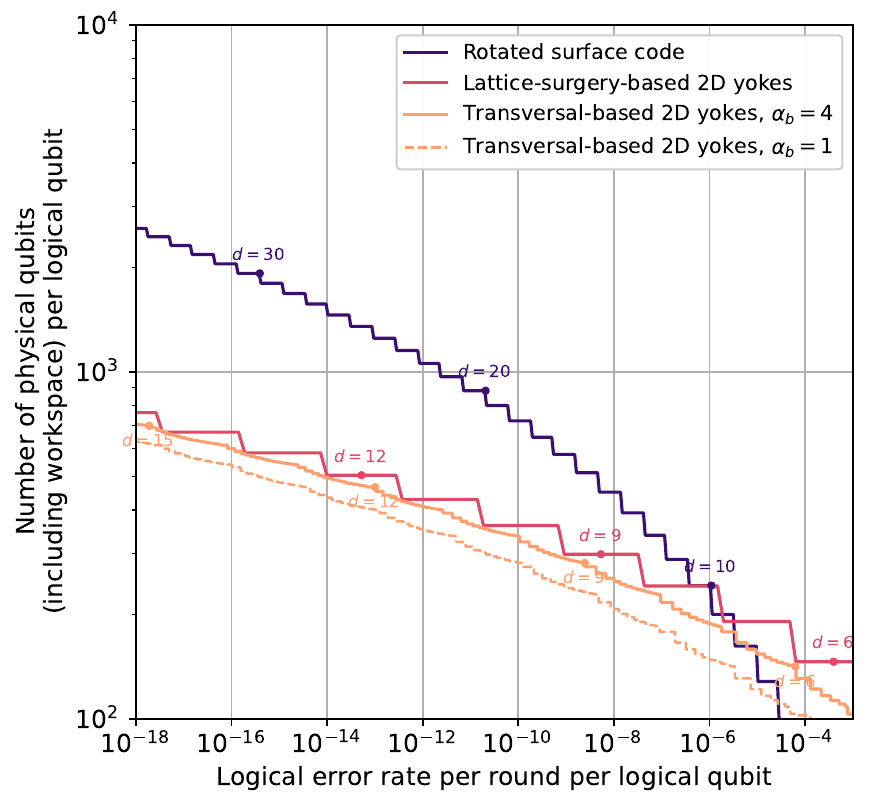}
    \caption{Resource savings enabled by the 2D yoked memories under the noise model of the CSS surface code given in \cref{tab:ler_noise_set}, each scheme at its most space-efficient configuration. The number of physical qubits per logical qubit (including workspace for yoke measurements) is plotted against the logical error rate per logical qubit per stabiliser cycle. Steps mark integer inner-code distances, a few of which are annotated. The darkest line corresponds to a regular rotated surface code. The pink line is the lattice-surgery-based yoked memory of Ref.~\cite{gidney_yoked_2025} at outer width $w=16$ ($r_\text{yokes} = 404d$ schedule, 33 workspace patches). The lightest lines show our transversal-gate-based yoked memory, for bridge preparation times $r_\text{prep}=d_\text{in}$ ($\alpha_b = 1$) (dashed) and $r_\text{prep}=4d_\text{in}$ ($\alpha_b = 4$) (solid). The outer width and the number $m$ of memory layers sharing one workspace layer of snake bridges are optimised over $w \in \{4, 8, 12, 16\}$ and $m \le 60$ (optimum at $w = 16$ with $m = 5$--$27$).}
    \label{fig:compare_yokes}
\end{figure}

With these extrapolations, we were able to investigate the low-logical-error regime and obtain \cref{fig:compare_yokes}. The $y$-axis corresponds to the number of physical qubits (including workspace for yoked measurements) per logical qubit, while the $x$-axis is the LER \textit{per logical qubit per stabiliser cycle}. Each scheme is shown at its optimal configuration under our noise model. The lattice-surgery-based yokes use the $w=16$ outer code with $r_\text{yokes}=404d$, the syndrome-extraction schedule of Ref.~\cite{gidney_yoked_2025}, and its associated workspace of 33 extra patch locations ($w=16$ is also the width that minimises its overhead). For the transversal yokes, one can optimise over the outer width and the number $m$ of layers per workspace to minimise the resource overhead. The plotted curves are this optimum at each target LER, over the simulated widths $w \in \{4, 8, 12, 16\}$ (each with its directly fitted constants of \cref{app:yoked_simulation}) and up to $m = 60$ memory layers per workspace, for $\alpha_b = 1$ (dashed) and $\alpha_b = 4$ (solid). For $\alpha_b = 4$ we reuse the constants fitted at $\alpha_b = 1$ and only lengthen the yoke cycle to $r_1 = 40 d_\text{in}\,m$. This is validated in \cref{app:yoked_simulation}. For both values, the optimum always sits at $w = 16$ \textit{i.e.} the same value as for lattice surgery, with between 5 and 27 memory layers sharing each workspace layer. The corresponding yoke cycles reach ${\sim}300\,d_\text{in}$ for $\alpha_b = 1$ and ${\sim}1100\,d_\text{in}$ for $\alpha_b = 4$, comparable to or longer than the $404\,d_\text{in}$ of lattice surgery. All the extra qubits of the bridges are accounted for in the workspace layer, which spans $(w+1)\times(w+1)$ patch footprints for a $w \times w$ memory: the snake-like bridges wrap around the checks they measure, extending one patch beyond the memory footprint (see \cref{fig:yoked_measurements}). Between $10^{-16}$ and $10^{-10}$, the transversal yokes then require $0.74$--$0.90\times$ the physical qubits of the lattice-surgery yokes for $\alpha_b = 1$, and $0.84$--$1.00\times$ for $\alpha_b = 4$. Again, this advantage relies on amortising the workspace across layers, which would be unavailable without the 3D effective lattice enabled by LoPi, at the cost of increasing the time for yoked syndrome extraction.

As a concrete operating point, a LER of $10^{-14}$ per logical qubit per cycle is reached for $\alpha_b = 1$ with $d_\text{in}=12$ inner patches, in a register of eight $w=16$ memory layers ($1552$ logical qubits) sharing one workspace layer, for about $510$ physical qubits per logical qubit --- against $580$ for the lattice-surgery yokes ($d_\text{in}=13$) and $1680$ for the plain rotated surface code ($d=28$), \textit{i.e.} savings of ${\sim}\times 3.3$ and ${\sim}\times 2.9$ over the surface code respectively. For $\alpha_b = 4$, the same target requires $d_\text{in} = 13$ in a register of ten $w = 16$ layers ($1940$ logical qubits) sharing one workspace, for about $580$ physical qubits per logical qubit (${\sim}\times 2.9$), on par with lattice surgery. Finally, we note that a logical qubit extracted out of memory before the end of a yoke cycle is temporarily only protected by its inner code; with our scheme this exposure window is at most $r_1 = 10\alpha_b d_\text{in}\,m=960$ cycles at the $\alpha_b = 1$ operating point ($m = 8$), five times shorter than the $404\,d_\text{in} = 5252$ cycles of the lattice-surgery implementation, but $5200$ cycles at the $\alpha_b = 4$ one ($d_\text{in} = 13$, $m = 10$), comparable to lattice surgery. A memory layer with its own workspace brings it back down to $10\alpha_b d_\text{in}$ cycles, ${\sim}10$--$40\times$ shorter than lattice surgery, at a higher qubit cost.

\subsection{Simulation of the yoked memories} \label{app:yoked_simulation}

This section details the numerical simulations behind the extrapolations of the previous subsection. Both yoked memories are simulated with the same two-level, soft-output decoding strategy: each inner patch is decoded alone with correlated matching, which returns its predicted logical outcome together with a confidence score, the complementary gap, and the outer code is then decoded by matching with each inner outcome weighted according to its gap. The lattice-surgery and transversal pipelines differ in how the yoke measurements are modelled and in how the gaps are turned into matching weights. For simplicity, no decoder switching (\textit{i.e.} switching to Tesseract) is used in this section.

\subsubsection{Surface-code and lattice-surgery baselines}

The rotated-surface-code baseline is obtained from single-patch memories with noiseless time boundaries and $10d$ noisy stabiliser cycles, for $d = 4$--$9$, tracking $X_\mathrm{L}$ and $Z_\mathrm{L}$ in separate circuits. Combining both per-cycle error rates gives $P_{\mathrm{L},\text{1 SC}} = 2.97^{-d}/17.2$ ($\lambda = 2.97 \pm 0.07$).

For the lattice-surgery yokes, we use the two-level gap simulation of Ref.~\cite{gidney_yoked_2025}, using the two-tier strategy described above. The outer code is sampled at $w = 16$ over ten rounds of yoke checks, spaced by $r = 50d$, $100d$ and $200d$ cycles. A patch failure between two consecutive rounds of checks flips the checks containing that patch (a spacelike edge of the outer decoding graph), while an erroneous yoke-check measurement flips that check in a single round (a timelike edge). For each edge, the logical outcome and its gap are drawn from the single-patch histograms of the baseline memories above, extrapolated to the spacetime extent of the edge. The lattice-surgery circuits that measure the yoke checks are not simulated themselves. The LER per patch per cycle is fitted to the form
\begin{equation}
    P_\mathrm{L} = r^{\,a-1}\, n^{\,b-1}\, \lambda^{-d} / C,
\end{equation}
with the exponents fixed to their path-counting values for a distance-4, two-dimensional outer code ($a = 4$, $b = 2$) \cite{gidney_yoked_2025}, and $(\lambda, C)$ obtained from an error-count-weighted linear regression against $d$. The $n^{b-1} = n$ factor reflects that the number of patch-failure pairs which a distance-4 outer code can confuse grows as $n^2$ across the code, i.e.\ as $n$ per patch. The fit itself yields a rate \emph{per patch} per cycle. Its failure rate \textit{per logical qubit} per cycle is $n/k$ times this per-patch rate ($n/k \approx 1.3$ at $w = 16$). The lattice-surgery round overhead is $r = 404d$ for the $w=16$ schedule used in \cref{fig:compare_yokes}. Per-shot failure probabilities are converted to per-cycle rates through $q = 1 - (1-P)^{1/R}$ over $R$ cycles. A fit of the unsaturated points ($d = 7$--$9$) gives $\lambda = 61.5 \pm 8.9$ and $C = \expo{3.6}{4}$.

\subsubsection{Transversal yokes}

For the transversal yokes we use the two-level soft-output (SO) pipeline of Ref.~\cite{chen2026hierarchicallogicalprocessorrotated}, whose ancilla-bus yoke measurements are the closest published analogue of our bridge gadget. It departs from the gap simulation in two ways. First, each yoke measurement is an explicit bridge error channel, whose outcome and gap are drawn from a circuit-level simulation of a bridge (bus) memory ($d = 3$--$7$); together with the single-patch histograms, it forms the \emph{level-0 reference}. Second, the decoder converts each gap $g$ (in decibans) into an error probability $p(g) = \min(0.5,\, f \cdot 10^{-\beta g/10})$ instead of using it directly as a matching weight. An error-count-weighted fit of this ansatz to our single-patch histograms gives $(f, \beta) = (0.57, 0.68)$, against $(0.5, 0.9)$ for the uniform depolarising noise of Ref.~\cite{chen2026hierarchicallogicalprocessorrotated}. It overestimates the rare failures at large gap by up to $2\times$, which is conservative.

\begin{figure*}[t]
    \centering
    \includegraphics[width=.6\textwidth]{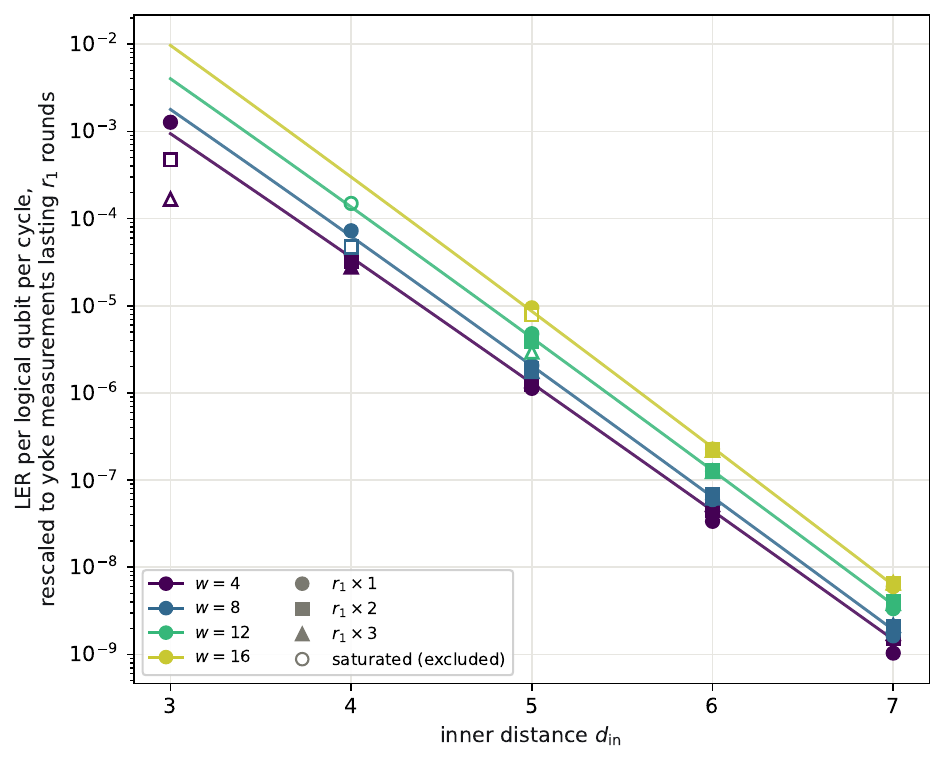}
    \caption{Level-1 soft-output fits behind the constants table, under the CSS noise model of \cref{tab:ler_noise_set}. The logical error rate per logical qubit per cycle is plotted against the inner distance for the four outer-code widths (colours). The round exponent $r_\text{exp}$ (see \cref{eq:trans_yokes_fit}) is obtained by artificially extending the yoke extraction rounds ($r_1$ multiplied by $s\in\{1,2,3\}$), which the markers distinguish. Every point is rescaled by $(1/s)^{r_\text{exp}}$ so that all series of one width collapse onto the same line. Hollow markers are saturated points (per-shot failure probability $P_\mathrm{L} > 0.8$), excluded from the fits.}
    \label{fig:snake_lv1_fits}
\end{figure*}

At level 1, the yoked memory is simulated at the abstract level on our snake schedule. Each bridge carries the spacetime volume of its check family (bridge lengths $w$, $3w-2$, $5(w/2-1)+2$ and $2w-2$ patch-areas for the column-$X$, row-$X$, bi-column-$Z$ and bi-row-$Z$ checks, each alive for $d_\text{in}$ cycles), obtained by extrapolation of the level-0 references (similarly to the lattice surgery case), and the inner patches idle for $r_1 = 10\alpha_b d_\text{in}$ cycles per outer round. The transversal \textsc{cnot}s themselves carry no separate error channel. Since the round exponent is fitted rather than fixed, we also simulate schedules with $r_1$ multiplied by a factor 2 or 3, and fit
\begin{equation} \label{eq:trans_yokes_fit}
    \log_{10} P_\mathrm{L} = r_\text{exp} \log_{10} r_1 - d \log_{10} \lambda - \log_{10} C ,
\end{equation}
independently for each outer-code width $w \in \{4, 8, 12, 16\}$, over $d = 3$--$7$ (\cref{fig:snake_lv1_fits}). As in the gap simulation, a shot fails when any of the $k$ logical observables flips during ten outer rounds; points whose per-shot failure probability exceeds $0.8$ are saturated thus excluded.
\begin{center}

\begin{tabular}{c ccc}
\toprule
$w$ & $r_\text{exp}$ & $\lambda$ & $C$ \\
\midrule
4  & $2.07 \pm 0.02$ & $38.2 \pm 0.4$ & $63 \pm 5$ \\
8  & $2.38 \pm 0.02$ & $44.0 \pm 0.5$ & $72 \pm 7$ \\
12 & $2.45 \pm 0.02$ & $46.2 \pm 0.7$ & $37 \pm 4$ \\
16 & $2.45 \pm 0.03$ & $50.6 \pm 1.0$ & $12 \pm 2$ \\
\bottomrule
\end{tabular}

\end{center}
$\lambda$ rises from $38.2$ at $w = 4$ to $50.6$ at $w = 16$ and is still rising, a finite-size effect of the outer code. \cref{eq:yoked_extrapolation} quotes the $w = 16$ constants, while \cref{fig:compare_yokes} and the operating point of \cref{app:yokes_resource_estimation} use the width of the layout under consideration. Drawing the bridge errors instead from the single-patch histograms at equal spacetime volume, the alternative model of Ref.~\cite{chen2026hierarchicallogicalprocessorrotated}, changes $\lambda$ by at most $2\%$ and $C$ by at most $25\%$.

\subsubsection{Validation} \label{app:yokes_validation}

We validated the pipeline in two ways. First, our build of the hierarchical decoder and samplers reproduces the published uniform-depolarising results of Ref.~\cite{chen2026hierarchicallogicalprocessorrotated} to within $0.5\sigma$. Second, we checked the extrapolation of the level-0 reference to our long snake bridges. The reference only contains a short bridge memory, of length $\ell_\text{ref} = 2$ patch-areas and simulated for $10d$ cycles, so a bridge of length $L$ alive for $T$ cycles is obtained by extrapolating it to the duration $L T / \ell_\text{ref}$, at equal spacetime volume. Compared with direct circuit-level simulations of the long bridges themselves ($L = 10$--$46$, $d \le 5$), the extrapolated reference reproduces their failure rates to $10$--$16\%$ at $d = 4$--$5$ (up to $41\%$ at $d = 3$ due to boundary effects), and their gap distributions to a total-variation distance of $0.07$--$0.25$. We fold the residuals into a multiplicative calibration of the bridge volumes, measured at $d = 3$--$5$; reusing the $d = 5$ values at larger $d$ is conservative, as the discrepancy shrinks with $d$. Removing all bridge noise lowers the $w = 8$ level-1 failure rates by only $6$--$29\%$, so the bridge model has a limited impact on the comparison with lattice surgery.

The soft-output approximation itself was tested in Ref.~\cite{chen2026hierarchicallogicalprocessorrotated} against a full circuit-level simulation of a $w = 8$ yoked memory on their own yoke measurement schedule, decoded hierarchically, under uniform depolarising noise. This validation confirms the validity of the method (bypassing the full circuit-level simulations with a soft-output simulation of the outer code) and we expect it not to be dependent on the noise model. Therefore we did not reproduce it in our case and leave this for future work. Note that in the scope of this approximation,
the level-1 model draws inner-patch and bridge failures independently from the level-0 reference, and therefore cannot represent logical hook errors, in which a chain of faults runs along a bridge for its whole lifetime. They are suppressed for $\alpha_b=4$ but may saturate the LER for $\alpha_b=1$.

\section{\label{app:adder} Compilation of the adder}
This appendix details the compilation summarised in \cref{sec:compile}: the adder blocks, the architecture model, why all the \textsc{Maj} blocks, and then all the \textsc{Uma} blocks, can run in parallel and the derivation of the latency. We detail the notation used in this section in \cref{tab:notation}.

\subsection{\label{app:adder_blocks} Adder blocks}

\begin{figure*}[t]
    \centering
    \includegraphics[width=0.8\textwidth]{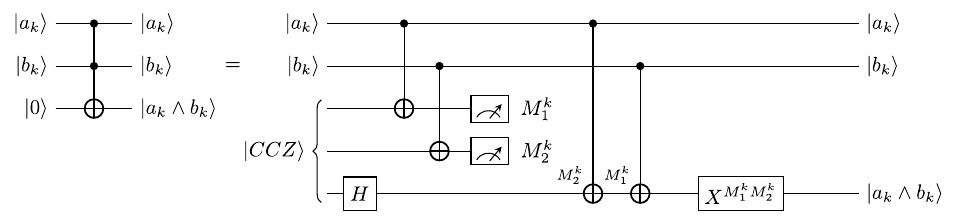}
    \caption{Teleportation of an AND gate from a \textsc{ccz} state using transversal operations. Note that the qubit holding the result is the third qubit of the resource state. The Hadamard on the third qubit is applied transversally as soon as the $\ket{\CCZ}$ state is ready, so the third patch can only take part in another transversal gate $t_H + r_\text{trans}$ cycles later.}
    \label{fig:and_trans}
\end{figure*}

The \textsc{And}$_k$ block teleports an AND gate from a $\ket{\CCZ}$ state, with the copies of $q$ and $i_k$ held in stack $k$ as inputs. The circuit is illustrated in \cref{fig:and_trans}, drawn here for the \textsc{Maj} block. For \textsc{And}$_k$, $(a_k,b_k)$ are replaced by $(q,i_k)$, and we denote by $\bar M_1^k$ and $\bar M_2^k$ the outcomes of the $Z$ reads of $A_1^k$ and $A_2^k$ (which play the roles of $M_1^k$ and $M_2^k$ in \cref{fig:and_trans}). To free the factory, the output of the third resource patch $A_3^k$ is then moved into a patch $i'_k$ prepared in $\ket{+}$, by applying $\CNOT(i'_k\to A_3^k)$ and reading $A_3^k$ in $Z$ with outcome $\bar M_3^k$. Unlike in the \textsc{Maj} block, the data-dependent corrections, $\CNOT(q\to i'_k)$ and $\CNOT(i_k\to i'_k)$, do not need to be parked in chimneys (\cref{subsubsec:chimney}). Indeed, the next $\ket{\CCZ}$ state only arrives $t_{\ket{\CCZ}}$ cycles later, so they are applied as soon as the outcomes are decoded. This leaves $i'_k$ holding $(q\wedge i_k)\oplus\pi_k$, where
\begin{align}
    \pi_k=\bar M_1^k\bar M_2^k\oplus\bar M_3^k
    \label{eq:pi}
\end{align}
is a bit flip known well before the \textsc{Maj} block starts. We keep it in the Pauli frame and, for simplicity of the notation, set $\pi_k=0$ in the rest of this appendix, so that $i'_k$ holds $q\wedge i_k$.

The goal of the \textsc{Maj}$_k$ block is to compute the carry when summing $i_k^{'}$ and $t_k$ knowing the carry $c_k$. It is based on the formula 
\begin{align}
    c_{k+1} = \text{MAJ}(i_k^{'}, t_k, c_k) 
    = c_k \oplus\left((c_k \oplus i_k^{'}) \land (c_k \oplus t_k) \right),
\end{align}
which explains the \textsc{Maj} circuit in \cref{fig:adder} (where each wire is labelled by the bit it holds). The circuit first forms $a_k=c_k\oplus i'_k$ and $b_k=c_k\oplus t_k$ in place with two \textsc{cnot}s controlled by $c_k$, computes $a_k\land b_k$ into a fresh qubit with an AND gate, and adds $c_k$ to it with a final \textsc{cnot}, which gives $c_{k+1}$.
 
Finally, the role of the \textsc{Uma} block is to uncompute the carry and return the sum of the bits. 
In \cref{fig:adder}, \textsc{Uma}$_k$ first applies $\CNOT(c_k\to c_{k+1})$, which turns $c_{k+1}$ back into $a_k\land b_k$. Then, it uncomputes this AND by a measurement, restores $i'_k$ with $\CNOT(c_k\to i'_k)$, and writes the sum bit $\text{sum}_k=c_k\oplus i'_k\oplus t_k$ into $t_k$ with $\CNOT(i'_k\to t_k)$. Finally, it uncomputes $i'_k=q\land i_k$, again by a measurement followed by a \textsc{cz} correction between $q$ and $i_k$.

For an adder modulo $2^N$, as in phase-gradient rotation, the top carry-out is discarded. The top block ($k=F-1$) then needs no \textsc{Maj}: its sum only costs two \textsc{cnot}s onto $t_{F-1}$, one from its carry-in and one from $i'_{F-1}$ (\cref{tab:gates}), which saves one $\ket{\CCZ}$ state and one link of each decision chain (\cref{app:serial}).

\subsection{\label{app:arch} Architecture and timescales}
For the compilation of the adder, we can focus on the compute region only. As explained in \cref{sec:arch}, we set $F = N$ to be able to process every bit in parallel. Here, we consider $F = 15$ stacks and their composition is given in \cref{tab:inventory}. Two short bridges connect neighbouring stacks, and their use is explained in \cref{app:copies}.

\begin{table}
\centering\scriptsize\setlength{\tabcolsep}{4pt}
\begin{tabular}{@{}rrl@{}}
\toprule
\multicolumn{2}{@{}c}{\makecell{Patches}} & Contents\\
$k\leq13$ & $k=14$ & \\
\midrule
12 & 12 & $\ket{\CCZ}$ factory\\
2  & 2 & \textsc{And} operands: the $q$ copy, the $i_k$ copy\\
3  & 3 & Adder operands: the carry-in $C_k$, $t_k$, $i'_k$\\
1  & 0 & near$_k$ (partner of far$_k$)\\
4  & 0 & \textsc{Maj} chimneys $(u_k,v_k)$, $(u'_k,v'_k)$\\
2  & 0 & \textsc{Uma} chimney $(p_k,p'_k)$\\
\midrule
\textbf{24} & \textbf{17} & \textbf{Per stack}\\
\multicolumn{3}{@{}l}{\textbf{In total, $14\times24+17=353$ patches}}\\
\bottomrule
\end{tabular}
\caption{Inventory of the patches of each stack, for the first $F-1=14$ stacks and for the top stack ($k=14$), which has no \textsc{Maj} block and therefore needs neither near$_k$ nor chimneys. Since each folded patch spans two layers, these stacks are composed of 48 and 34 layers, respectively. The bridges between neighbouring stacks are not included here. They would add up to four layers per stack.}
\label{tab:inventory}
\end{table}

We use the durations of \cref{sec:arch} with the following rules. Two transversal gates acting on the same patch must be separated by at least $r_\text{trans} = 2$ cycles (from the end of one gate to the start of the other). Reading out a patch that has just received a transversal gate may start immediately (no $r_\text{trans}$ added). A patch takes part in one gate at a time, while gates acting on disjoint pairs of patches of a stack are applied in parallel. Finally, a bridge-mediated PM between two stacks consists of a transversal $\textsc{cnot}$ followed by the readout of the bridge, and thus lasts $t_\textsc{cnot} + t_\text{meas} \approx 0.51$ cycles, provided the bridge was pre-prepared, after which the bridge is rebuilt over $d$ cycles.

\subsection{\label{app:parallelmaj} Parallel MAJ blocks}
In a naive compilation, each carry would wait for the decoded corrections of its AND gate and then be moved to the next stack. We detail below the two ingredients of \cref{sec:parallelmaj} that avoid this: the chimneys (\cref{subsubsec:chimney}) which let the gates proceed without waiting for the decoder, and the pre-shared pairs (\cref{app:copies}) which take the only inter-stack operation off the critical path.

Inside equations, a patch symbol stands for the bit it holds, and the registers $i'_k$ and $t_k$, which hold $a_k$ and $b_k$ (up to a bit flip) from step 2 to 7 and 2 to 9 respectively, are then called the $a$- and $b$-registers. For the carries however, we keep two distinct symbols. The carry $c_k$ is a bit (the carry into bit $k$ that the adder should compute) while $C_k$ is the patch that brings it into block $k$. For $k=0$, $C_0$ is a dedicated patch holding the input carry $c_0$ exactly ($\sigma_0=0$). For $k\geq1$, $C_k$ is the patch far$_{k-1}$, which holds $\varphi_{k-1}=c_k\oplus\sigma_k$, i.e.\ the carry $c_k$ up to a flip $\sigma_k$ that is only learnt later (\cref{eq:sigma}). 

In \cref{tab:gates} we give the list of gates performed in each step to help understand the compilation. It is important to stress that gates of block $k$ only act on stack $k$.

\begin{table*}[t]
\centering\scriptsize\setlength{\tabcolsep}{4pt}
\renewcommand{\arraystretch}{1.15}
\renewcommand{\nt}[1]{\parbox[t]{0.7\textwidth}{\raggedright #1\strut}}
\begin{tabular}{@{}ll@{}}
\toprule
Symbol & Meaning\\
\midrule
\multicolumn{2}{@{}l}{\textit{Data of block $k$}}\\
$a_k$, $b_k$ & \nt{\textsc{Maj} inputs, $a_k=c_k\oplus i_k^{'}$ and $b_k=c_k\oplus t_k$; the $a$- and $b$-registers hold $\tilde a_k=a_k\oplus\sigma_k$ and $\tilde b_k=b_k\oplus\sigma_k$}\\
$c_{k+1}$ & \nt{carry-out, $c_k\oplus a_kb_k$}\\
$\text{sum}_k$ & \nt{sum bit, $c_k\oplus i_k^{'}\oplus t_k$}\\
$i_k^{'}$ & register holding $q \land i_k$ after the AND \\
$i_k$ & angle bit, copied from memory\\
$c_k$& carry into bit $k$\\
$t_k$& phase-gradient register bit\\
\midrule
\multicolumn{2}{@{}l}{\textit{Patches of block $k$}}\\
$A_1^k,A_2^k,A_3^k$ & \nt{factory output patches, holding the $\ket{\text{AND}}$ resource states, with unknowns $x_k,y_k$: $A_1^k=x_k$, $A_2^k=y_k$, $A_3^k=x_ky_k$}\\
$(u_k,v_k)$, $(u'_k,v'_k)$ & \nt{the two chimneys, sharing the bits $j_k$ and $j'_k$ respectively} \\
near$_k$, far$_k$ & \nt{pre-shared pair: near$_k$ in stack $k$, far$_k$ in stack $k+1$; $\varphi_k$ is the value far$_k$ holds}\\
$C_k$ & \nt{patch holding the carry-in of block $k$: patch $C_0$ holding $c_0$ for $k=0$, and patch far$_{k-1}$ holding $\varphi_{k-1}=c_k\oplus\sigma_k$ otherwise}\\
$(p_k,p'_k)$ & \nt{\textsc{Uma} chimney, prepared in $\CZ\ket{++}$}\\
\midrule
\multicolumn{2}{@{}l}{\textit{Recorded bits}}\\
$\bar M_1^k$, $\bar M_2^k$, $\bar M_3^k$ & \nt{$Z$ reads of $A_1^k$, $A_2^k$ and $A_3^k$ in the \textsc{And} step}\\
$r'_k$ & \nt{outcome of the pre-shared-pair PM $Z(\text{near}_k)Z(\text{far}_k)$}\\
$h_k$ & \nt{$Z$ read of near$_k$; $r_k=h_k\oplus r'_k$}\\
$M_1^k$, $M_2^k$ & \nt{$Z$ reads of $A_1^k$ and $A_2^k$}\\
$n_k$, $n'_k$ & \nt{$Z$-leg outcomes of the two \textsc{Maj} chimneys}\\
$\xi_k$, $\xi'_k$ & \nt{$X$-leg outcomes of the \textsc{Maj} chimneys}\\
$w_k$, $f_k$ & \nt{$X$ reads of $A_3^k$ and far$_k$}\\
$P_k$, $P'_k$ & \nt{reads of the \textsc{Uma} chimney}\\
\midrule
\multicolumn{2}{@{}l}{\textit{Frames and choice bits}}\\
$\pi_k$ & \nt{$X$-frame left on $i'_k$ by the \textsc{And} step, $\pi_k=\bar M_1^k\bar M_2^k\oplus\bar M_3^k$; set to 0 for simplicity (\cref{eq:pi})}\\
$\sigma_k$ & \nt{$X$-frame on block $k$'s carry-in, $\sigma_0=0$ (\cref{eq:chain})}\\
$s_k$ & \nt{frame bit left on $A_3^k$ (\cref{eq:cancel})}\\
$\lambda_k$, $\lambda'_k$ & \nt{choice bits of the $a$- and $b$-chimneys of \textsc{Maj}$_{k}$: 1 to apply the correction, 0 to skip it; $\lambda_k=M_2^k\oplus\sigma_k$ and $\lambda'_k=M_1^k\oplus\sigma_k$}\\
$\eta_k$ & \nt{\textsc{Uma} choice bit: 1 to apply the parked \textsc{cz} (\cref{eq:rule})}\\
$\gamma_k$, $z_k$ & \nt{Pauli $Z$ left by the \textsc{Uma} chimney on the $a$-register ($P'_k$ if $\eta_k=1$, $P_k$ otherwise); all $Z$'s on that register, $z_k=\xi_k\oplus\gamma_k\oplus \eta_k\sigma_k$}\\
$\gamma'_k$ & \nt{Pauli $Z$ left by the \textsc{Uma} chimney on the $b$-register ($P_k$ if $\eta_k=1$, $P'_k$ otherwise)}\\
$\mu_k$, $\kappa_k$ & \nt{$X$ read of $i'_k$ (uncomputes the AND); exponent of the final \textsc{cz}$(q,i_k)$ (\cref{eq:finalcz})}\\
\bottomrule
\end{tabular}
\caption{Notation of \cref{app:adder_blocks,app:parallelmaj,sec:paralleluma,app:finalcz,app:compilation}. Index $k$ labels the block, which acts on stack $k$.}
\label{tab:notation}
\end{table*}

\subsubsection{\label{subsubsec:chimney} Parking corrections in chimneys} 

The AND gate of \textsc{Maj}$_k$ is teleported from the following resource state,  
\begin{align}
\ket{\text{AND}}=\tfrac12\textstyle\sum_{x,y}\ket{x}\ket{y}\ket{x\wedge y} \label{eq:andstate},
\end{align}
which is a $\ket{\CCZ}$ to which we applied a transversal Hadamard on the third qubit. The patches $A_1^k, A_2^k, A_3^k$ hold $x_k, y_k$ and $x_ky_k$ (see \cref{fig:and_trans}). Coupling the inputs with $\CNOT(a_k\to A_1^k)$ and $\CNOT(b_k\to A_2^k)$, and reading these in $Z$ with outcomes $M_1^k$ and $M_2^k$, fixes $x_k=a_k\oplus M_1^k$ and $y_k=b_k\oplus M_2^k$. This leaves $A_3^k$ holding
\begin{align}
(a_k\oplus M_1^k)(b_k\oplus M_2^k) = a_kb_k\oplus M_2^k\,a_k \oplus M_1^k\,b_k\oplus M_1^kM_2^k. \label{eq:menu}
\end{align}
To recover $a_kb_k$, we need to cancel three terms. While the constant $M_1^kM_2^k$ corresponds to a conditional $X^{M_1^kM_2^k}$ and goes to the Pauli frame, the two data-dependent flips $M_2^k\,a_k , \; M_1^k\,b_k$ (i.e.\ $\CNOT(a_k\to A_3^k)$ if $M_2^k=1$ and $\CNOT(b_k\to A_3^k)$ if $M_1^k=1$) are parked in a so-called \emph{chimney}. 

A chimney \cite{low2026denser} is a pair of patches that parks a correction until a later basis choice decides whether it is applied or not. A \textsc{Maj} chimney $(u_k, v_k)$ is prepared in advance in the Bell state $\ket{\phi_+} = (\ket{00} + \ket{11})/\sqrt{2}$, such that both patches hold the same random bit $j_k$. We first apply $\CNOT(v_k\to A_3^k)$ which flips $A_3^k$ by $j_k$. Note that the value $j_k$ is unknown to us at that moment. Then, we apply $\CNOT(a_k\to u_k)$. Writing the chimney as $\ket{u_kv_k}$ and dropping normalisations, we thus get
\begin{widetext}
\begin{align}
    \ket{A_3^k}\ket{a_k}\left(\ket{00} + \ket{11}\right) 
    &\xrightarrow{\CNOT(v_k\to A_3^k)} \left(\ket{A_3^k}\ket{a_k}\ket{00} + \ket{A_3^k\oplus 1}\ket{a_k}\ket{11} \right) \nonumber \\
    &\xrightarrow{\CNOT(a_k\to u_k)}  \left(\ket{A_3^k}\ket{a_k}\ket{a_k,0} + \ket{A_3^k\oplus 1}\ket{a_k}\ket{(1\oplus a_k),1} \right) \label{eq:park}
\end{align}
\end{widetext}
These two gates fix when the correction acts (at the time of $\CNOT(v_k\to A_3^k)$) and what it adds ($a_k$). 

The basis in which the chimney is read later decides whether it is applied or not. Assume for now that $C_k$ holds $c_k$ exactly ($\sigma_k=0$, see \cref{app:offset} for the general case). If $M_2^k=1$, the correction must be applied. This is done by reading $u_k$ in the $Z$ basis and $v_k$ in the $X$ basis (we denote this by setting the choice bit $\lambda_k=1$):
\begin{widetext}
\begin{align}
    \left(\ket{A_3^k}\ket{a_k}\ket{a_k,0} + \ket{A_3^k\oplus 1}\ket{a_k}\ket{(1\oplus a_k),1} \right)
    &\xrightarrow{Z(u_k)=n_k} \ket{A_3^k\oplus a_k\oplus n_k}\ket{a_k}\ket{n_k,a_k\oplus n_k}\nonumber\\
    &\xrightarrow{X(v_k)=\xi_k} (-1)^{\xi_k(a_k\oplus n_k)}\ket{A_3^k\oplus a_k\oplus n_k}\ket{a_k}\nonumber\\
    &\quad= (-1)^{\xi_kn_k}\,X_{A_3^k}^{n_k}Z_{a_k}^{\xi_k}\,\CNOT(a_k\to A_3^k)\ket{A_3^k}\ket{a_k}. \label{eq:apply}
\end{align}
\end{widetext}
Reading $u_k$ with outcome $n_k$ keeps the term of \cref{eq:park} in which $u_k=n_k$, so that $v_k=a_k\oplus n_k$, and reading $v_k$ in $X$ with outcome $\xi_k$ leaves the phase $(-1)^{\xi_k v_k}$. If $M_2^k = 0$, we don't need to apply the gate and this is done by reading $v_k$ in the $Z$ basis and $u_k$ in the X basis ($\lambda_k=0$):
\begin{widetext}
\begin{align}
    \left(\ket{A_3^k}\ket{a_k}\ket{a_k,0} + \ket{A_3^k\oplus 1}\ket{a_k}\ket{(1\oplus a_k),1} \right)
    &\xrightarrow{Z(v_k)=n_k} \ket{A_3^k\oplus n_k}\ket{a_k}\ket{a_k\oplus n_k,n_k}\nonumber\\
    &\xrightarrow{X(u_k)=\xi_k} (-1)^{\xi_k(a_k\oplus n_k)}\ket{A_3^k\oplus n_k}\ket{a_k}\nonumber\\
    &\quad= (-1)^{\xi_kn_k}\,X_{A_3^k}^{n_k}Z_{a_k}^{\xi_k}\ket{A_3^k}\ket{a_k}. \label{eq:skip}
\end{align}
\end{widetext}
Here, the $Z$ read keeps the term in which $v_k=n_k$, so that $u_k=a_k\oplus n_k$. Either way the $Z$-leg outcome $n_k$ is left as an $X$-frame on $A_3^k$, and the $X$-leg outcome $\xi_k$ as a $Z$ on the $a_k$-register (the global sign $(-1)^{\xi_kn_k}$ is irrelevant). 

\begin{figure*}[t]
    \centering
    \includegraphics[width=0.8\textwidth]{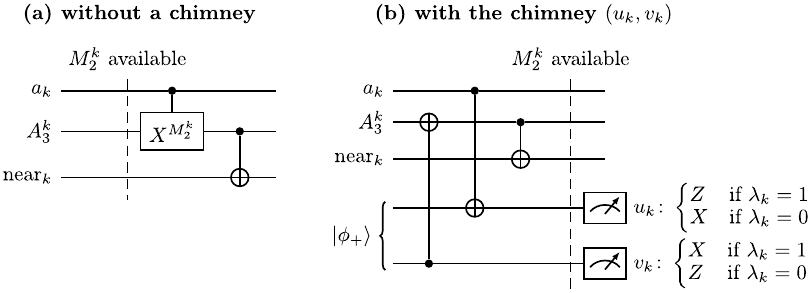}
    \caption{Parking the correction $\CNOT(a_k\to A_3^k)$ in a chimney. (a) Without a chimney, the conditional \textsc{cnot}, and with it every later gate on $A_3^k$ such as the carry copy $\CNOT(A_3^k\to\text{near}_k)$, waits for $M_2^k$. (b) With the chimney $(u_k,v_k)$ prepared in $\ket{\phi_+}$, $\CNOT(v_k\to A_3^k)$ and $\CNOT(a_k\to u_k)$ are applied at once and the carry copy can follow. Once $M_2^k$ is known, the chimney is read in the bases set by $\lambda_k$ (\cref{eq:apply,eq:skip}).}
    \label{fig:delayed_cnot}
\end{figure*}

\cref{fig:delayed_cnot} shows the circuit. Since the correction acts as if it had been applied at the time of $\CNOT(v_k\to A_3^k)$, this gate must precede every gate that copies $A_3^k$, such as $\CNOT(A_3^k\to\text{near}_k)$. The second chimney, on $b_k$, behaves the same with choice bit $\lambda'_k$, random bit $j'_k$ and outcomes $n'_k$ and $\xi'_k$.

\subsubsection{\label{app:copies} Carry copies from pre-shared pairs} 
For $k=0,\dots,F-2$, a patch near$_k$ in stack $k$ and a patch far$_k$ in stack $k+1$, both prepared in $\ket{+}$, are entangled by the PM $Z(\text{near}_k)Z(\text{far}_k)$, whose outcome $r'_k$ gives near$_k\oplus$far$_k=r'_k$. These PMs use the two short bridges (each spanning two layers), each cut into segments spanning two adjacent stacks: one bridge serves the even $k$ and the other the odd $k$, so that all the PMs fire in a single round. They take place during the \textsc{And} step and end long before the \textsc{Maj} resource arrives (cycle 56.6), so they are off the critical path.

Let $\varphi_k$ be the value that far$_k$ holds. Inside the \textsc{Maj}$_k$ block, we perform the in-stack gates $\CNOT(A_3^k\to\text{near}_k)$ and $\CNOT(C_k\to\text{near}_k)$, after which near$_k$ holds $\varphi_k\oplus r'_k\oplus A_3^k\oplus C_k$. We then measure near$_k$ in the $Z$ basis with outcome $h_k$. This yields
\begin{align}
\varphi_k = C_k\oplus A_3^k\oplus r_k, \label{eq:copy}
\end{align}
with $r_k = h_k\oplus r'_k$, so the carry is written into far$_k$ using only gates inside stack $k$. Since $C_k$ and $A_3^k$ hold $c_k$ and $a_kb_k$ only up to flips, far$_k$ holds the carry $c_{k+1}=c_k\oplus a_kb_k$ up to a flip,
\begin{align}
\varphi_k = c_{k+1}\oplus\sigma_{k+1}, \label{eq:sigma}
\end{align}
where $\sigma_{k+1}=n_k\oplus n'_k\oplus M_1^kM_2^k\oplus r_k$ (\cref{eq:chain}) contains the $Z$-leg outcomes of the chimneys of \textsc{Maj}$_{k}$, and is therefore only learnt once these have been read. \textsc{Maj}$_{k+1}$ can nevertheless use far$_k$ right away. \Cref{eq:copy} holds whatever values $C_k$ and $A_3^k$ end up with, block $k+1$'s gates do not act on near$_k$, and since \textsc{Maj}$_{k+1}$ only uses far$_k$ as a \textsc{cnot} control, the unknown flip $\sigma_{k+1}$ is simply copied onto the registers it controls. \Cref{app:offset} shows how it is then absorbed.

To summarise, what the PMs do is fix the relation between far$_k$, $C_k$ and $A_3^k$, and this relation holds for whatever values these registers end up with. We have thus prepared $c_{k+1}$ using only gates inside stack $k$. Block $k$ therefore never applies the last \textsc{cnot} of the textbook \textsc{Maj} ($\CNOT(c_k\to c_{k+1})$ in \cref{fig:adder}): the carry-out is written on far$_k$ through near$_k$ instead of in place on $A_3^k$, which keeps holding $a_kb_k$ up to a flip (the matching \textsc{Uma} \textsc{cnot} is discussed in \cref{sec:paralleluma}).

\subsubsection{\label{app:offset} Offset inputs}
Since the carry-in patch $C_k$ holds $c_k\oplus\sigma_k$ rather than $c_k$ (\cref{eq:sigma}), the inputs formed in \textsc{Maj}$_{k}$ are the offset values $\tilde{a}_k=a_k\oplus\sigma_k$ and $\tilde{b}_k=b_k\oplus\sigma_k$, and these are what the resource state sees. After the $Z$ reads of $A_1^k$ and $A_2^k$, the patch $A_3^k$ therefore holds
\begin{widetext}
\begin{align}
(\tilde{a}_k\oplus M_1^k)(\tilde{b}_k\oplus M_2^k)
 = a_kb_k\oplus\sigma_k(a_k\oplus b_k)\oplus\sigma_k\oplus M_2^k \tilde{a}_k\oplus M_1^k \tilde{b}_k\oplus M_1^kM_2^k, \label{eq:offsetprod}
\end{align}
\end{widetext}
where we used $\tilde{a}_k\tilde{b}_k=a_kb_k\oplus\sigma_k(a_k\oplus b_k)\oplus\sigma_k$. The \textsc{Maj} chimneys, coupled to the registers holding $\tilde{a}_k$ and $\tilde{b}_k$, add $\lambda_k\tilde{a}_k\oplus\lambda'_k\tilde{b}_k$ to $A_3^k$, and their $Z$ legs add $n_k\oplus n'_k$ (\cref{eq:apply,eq:skip}).

If the bases were chosen from the resource outcomes alone, $\lambda_k=M_2^k$ and $\lambda'_k=M_1^k$, the chimneys would cancel the terms $M_2^k\tilde{a}_k\oplus M_1^k\tilde{b}_k$ of \cref{eq:offsetprod} and leave
\begin{align}
A_3^k = a_kb_k\oplus M_1^kM_2^k\oplus n_k\oplus n'_k\oplus\sigma_k\oplus\sigma_k(a_k\oplus b_k).
\end{align}
The last term depends on the data, so it cannot be removed by a Pauli-frame update.

Adding $\sigma_k$ to both choices removes it. With $\lambda_k=M_2^k\oplus\sigma_k$ and $\lambda'_k=M_1^k\oplus\sigma_k$, the chimneys add
\begin{align}
\lambda_k \tilde{a}_k\oplus\lambda'_k \tilde{b}_k = M_2^k \tilde{a}_k\oplus M_1^k \tilde{b}_k\oplus\sigma_k(a_k\oplus b_k),
\end{align}
since $\tilde{a}_k\oplus \tilde{b}_k=a_k\oplus b_k$. This cancels both the $M$-dependent terms and the data-dependent term of \cref{eq:offsetprod}, so that
\begin{align}
A_3^k = a_kb_k\oplus s_k, \label{eq:cancel}
\end{align}
with $s_k=n_k\oplus n'_k\oplus M_1^kM_2^k\oplus\sigma_k$. Note that only bits known at that point (recorded outcomes and $\sigma_k$) are left in $s_k$, so $A_3^k$ holds $a_kb_k$ up to a known flip now. Putting this into \cref{eq:copy}, with $C_k$ holding $c_k\oplus\sigma_k$ and $c_{k+1}=c_k\oplus a_kb_k$ gives us the next carry-in
\begin{align}
\varphi_k &= (c_k\oplus\sigma_k)\oplus(a_kb_k\oplus s_k)\oplus r_k \nonumber \\ 
&= c_{k+1}\oplus\sigma_{k+1}, \label{eq:chain}
\end{align}
with $\sigma_{k+1} = \sigma_k\oplus s_k\oplus r_k = n_k\oplus n'_k\oplus M_1^kM_2^k\oplus r_k$. 

\subsubsection{\label{app:serial} Serial classical decision chain}
All that \textsc{Maj}$_{k+1}$ needs from \textsc{Maj}$_{k}$ is a classical bit, to choose the bases of its chimneys. To make this decision, it must know every bit flip that has reached the patches it reads in $Z$. These are $A_1^{k+1}$, $A_2^{k+1}$, near$_{k+1}$ and the $Z$ legs of its chimneys. A $Z$ never matters here because it does not change the outcome of a $Z$ read. The $X$-leg outcomes $\xi_k$ and $\xi'_k$ of the \textsc{Maj} chimneys, which are $Z$'s, therefore do not enter the \textsc{Maj} decisions. They are only used later, in the \textsc{Uma} decisions and the final \textsc{cz} (\cref{sec:paralleluma,app:finalcz}). The only unknown flip is $\sigma_{k+1}$ on the carry-in, which reaches the $a$- and $b$-registers alike. \cref{eq:chain} computes it from $n_k$ and $n'_k$, which only exist once block $k$'s \textsc{Maj} chimneys have been read. To read them in the correct basis, block $k$ needs its own bit $\sigma_k$, which in turn needs block $k-1$'s \textsc{Maj} chimneys. And so on down to block 0, which needs only $M_1^0$ and $M_2^0$. The \textsc{Maj} chimney decisions therefore need to run one after the other, $\sigma_1\to\sigma_2\to\cdots\to\sigma_{F-1}$, each costing one readout and one reaction time.

\begin{table*}[t]
\centering
\small
\renewcommand{\arraystretch}{1.15}
\newcommand{\stepcell}[1]{\parbox[t]{0.27\textwidth}{\raggedright\strut#1\strut}}
\newcommand{\opcell}[1]{\parbox[t]{0.52\textwidth}{\raggedright\strut#1\strut}}
\newcommand{\startcell}[1]{\parbox[t]{0.17\textwidth}{\raggedright\strut#1\strut}}
\begin{tabular}{@{}lll@{}}
\toprule
step & operations & start \\
\midrule
\multicolumn{3}{@{}l}{\textbf{Block $k \leq F-2$} (carry-in patch $C_k$: $C_0$, holding $c_0$, if $k=0$, far$_{k-1}$ otherwise)}\\[2pt]
\stepcell{\textbf{0.} PM round} &
\opcell{$Z(\text{near}_k)Z(\text{far}_k)$ PM $\to r'_k$} & \startcell{during the \textsc{And} step}\\
\stepcell{H. resource} & \opcell{transversal H on $A_3^k$, turning $\ket{\CCZ}$ into $\ket{\text{AND}}$} & \startcell{$0$}\\
\stepcell{\textbf{1.} chimney legs on $A_3$} & \opcell{\textsc{cnot}$(v_k\to A_3^k)$, \textsc{cnot}$(v'_k\to A_3^k)$} & \startcell{$t_H+r_\text{trans}$, $t_H+r_\text{trans}+\tau$}\\
\stepcell{\textbf{2.} form the inputs} & \opcell{\textsc{cnot}$(C_k\to i_k^{'})$, \textsc{cnot}$(C_k\to t_k)$} & \startcell{$0$, $\tau$}\\
\stepcell{\textbf{3.} entangle resources and read in $Z$} & \opcell{\textsc{cnot}$(i_k^{'}\to A_1^k)$, \textsc{cnot}$(t_k\to A_2^k)$ and read $A_1^k,A_2^k$ in $Z\to M_1^k,M_2^k$} & \startcell{$\tau$, $2\tau$}\\
\stepcell{\textbf{4.} \textsc{Maj} chimney data legs} & \opcell{\textsc{cnot}$(i_k^{'}\to u_k)$, \textsc{cnot}$(t_k\to u'_k)$} & \startcell{$2\tau$, $3\tau$}\\
\stepcell{\textbf{5.} copy carry into near and read in $Z$} & \opcell{\textsc{cnot}$(C_k\to\text{near}_k)$, \textsc{cnot}$(A_3^k\to\text{near}_k)$ and read near$_k$ in $Z\to h_k$} & \startcell{$2\tau$, $3\tau$}\\
\stepcell{\textbf{6.} park \textsc{Uma} fix-ups} & \opcell{\textsc{cnot}$(i_k^{'}\to p_k)$, \textsc{cnot}$(t_k\to p'_k)$} & \startcell{$3\tau$, $4\tau$}\\
\stepcell{\textbf{7.} restore the inputs} & \opcell{\textsc{cnot}$(C_k\to i_k^{'})$} & \startcell{$4\tau$}\\
\stepcell{\textbf{8.} read the \textsc{Maj} chimneys} & \opcell{$(u_k,v_k)$ in $(Z,X)$ if $\lambda_k=1$, in $(X,Z)$ otherwise $\to n_k,\xi_k$, same for $(u'_k,v'_k)$ with $\lambda'_k\to n'_k,\xi'_k$} & \startcell{after the decision}\\
\stepcell{\textbf{9.} write the sums} & \opcell{\textsc{cnot}$(i_k^{'}\to t_k)$} & \startcell{$5\tau$}\\
\stepcell{\textbf{10.} $X$ reads} & \opcell{read $A_3^k$ in $X\to w_k$ and, for $k\geq1$, read far$_{k-1}$ in $X\to f_{k-1}$} & \startcell{$3\tau+t_\textsc{cnot}$, $4\tau+t_\textsc{cnot}$}\\
\stepcell{\textbf{11.} resolve \textsc{Uma} chimneys} & \opcell{$(p_k,p'_k)$ both in $Z$ if $\eta_k=1$, both in $X$ otherwise $\to P_k,P'_k$} & \startcell{after the decision}\\
\stepcell{\textbf{12.} $i'$ read (final \textsc{cz} deferred)} & \opcell{read $i_k^{'}$ in $X\to\mu_k$; $\CZ(q,i_k)^{\kappa_k}$ is applied after the adder (\cref{app:finalcz})} & \startcell{$5\tau+t_\textsc{cnot}$}\\[2pt]
\midrule
\multicolumn{3}{@{}l}{\textbf{Top block $F-1$} ($C_{F-1}=\text{far}_{F-2}$)}\\[2pt]
\stepcell{\textbf{2.} form the input} & \opcell{\textsc{cnot}$(\text{far}_{F-2}\to t_{F-1})$} & \startcell{$0$}\\
\stepcell{\textbf{9.} write the sum} & \opcell{\textsc{cnot}$(i_{F-1}^{'}\to t_{F-1})$} & \startcell{$\tau$}\\
\stepcell{\textbf{10.} $X$ read} & \opcell{read far$_{F-2}$ in $X\to f_{F-2}$} & \startcell{$t_\textsc{cnot}$}\\
\stepcell{\textbf{12.} $i'$ read (final \textsc{cz} deferred)} & \opcell{read $i_{F-1}^{'}$ in $X\to\mu_{F-1}$; $\CZ(q,i_{F-1})^{\mu_{F-1}}$ is applied after the adder} & \startcell{$\tau+t_\textsc{cnot}$}\\
\bottomrule
\end{tabular}
\caption{The operations of each step of the compilation, for a block $k \leq F-2$ and for the top block. The deferred final \textsc{cz} acts on the angle bit $i_k$ (or on its in-stack copy). The gates of a step commute with each other, so their order within the step does not matter, and a readout always comes after the gates of its step. Only steps 8 and 11 wait on earlier decisions. Step 8 reads block $k$'s own chimneys. It needs $\sigma_k$, which is learnt when block $k-1$'s \textsc{Maj} chimneys are read (this changes no register of block $k$, only what we know about it). Step 8 commutes with step 7, so it may come before it (for $k\leq1$) or overlap with or follow it (for $k\geq2$). The chimney bases are $\lambda_k=M_2^k\oplus\sigma_k$ and $\lambda'_k=M_1^k\oplus\sigma_k$, the \textsc{Uma} chimney bases $\eta_k$ follow \cref{eq:rule} and the exponents $\kappa_k$ follow \cref{eq:finalcz}. The last column gives the start of each gate, in cycles after the arrival of the \textsc{Maj} resource, with $\tau=t_\textsc{cnot}+r_\text{trans}$. We use the durations of \cref{sec:arch}, $\tau=2.39$ and $t_H+r_\text{trans}=2.12$ cycles. These times are the same for every block $k \leq F-2$. A readout starts as soon as the last gate on its patch ends, and for steps 10 and 12, which only contain reads, the start of the read is given. The reads of steps 8 and 11 wait for their decision instead: the \textsc{Maj} chimneys of block $k$ have been read by $t_{\textsc{Maj}_0}+k\,(r_\text{react}+t_\text{meas})$ (\cref{app:compilation}).}
\label{tab:gates}
\end{table*}

\subsection{Parallel UMA blocks}\label{sec:paralleluma}
As explained in \cref{sec:parallelmaj}, the only serial part of the \textsc{Uma} blocks is the decision whether to apply their parked \textsc{cz} fix-ups (\cref{subsubsec:uncompute}). \textsc{Uma}$_k$ parks its \textsc{cz} fix-up on its \textsc{Uma} chimney $(p_k,p'_k)$, while $i'_k$ and $t_k$ still hold $a_k$ and $b_k$. It then reads $A_3^k$ in $X$ (outcome $w_k$), restores its input, retires its carry-in far$_{k-1}$ ($k\geq1$) with an $X$ read (outcome $f_{k-1}$) and writes its sum. Finally it resolves its \textsc{Uma} chimney (see \cref{tab:gates}).

Since block $k$ does not apply the last \textsc{cnot} of the textbook \textsc{Maj} (\cref{app:copies}), it does not need the first \textsc{cnot} of the textbook \textsc{Uma} of \cref{fig:adder}. There the carry-out is computed in place on the output of the AND gate, which then holds $c_{k+1}=c_k\oplus a_kb_k$, and the first \textsc{Uma} \textsc{cnot} turns it back into $a_kb_k$ so that the AND can be uncomputed. Here $A_3^k$ still holds $a_kb_k\oplus s_k$ and is read in $X$ directly. far$_k$ holds the parity $C_k\oplus A_3^k\oplus r_k$ and is retired by its own $X$ read, whose outcome $f_k$ leaves a $Z$ on $C_k$ and on $A_3^k$ (as explained below). Dropping these \textsc{cnot}s also keeps the \textsc{Uma} in-stack, since $C_k$ and $C_{k+1}=\text{far}_k$ sit in different stacks.

The \textsc{Uma} gates and fixed-basis $X$ reads do not need to wait for the \textsc{Maj} chimneys to be resolved. Indeed, reading a chimney only acts on its two patches $(u_k,v_k)$, which no \textsc{Uma} gate touches, so the reads commute with the \textsc{Uma} gates. Before block $k$'s \textsc{Maj} chimneys are read, the carry-in far$_k$ of block $k+1$ holds $c_{k+1}\oplus\sigma_{k+1}$ (with $\sigma_{k+1}$ still unknown), and every register that received a \textsc{cnot} from it carries the same flip $\sigma_{k+1}$, which is learnt for all of them at once when the chimneys are read.
For instance, $i'_{k+1}$ receives far$_k$ twice (once to form $a_{k+1}$ and once in the restore) so the flip cancels and $i'_{k+1}$ is restored exactly. $t_{k+1}$ receives it only once so the sum \textsc{cnot} leaves it in $\text{sum}_{k+1}\oplus\sigma_{k+1}$, which is corrected in the Pauli frame once $\sigma_{k+1}$ is known. Only the reads of the \textsc{Uma} chimneys wait, since their bases (except that of \textsc{Uma}$_{F-2}$) depend on the \textsc{Maj} chimney outcomes (see the selection rule below).

\subsubsection{\label{subsubsec:uncompute} Uncomputation by \texorpdfstring{$X$}{X} reads}
As in measurement-based uncomputation~\cite{gidney_halving_2018}, reading in $X$ a patch holding the bit $\beta$, with outcome $w$, leaves the phase $(-1)^{w\beta}$ on the remaining registers. If the patch holds $ab$, this is $\CZ(a,b)^w$, so a \textsc{cz} is owed when $w=1$. If it holds a parity $x\oplus y$, this is $Z^w$ on $x$ and on $y$, which goes to the Pauli frame. A $Z$ that acts on a patch before its $X$ read flips the outcome, which must therefore be XORed with that $Z$ before it is used.

The owed \textsc{cz} from the measurement-based uncomputation is supplied by the \textsc{Uma} chimney $(p_k,p'_k)$, which works in a slightly different way than the \textsc{Maj} chimney of \cref{subsubsec:chimney}. It is prepared in $\CZ\ket{++}$ rather than in $\ket{\phi_+}$, and it parks a \textsc{cz} instead of a \textsc{cnot}. Where it matters, we specify whether we are talking about a \textsc{Maj} or a \textsc{Uma} chimney. We prepare these patches in advance, off the critical path, while waiting for the \textsc{Maj} $\ket{\CCZ}$ state. Writing the chimney as $\ket{p_kp'_k}$ and dropping normalisations, we apply $\CNOT(a_k\to p_k)$ and $\CNOT(b_k\to p'_k)$:
\begin{widetext}
\begin{align}
    \ket{a_k}\ket{b_k}\textstyle\sum_{x,y}(-1)^{xy}\ket{x,y}
    &\rightarrow \ket{a_k}\ket{b_k}\textstyle\sum_{x,y}(-1)^{xy}\ket{x\oplus a_k,y\oplus b_k}\nonumber\\
    &= \ket{a_k}\ket{b_k}\textstyle\sum_{x,y}(-1)^{(x\oplus a_k)(y\oplus b_k)}\ket{x,y}. \label{eq:umapark}
\end{align}
\end{widetext}
The chimney now holds the phase $(-1)^{a_kb_k}$ that the $X$ read of $A_3^k$ may owe, mixed with the unknown bits $x$ and $y$. If the \textsc{cz} is owed (choice bit $\eta_k=1$), both legs are read in $Z$ with outcomes $P_k$ and $P'_k$. The reads keep the term with $x=P_k$ and $y=P'_k$, and the phase left on the data is a \textsc{cz} up to Paulis:
\begin{widetext}
\begin{align}
    \ket{a_k}\ket{b_k}\textstyle\sum_{x,y}(-1)^{(x\oplus a_k)(y\oplus b_k)}\ket{x,y}&\xrightarrow{Z(p_k)=P_k} \ket{a_k}\ket{b_k}\ket{P_k}\textstyle\sum_{y}(-1)^{(P_k\oplus a_k)(y\oplus b_k)}\ket{y}\nonumber\\
    &\xrightarrow{Z(p'_k)=P'_k} (-1)^{(P_k\oplus a_k)(P'_k\oplus b_k)}\ket{a_k}\ket{b_k}\ket{P_k}\ket{P'_k}\nonumber\\
    &\quad= (-1)^{P_kP'_k}\,Z_{a_k}^{P'_k}Z_{b_k}^{P_k}\,\CZ(a_k,b_k)\ket{a_k}\ket{b_k}\ket{P_k}\ket{P'_k}. \label{eq:umaapply}
\end{align}
\end{widetext}
If the \textsc{cz} is not owed ($\eta_k=0$), both legs are read in $X$. Summing over $x$ with the sign $(-1)^{P_kx}$ of the first read keeps only $y=b_k\oplus P_k$, so the first read pins $p'_k$ to $b_k\oplus P_k$ and leaves $(-1)^{P_ka_k}$. The second read then leaves the phase $(-1)^{P'_k(b_k\oplus P_k)}$, and no \textsc{cz} remains:
\begin{widetext}
\begin{align}
    \ket{a_k}\ket{b_k}\textstyle\sum_{x,y}(-1)^{(x\oplus a_k)(y\oplus b_k)}\ket{x,y}&\xrightarrow{X(p_k)=P_k} (-1)^{P_ka_k}\ket{a_k}\ket{b_k}\ket{b_k\oplus P_k}\nonumber\\
    &\xrightarrow{X(p'_k)=P'_k} (-1)^{P_ka_k\oplus P'_k(b_k\oplus P_k)}\ket{a_k}\ket{b_k}\nonumber\\
    &\quad= (-1)^{P_kP'_k}\,Z_{a_k}^{P_k}Z_{b_k}^{P'_k}\ket{a_k}\ket{b_k}. \label{eq:umaskip}
\end{align}
\end{widetext}

Either way a Pauli $Z^{\gamma_k}$ is left on the $a$-register, with $\gamma_k=P'_k$ if $\eta_k=1$ and $\gamma_k=P_k$ if $\eta_k=0$, and a $Z^{\gamma'_k}$ on the $b$-register, with $\gamma'_k=P_k$ if $\eta_k=1$ and $\gamma'_k=P'_k$ if $\eta_k=0$, which stays on the sum wire (the global sign $(-1)^{P_kP'_k}$ is irrelevant).  In an offset block the \textsc{Uma} chimney is coupled to $\tilde{a}_k$ and $\tilde{b}_k$ instead of $a_k$ and $b_k$, which is the origin of the extra $Z_a^{\sigma}$ in the selection rule below.

\subsubsection{The selection rule}
To decide whether to apply its \textsc{cz}, \textsc{Uma}$_l$ must know every $Z$ that has reached the patches it reads in $X$. All of these $Z$'s come from the blocks above it. We therefore write $l$ for the block that decides and $m>l$ for the block whose register a $Z$ lands on. The effect of such a $Z$ depends on which register of block $m$ it reaches.

A $Z$ on the $b$-register leaves the carry chain untouched: it appears on $t_m$ after $t_m$ has received its only \textsc{cnot} from $C_m$ (step 2), so it can only spread, through the sum \textsc{cnot}, to $i'_m$, which by then has been restored and no longer feeds $C_m$. It simply stays on the sum output as a frame bit (but still matters for the final \textsc{cz}). A $Z$ on the target of a \textsc{cnot} spreads to its control, so $\CNOT(i'_m\to t_m)$ also places it on $i'_m$. There it flips the $X$ read of $i'_m$ (\cref{app:finalcz}).

A $Z$ on the $a$-register is more harmful because it appears before the restore $\CNOT(C_m\to i'_m)$, which spreads it to the carry-in far$_{m-1}$, where it flips the $X$ read $f_{m-1}$. Since far$_{m-1}$ holds the parity of the $A_3$ patches of all lower blocks (\cref{eq:copy}), this flip reaches the decision of every block below $m$.

Three $Z$'s can land on the $a$-register of block $m$. The first comes from the $X$ leg of its \textsc{Maj} chimney ($\xi_m$). The second comes from its \textsc{Uma} chimney ($\gamma_m$). The third only appears when $\eta_m=1$. In that case the \textsc{Uma} chimney was coupled to the offset inputs $a_m\oplus\sigma_m$ and $b_m\oplus\sigma_m$. The identity $\CZ(a_m\oplus\sigma_m,b_m\oplus\sigma_m)=\CZ(a_m,b_m)\,Z_{a_m}^{\sigma_m}Z_{b_m}^{\sigma_m}(-1)^{\sigma_m}$ shows that this leaves an extra $Z_{a_m}^{\sigma_m}$. We collect the three into $z_m=\xi_m\oplus\gamma_m\oplus \eta_m\sigma_m$. The top block has neither a \textsc{Maj} nor a \textsc{Uma} chimney, so $z_{F-1}=0$. \textsc{Uma}$_l$ therefore applies its \textsc{cz} if and only if $\eta_l = 1$, where
\begin{align}
\eta_l := w_l\oplus\bigoplus_{m=l+1}^{F-1}\big(f_{m-1}\oplus z_{m}\big). \label{eq:rule}
\end{align}
In words, \textsc{Uma}$_l$ starts from its own read $w_l$. It then adds, for every block $m$ above it, the $X$ read $f_{m-1}$ of the carry-in of block $m$, corrected by the $Z$'s $z_{m}$ that reached it.

This is the mirror of the \textsc{Maj} decisions, with $Z$'s instead of bit flips (\cref{app:serial}). Unlike there, the $Z$'s reach the $a$- and $b$-registers differently, so the two registers must be told apart. The direction of the chain is also reversed. Bit flips travel up through the carry copies, so the \textsc{Maj} chain runs bottom up. Phases travel down, so the \textsc{Uma} chain $\eta_{F-2}\to\cdots\to \eta_0$ runs top down.

Only $\eta_{F-2}=w_{F-2}\oplus f_{F-2}$ can be decided as soon as these two reads are known. Every lower $\eta_l$ contains $z_{F-2}$, whose $\xi_{F-2}$ comes from block $F-2$'s \textsc{Maj} chimney, the last link of the \textsc{Maj} chain. Each $\eta_l$ also contains $\gamma_{l+1}$, which is known only once block $l+1$'s \textsc{Uma} chimney has been read in the basis $\eta_{l+1}$. The \textsc{Uma} chimneys below block $F-2$ are therefore read top down once the \textsc{Maj} chain has ended. This gives $F-1$ \textsc{Maj} decisions followed by $F-2$ \textsc{Uma} decisions, i.e.\ $2F-3$ serial decisions in all ($2F-4$ links after the decision of \textsc{Maj}$_0$). 

\subsection{Uncomputing \texorpdfstring{$i'_k$}{i'\_k} and the final CZ\texorpdfstring{$(q,i_k)$}{(q,i\_k)}}\label{app:finalcz}
Once the sum is written, $i'_k=q\wedge i_k$ is read in $X$ with outcome $\mu_k$, which leaves the phase $(-1)^{\mu_k q i_k}$ to be removed by \textsc{cz}$(q,i_k)$. Every $Z$ that reached $i'_k$ before this read flips it. The $a$-register $Z$'s of block $k$ ($\xi_k$, $\gamma_k$, $\eta_k\sigma_k$) stay on $i_k^{'}$ through the restore, and the $b$-register $Z$'s ($\xi'_k$, $\gamma'_k$, $\eta_k\sigma_k$) reach it through the sum \textsc{cnot}$(i_k^{'}\to t_k)$. The two $\eta_k\sigma_k$ cancel and $\gamma_k\oplus\gamma'_k=P_k\oplus P'_k$ in both bases, so we apply \textsc{cz}$(q,i_k)^{\kappa_k}$ with
\begin{align}
\kappa_k=\mu_k\oplus\xi_k\oplus\xi'_k\oplus P_k\oplus P'_k, \label{eq:finalcz}
\end{align}
with $\kappa_{F-1}=\mu_{F-1}$. The exponent depends on the chimney outcome of \textsc{Uma}$_k$, and the chimney of \textsc{Uma}$_0$ is read last. As such \textsc{cz}$(q,i_0)$ cannot be applied before the end of the \textsc{Uma} chain. 

Note that $\CZ(q,i_k)^{\kappa_k}$ is a Clifford gate acting only on $q$ and $i_k$. It therefore commutes with every later operation in which $q$ and $i_k$ only act as controls, such as the gates of a following controlled adder with the same control $q$. It only needs to be applied before $q$ undergoes a non-diagonal gate or before $i_k$ is uncomputed. As in \cite{low2026denser}, which applies it ``immediately before uncomputing $i_k$'', we defer it and do not count it in the latency of the adder. Since all the deferred \textsc{cz}s share the control $q$, they form a single-control multi-target gate $\prod_{k:\kappa_k=1}\CZ(q,i_k)$. This gate can be applied with one bridge-mediated operation. With these corrections the outputs only carry a Pauli frame: $X^{\sigma_k}Z^{\xi'_k\oplus\gamma'_k\oplus \eta_k\sigma_k}$ on sum$_k$ for $k\leq F-2$, $X^{\sigma_{F-1}}$ on sum$_{F-1}$, and $Z^{z_0\oplus\bigoplus_{m=1}^{F-1}(f_{m-1}\oplus z_{m})}$ on the patch $C_0$. 

\subsection{\label{app:compilation} Compilation details}
The start time of every gate, which is the same for every \textsc{Maj} block, is given in the last column of \cref{tab:gates}.

We denote the time between the starts of two consecutive \textsc{cnot} gates on the same patch by $\tau=t_\textsc{cnot}+r_\text{trans}$. We now derive the two terms of \cref{eq:Tadder} that are only stated in the main text, $t_\text{AND}$ and $t_{\textsc{Maj}_0}$. The \textsc{And} block frees the factory after
\begin{align}
    t_\text{AND}=t_H+\tau+t_\text{meas}
\end{align}
cycles: we perform the transversal Hadamard on $A_3^k$, wait $r_\text{trans}$, then perform one \textsc{cnot} and the $Z$ read of $A_3^k$. $t_{\textsc{Maj}_0}$ is the time until \textsc{Maj}$_0$ has made its decision and its chimneys have been read. The decision of \textsc{Maj}$_0$ does not depend on any other block ($\sigma_0=0$), but two things can hold it back. Either we wait for the decoder: the resource state must be read and its outcome decoded. Or we wait for the gates: the chimneys can only be read after their last coupling. \textsc{Maj}$_0$ needs four gates in a row: $C_0$ is coupled to $i'_0$ (at 0) and to $t_0$ (at $\tau$), then $t_0$ is coupled to $A_2^0$ (at $2\tau$) and to the chimney patch $u'_0$ (at $3\tau$). The read of $M_2^0$ therefore ends at $2\tau+t_\textsc{cnot}+t_\text{meas}$, and the last coupling ends at $3\tau+t_\textsc{cnot}$. Adding the readout of the chimneys gives \cref{eq:T0} since $2\tau+t_\textsc{cnot} = 3t_\textsc{cnot} + 2r_\text{trans}$ and $3\tau+t_\textsc{cnot} = 4t_\textsc{cnot} + 3r_\text{trans}$, where the first argument is the decoder limit and the second the gate limit (this assumes $t_H\leq t_\textsc{cnot}$, as here). 

Finally, \cref{eq:Tadder} assumes that the chain lasts longer than the gates of a stack. The longest gate sequence is on $i'_k$: six gates and an $X$ read, which take $t_\text{col}=5\tau+t_\textsc{cnot}+t_\text{meas}$. For small $F$ ($F \leq 4$ with the durations of \cref{sec:arch}), $t_\text{col}$ replaces $t_{\textsc{Maj}_0}+(2F-4)\,(r_\text{react}+t_\text{meas})$.
\end{document}